\documentclass[aps,floats]{revtex4-2}
\usepackage{amsmath,amssymb}
\usepackage{graphicx,epsfig}
\usepackage[greek,english]{babel}
\usepackage{bbold}
\usepackage{color}

\numberwithin{equation}{section}
 
\begin{document}
\bibliographystyle {plain}

\pdfoutput=1
\def\oppropto{\mathop{\propto}} 
\def\opsimeq{\mathop{\simeq}}
\def\opoverderline{\mathop{\overline}}
\def\operarrow{\mathop{\longrightarrow}}
\def\opsim{\mathop{\sim}}

\def\opmin{\mathop{\min}} 
\def\opmax{\mathop{\max}} 
\def\oplim{\mathop{\lim}}

\title{ Statistical properties of valleys for diffusive potentials on random continuous trees \\
 with explicit results for the Branching Brownian landscapes with or without drift 
} 


\author{C\'ecile Monthus}
\affiliation{Universit\'e Paris-Saclay, CNRS, CEA, Institut de Physique Th\'eorique, 91191 Gif-sur-Yvette, France}


\begin{abstract}

For a diffusive potential $u(\cdot)$ living on a continuous random tree, where each branch evolves with diffusion coefficient $D(u)$ and Ito force $F(u)$ and splits into two independent branches with rate $R(u)$, we analyze the statistical properties of $\Gamma$-valleys, i.e. of the regions around a local minimum $u_0$ that are bordered by drawups of amplitude at least $\Gamma$. In the absence of branching $R(u)=0$, the $\Gamma$-valleys statistics of one-dimensional diffusive potentials can be analyzed from the exit probabilities out of an interval $[a,b]$ that only involve the scale function $s(u)$ satisfying $\frac{ s''(u)}{s'(u) } = - \frac{ F(u)}{D(u) }$ [arxiv:2611.04853]. In the presence of branching $R(u)>0$, one needs to analyze the exit properties out of an interval $[a,b]$ for all the descendants of a single branch, whose generating functions satisfy time-independent Fisher-KPP-type non-linear differential equations. The change of variables towards the scale function $s(u)$ leads to models with unit diffusion coefficient ${\tilde D}(s)=1 $ and  vanishing force $ {\tilde F}(s)=0$, while the relevant parameter is the effective branching rate ${\tilde R}(s) \equiv \frac{R(u)}{D(u) [s'(u)]^2}\vert_{u=u(s)}$ that is useful to classify models. This general framework is illustrated with the Branching Brownian landscape with unit diffusion coefficient $D(u)=1$ and constant branching rate $R(u)=R$, either with the vanishing force $F(u)=0$ or with the positive force $F(u)= f_* = \frac{5}{ \sqrt{6}} \sqrt{ R}  $, since these two cases lead via separation of variables to explicit solutions; in particular, the averaged number of exits out of a deep $\Gamma$-valley remains finite for $F(u)=0 $ and grows exponentially with $\Gamma$ for $F(u)= f_*$.

\end{abstract}

\maketitle



\section{ Introduction }

For one-dimensional potentials $u(x)$, the valley structure at any scale $\Gamma$,
i.e. where one keeps only the alternating sequence of local minima and local maxima that are separated by drawups and drawdowns of amplitude bigger than $\Gamma$,
can be analyzed via two methods (see the detailed comparison for arbitrary diffusive potentials in the recent work \cite{c_RGdiff}) :

(i)  in the Real-Space-RG approach, the elementary RG-step between $\Gamma$ and $\Gamma+d \Gamma$ amounts to eliminate the drawups and drawdowns of amplitude $\Gamma$. This real-space-RG-procedure is well-known for Brownian trajectories in the area of the Strong-Disorder-RG approach (see the reviews \cite{igloi05review,igloiMiniReview} and references therein). 
Even if this method was initially formulated 
to analyze the ground state properties of quantum spin chains \cite{ma79,danielantiferro,fisher92,rgfinitesize,danielreview,igloi98,dharyoung,microcano},
it has been also applied to study the anomalously slow dynamics of random walks in Brownian landscapes
where the particle has to overcome larger and larger barriers
\cite{igloi98c,rgsinaishort,rgsinailong,rgrfim,rgreadiff,locgolosov,energysinai}.
In this context, it was realized that the Strong-Disorder-RG can be reformulated as an exact procedure to compute the statistics of local extrema of Brownian trajectories as a function of the scale $\Gamma$,
and that it can be applied to other stochastic trajectories, in particular 
diffusions with forces and uniform diffusion coefficient $D(x)=1$ \cite{rgtoy} 
as well as for Brownian motion with various constraints, 
for Bessel processes and for some continuous time random walks in \cite{schehr10}. 
The more recent generalizations concern diffusion processes with arbitrary diffusion coefficients and Ito forces \cite{c_RGdiff}
and run-and-tumble processes with space dependent-velocities and switching rates \cite{c_RGruntumble}
with the identification of corresponding universality classes via the scale function.

(ii) in the direct probabilistic approach, the basic building blocks are the exit-probabilities  
out of an interval $[a,b]$ via the upper boundary $b$ or via the lower boundary $a$
for a diffusive particle  starting at $u \in ]a,b[$ \cite{rgtoy,schehr10,c_RGdiff,c_RGruntumble}.
Note that in the mathematical literature, the notion of $\Gamma$-extrema has been also analyzed under the name h-extrema \cite{Neveu,Foggionato}, while 
the statistics of the maximal drawdown
has been much studied for various processes (see \cite{Taylor75,Lehoczky77,2009,Z2012,Z2015,proof,Salminen,BookZhang} and references therein).

In the present work, the goal is to generalize some of these ideas
to the case of a diffusive potential $u(.)$ living on a continuous tree with branching rate 
$R(u)>0$. We will follow the direct probabilistic approach (ii), where 
the first step is to extend the notion of exit
probabilities out of an interval $[a,b]$ to take into account all the descendants of a given initial branch.
We will then characterize the statistical properties of $\Gamma$-valleys of minimum $u_0$
and illustrate this general framework with various explicit examples.

The huge literature on branching trees and the non-linear Fisher-KPP has a very long history
 both in mathematics \cite{1937,harris,mckean,kesten,bramson,bovier,maillard,Hesse,Cortines}
and in statistical physics \cite{spohn,simon,derrida,brunetLett,brunet,ramola1,ramola2,ramola3,mottishaw,brunet2017,satya}
with many applications to various areas with different perspectives involving either diffusing particles
or tree-indexed diffusion processes. In the present paper, we have chosen to remain focused on our present perspective of the $\Gamma$-valleys, and to recompute
in a self-contained pedestrian way the basic results needed to analyze their statistics, while some links with the other perspectives of the previous literature will be mentioned at the end of the conclusion.

The paper is organized as follows.
In section \ref{sec_nota}, we introduce the ideas and the notations that will be useful to analyze 
continuous random tree with a diffusive potential $u(.)$.
In section \ref{sec_finite}, we describe the interesting observables related to the eventual exit properties out  of the finite interval $[a, b]$ via the two boundaries. 
In section \ref{sec_infinite}, we adapt the analysis to the infinite interval $]-\infty, b]$,
where the two possibilities of extinction or forever-survival lead to the classification into confined/unconfined landscapes.
In section \ref{sec_valley}, the previous exit probabilities are used to characterize the statistical properties
of $\Gamma$-valleys of minimum $u_0$.
This general framework is then applied to two special cases, namely the Branching Brownian landscape
with unit diffusion coefficient $D(u)=1$ and constant branching rate $R(u)=R$,
either in the unconfined phase with the vanishing force $F(u)=0$ in section \ref{sec_BB},
or in the confined phase with the positive force $ f_* = \frac{5}{ \sqrt{6}} \sqrt{ R}  $
in section \ref{sec_BBintegrable}, since this special value \cite{KPPintegrable} leads to integrability via 
separation of variables as discussed in more details in Appendix \ref{app_Integrable}.
Our conclusions are summarized in section \ref{sec_conclusion}.


 \section{ Notations for continuous random tree with a diffusive potential $u(.)$     }  
 
 \label{sec_nota}
 
 In this section, we introduce the ideas and the notations that will be useful in the whole paper.

 \subsection{ Three parameters : the diffusion coefficient $D(u)$, the Ito force $F(u)$ and the branching rate $R(u)$} 
 
 The tree starts at the root at $x=0$ with potential $u(0)=0$ 
 and then grows with the following rules.
 For a branch existing at $x$ with the potential $u(x)$, 
 the evolution during $dx$ contains two possibilities :
 
 (i) With probability $R(u(x))dx$, there is a branching into two  
 branches with the same value $u(x)$ of the potential that will evolve independently afterwards.
 
 (ii) With the complementary probability $\left(1-R(u(x)) dx \right)$, 
 there is no branching
and the potential $u(x)$ evolves diffusively according to the
Ito Stochastic Differential Equation involving 
the Ito force $F(u)$
and the diffusion coefficient $D(u)$ 
\begin{eqnarray}
du(x) =  F( u(x) ) \ dx + \sqrt{ 2 D ( u(x) ) } \ dB(x)
 \label{Ito}
\end{eqnarray}
while $dB(x)$ represents the Brownian increment.


 \subsection{ With no branching $R(u)=0$ : Reminder on the one-dimensional case involving $D(u)$ and $F(u)$ } 

 \subsubsection{ The one-dimensional backward generator ${\cal G} $ and the scale function $s(u)$ annihilated by ${\cal G} $} 

When the branching rate $R(u)$ vanishes $R(u)=0$, one recovers the 
one-dimensional diffusive potential $u(x)$ characterized by the backward generator ${\cal G} $ 
\begin{eqnarray}
  {\cal G} \equiv  D(u)  \frac{\partial^2}{\partial u^2} +  F(u) \frac{\partial}{\partial u}  
\label{Generator1D}
\end{eqnarray}
that annihilates any constant in relation with the conservation of probability.
The independent non-constant solution annihilated by $  {\cal G} $
is called the scale function $s(u)$ 
\begin{eqnarray}
0 =  {\cal G} s(u)  =  D(u) s''(u)  + F(u) s'(u) \ \ \ \to \ \ \frac{ s''(u)}{s'(u) } = - \frac{ F(u)}{D(u) }
\ \ \ \to \ \ s'(u)  = s'(u_{ref}) e^{ - \int_{u_{ref}}^u du' \frac{ F(u')}{D(u') } }
\label{Generator1Dscalesu}
\end{eqnarray}
where $u_{ref}$ is some chosen reference value.

Let us give two simple examples :

(i) Any model with a vanishing Ito force $F(u)=0$ has the trivial scale function
\begin{eqnarray}
s(u)=u
\label{suu}
\end{eqnarray}

(ii) The Brownian motion with unit diffusion coefficient $D(u)=1$ and positive constant force $F(u)=f>0$  
has for scale function
 \begin{eqnarray}
 s(u) && = - e^{- fu}
 \begin{cases}
\displaystyle \opsimeq_{u \to + \infty} 0
 \\
\displaystyle  \opsimeq_{u \to - \infty} - \infty
 \end{cases}
 \nonumber \\
 s'(u) && =f  e^{-f u}
   \label{scaleBBf}
  \end{eqnarray}


 \subsubsection{Exit-probabilities $E^{\pm}_{[a,b]}(u)$ 
out of an interval $[a,b]$ via the boundary $b$ or via the boundary $a$
when starting at $u \in ]a,b[$ } 

As explained in detail in \cite{c_RGdiff,c_RGruntumble},
the basic building blocks to analyze 
the valleys structure of the one-dimensional potentials $u(x)$  
 at any scale $\Gamma$ are the exit-probabilities $E^{\pm}_{[a,b]}(u)$ 
out of an interval $[a,b]$ via the upper boundary $b$ or via the lower boundary $a$
for a starting point at $u \in ]a,b[$.
These exit probabilities can be written as
\begin{eqnarray}
E^+_{[a,b]}(u) && = \frac{ s(u)-s(a)}{s(b)-s(a) }
\nonumber \\
E^-_{[a,b]}(u) && = \frac{ s(b)-s(u)}{s(b)-s(a) } = 1 - E^+_{[a,b]}(u)
\label{Exits1D}
\end{eqnarray}
in terms of the scale function $s(u)$ of Eq. \ref{Generator1Dscalesu}
that is thus very useful to analyze the universality classes \cite{c_RGdiff,c_RGruntumble}.


\subsection{ Exit properties out of a finite interval $[a,b]$ for the descendants of a single branch starting at $u \in ]a,b[$ }

In the presence of the branching rate $R(u)>0$, the difference with the one-dimensional case recalled in the previous subsection is that one needs to take into account all the descendants
of a single initial branch starting at $u \in ]a,b[$. 
It is thus convenient to keep the length $x$ along the tree
that plays the role of time, in order to introduce three numbers:

(i) the number $N_a(x)$ of descendants
that have exited via the lower boundary $a$ before the time $x$;

(ii) the number $N_b(x)$ of descendants
that have exited via the upper boundary $b$ before the time $x$; 

(iii) the number $N(x)$ of descendants 
that are still alive inside the interval $ ]a,b[$ at time $x$, i.e. that have never touched the two boundaries up to time $x$.

To analyze the joint probability $P_x(N_a,N_b,N \vert u)$ of these three numbers $(N_a,N_b,N)$ at time $x$
for a single branch starting at potential $u \in ]a,b[$ at time $x=0$,
it is convenient to introduce the corresponding triple generating function
 \begin{eqnarray}
P^{[z_a,z_b,z]}_x( u) \equiv 
\sum_{N_a=0}^{+\infty} \sum_{N_b=0}^{+\infty} \sum_{N=0}^{+\infty}z_a^{N_a} z_b^{N_b} z^N
 P_x(N_a,N_b,N \vert u)
\label{TripleGen}
\end{eqnarray}
with the normalization for $z_a=z_b=z=1$
 \begin{eqnarray}
P^{[z_a=1,z_b=1,z=1]}_x( u) \equiv 
\sum_{N_a=0}^{+\infty} \sum_{N_b=0}^{+\infty} \sum_{N=0}^{+\infty}
 P_x(N_a,N_b,N \vert u) =1
\label{TripleGenNorma}
\end{eqnarray}

\subsubsection{ Non-linear differential equation satisfied by the generating 
function $P^{[z_a,z_b,z]}_x( u) $ } 

The standard method to analyze properties of branching trees is to write backward equations with respect to the initial condition. In the present case,
the generating function $P^{[z_a,z_b,z]}_x( u) $ 
evaluated when starting at time $0$ at potential $u$
can be compared with its evaluation when starting at the infinitesimal time $(dx)$ 
with the evolved dynamics during the initial time interval $[0,dx]$ :

(i) With probability $R(u) dx $, there is a branching into two independent copies :
the corresponding numbers of descendants exiting via each boundary or surviving add up,
so the new generating function is simply the square $\left( P^{[z_a,z_b,z]}_x( u) \right)^2 $ of the generating function $P^{[z_a,z_b,z]}_x( u) $ for a single copy.

(ii) With probability $\left(1-R(u) dx \right)$, there is no branching,
and the generating function then evolves with the one-dimensional backward generator ${\cal G} $ 
of Eq. \ref{Generator1D}.

Putting these two contributions together, one obtains that 
the generating function $P^{[z_a,z_b,z]}_x( u) $
 evolves with the non-linear differential equation
\begin{eqnarray}
\partial_x P^{[z_a,z_b,z]}_x( u) && = R(u) \left( P^{[z_a,z_b,z]}_x( u)  \right)^2 + \left[  {\cal G} - R(u) \right] P^{[z_a,z_b,z]}_x( u)
\nonumber \\
 && = \left[  D(u)  \frac{\partial^2}{\partial u^2} +   F(u) \frac{\partial}{\partial u}   \right] 
 P^{[z_a,z_b,z]}_x( u)   - R(u)P^{[z_a,z_b,z]}_x( u)  \left( 1-P^{[z_a,z_b,z]}_x( u)  \right)
\label{EqTripleGen}
\end{eqnarray}
with the initial condition involving a single surviving particle $N=1$ at $x=0$
\begin{eqnarray}
 P^{[z_a,z_b,z]}_{x=0}( u) && =z
\label{BCTripleGenInitial}
\end{eqnarray}
while the boundary conditions at $u=a$ and at $u=b$ involve the events $(N_a=1,N_b=0,N=0)$
and $(N_a=0,N_b=1,N=0)$ leading to
 \begin{eqnarray}
 P^{[z_a,z_b,z]}_x( u=a) && =z_a
 \nonumber \\
P^{[z_a,z_b,z]}_x( u=b) && =z_b
\label{BCTripleGen}
\end{eqnarray}

Since the parameters $z_a$ and $z_b$ only appear in the boundary conditions,
while $z$ only appears in the initial condition,
the non-linear equation of Eq. \ref{EqTripleGen} is satisfied by many simpler observables
corresponding to special cases, as will be discussed in further sections.


\subsubsection{ Fisher-KPP equation satisfied by
the complementary function $P^{[z_a,z_b,z]C}_x(u) \equiv 1-P^{[z_a,z_b,z]}_x( u)$}

Equivalently, the complementary function 
\begin{eqnarray}
P^{[z_a,z_b,z]C}_x(u) \equiv 1-P^{[z_a,z_b,z]}_x( u)
\label{Eczzz}
\end{eqnarray}
satisfies the famous Fisher-KPP equation,
where the term in $R(u)$ appears with the opposite sign
with respect to Eq. \ref{EqTripleGen}
\begin{eqnarray}
\partial_x P^{[z_a,z_b,z]C}_x(u) &&  = \left[  F(u) \frac{\partial}{\partial u}  + D(u)  \frac{\partial^2}{\partial u^2} \right] P^{[z_a,z_b,z]C}_x(u)  + R(u) P^{[z_a,z_b,z]C}_x(u) \left( 1- P^{[z_a,z_b,z]C}_x(u) \right) 
\label{EqEcTriple}
\end{eqnarray}
with the boundary conditions complementary to Eq. \ref{BCTripleGen}
 \begin{eqnarray}
 P^{[z_a,z_b,z]C}_x(u=a)  && =1-z_a
 \nonumber \\
P^{[z_a,z_b,z]C}_x(u=b)  && =1-z_b
\label{BCEcTriple}
\end{eqnarray}

So depending on the precise observable one is interested in, 
one has to consider one of the two non-linear differential equations \ref{EqTripleGen} or \ref{EqEcTriple}
that just differ by the sign in front of the term involving the branching rate $R(u)$.


\subsubsection{ Case $z=0$ corresponding to extinction at time $x$ (zero survival $N=0$ at time $x$)
and the limit of infinite time $x \to + \infty$ }

\label{subsec_survivalab}

The special case $z=0$ involves the probabilities $P_x( N_a,N_b, N=0 \vert u) $
with zero survival $N=0$ at time $x$
 \begin{eqnarray}
P_x^{[z_a,z_b,z=0]}(  u) = 
\sum_{N_a=0}^{+\infty} \sum_{N_b=0}^{+\infty} z_a^{N_a} z_b^{N_b} 
 P_x(N_a,N_b,N=0 \vert u)
\label{TripleGeninfinityz0}
\end{eqnarray}
The value 
for $z_a=z_b=1$ represents
the probability of extinction before time $x$ (zero survival $N=0$ at time $x$)
  \begin{eqnarray}
P_x^{[z_a=1,z_b=1,z=0]}(  u) = 
\sum_{N_a=0}^{+\infty} \sum_{N_b=0}^{+\infty} 
 P_x(N_a,N_b,N=0 \vert u)
\label{TripleGeninfinityz0zazb1}
\end{eqnarray}

For infinite time $x \to + \infty$, this probability of extinction (zero survival $N=0$ at infinite time)
can be either one or smaller
\begin{eqnarray}
P_{\infty}^{[z_a=1,z_b=1,z=0]}(  u) && = 
\sum_{N_a=0}^{+\infty} \sum_{N_b=0}^{+\infty} 
 P_{\infty}(N_a,N_b,N=0 \vert u)
 \label{ExtinctionFiniteInterval}
 \\
&& 
 \begin{cases}
 = 1 \ \text{ for every $u \in ]a,b[$ : all descendants have been absorbed by the boundaries}
\\
<1 \ \ \text{ some descendants can survive forever on the interval $]a,b[$ without touching the two boundaries }
\end{cases}
\nonumber
\end{eqnarray} 

To analyze the survival properties on $u \in ]a,b[$, it is useful to introduce  
the averaged number $N^{av}_x(u) $
of surviving descendants at time $x$
 that can be obtained from the generating function of Eq. \ref{TripleGen}
via
 \begin{eqnarray}
N^{av}_x(u) = \partial_z P_x^{[z_a=1,z_b=1,z]}(  u) \vert_{z=1}= 
\sum_{N_a=0}^{+\infty} \sum_{N_b=0}^{+\infty} \sum_{N=0}^{+\infty} N
 P_x(N_a,N_b,N \vert u)
\label{Navxab}
\end{eqnarray}
and that satisfies the linear equation obtained from Eq. \ref{EqTripleGen}
via derivation with respect to $z$
\begin{eqnarray}
\partial_x N^{av}_x(u)  && =\left[  {\cal G}  + R(u) \right] N^{av}_x(u)
\nonumber \\
&&  = \left[D(u)  \frac{\partial^2}{\partial u^2} +  F(u) \frac{\partial}{\partial u}    + R(u) 
\right] N^{av}_x(u)
\label{EqScab}
\end{eqnarray}
with the absorbing boundary conditions at $u=a$ and $u=b$ obtained from Eq. \ref{BCTripleGen}
 \begin{eqnarray}
 N^{av}_x (u=a)=0
 \nonumber \\
N^{av}_x (u=b)=0
\label{BCScab}
\end{eqnarray}

In the large-time limit $x \to + \infty$, the asymptotic behavior of the 
the averaged number $N^{av}_x(u) $
of surviving descendants
\begin{eqnarray}
 N^{av}_x(u) && \oppropto_{x \to + \infty} e^{ \Lambda x}
\label{EqSceigenab}
\end{eqnarray}
is governed by the highest eigenvalue $\Lambda$ of the differential operator on the right-hand side of Eq. \ref{EqScab} associated to the positive eigenvector $N_{\Lambda}(u) \geq 0$ satisfying
the absorbing B.C. at $u=a$ and $u=b$
\begin{eqnarray}
\Lambda N_{\Lambda}(u) && =\left[  {\cal G}  + R(u) \right] N_{\Lambda}(u)  
\nonumber \\
&&  = \left[D(u)  \frac{\partial^2}{\partial u^2} +  F(u) \frac{\partial}{\partial u}    + R(u) 
\right] N_{\Lambda}(u)
\ \ \ \text{ with  $N_{\Lambda}(u=a)=0$ and $N_{\Lambda}(u=b)=0$}
\label{EigenScab}
\end{eqnarray}
So the sign of the highest eigenvalue $\Lambda$ determines the fate of the population 
on the finite interval $]a,b[$
\begin{eqnarray}
 \begin{cases}
\Lambda <0  \ \text{:  Exponential convergence towards $N^{av}_{\infty}(u)=0$ (Extinction) so $P_{\infty}^{[z_a=1,z_b=1,z=0]}(  u)=1 $ }
\\
\Lambda >0 \ \text { : Exponential growth of the population (Eternal survival) so $P_{\infty}^{[z_a=1,z_b=1,z=0]}(  u)<1 $
}
\end{cases}
\label{FatePopab}
\end{eqnarray}

\subsubsection{Example of the Branching Brownian potential with drift  : $F(u)=f$ and $D(u)=1$ and $R(u)=R$ }

For the example of the Branching Brownian potential with drift  
corresponding to $F(u)=f$ and $D(u)=1$ and $R(u)=R$,
one can write explicitly the solution $ N^{av}_x(u) = e^{R x} S_x(u)$
where $S_x(u)$ is the survival probability of a single particle.
The asymptotic behavior for large time $x \to + \infty$
\begin{eqnarray}
N^{av}_x(u) \opsimeq_{x\to+\infty}
\frac{2\pi}{(b-a)^2} \left( \frac{1+e^{\frac{f}{2}(b-a)}}{\frac{f^2}{4}+\frac{\pi^2}{(b-a)^2}} \right) 
e^{-\frac{f}{2}(u-a)}\sin\left(\frac{\pi(u-a)}{b-a}\right)\; e^{\Lambda x}
\ \ \ {\rm with}\ \ \
\Lambda = R-\frac{f^2}{4}-\frac{\pi^2}{(b-a)^2}
\label{Nlarge}
\end{eqnarray}
is governed by the highest eigenvalue $\Lambda$,
and its sign determines the fate of the population. 
The discussion involves the critical force $f_c\equiv 2\sqrt R $
as follows :

(i) If $|f|\geq f_c\equiv 2\sqrt R$, then the highest eigenvalue is negative $\Lambda<0$ for any interval $]a,b[$ : 
 the averaged population decays exponentially towards extinction.

(ii) If $|f|<f_c$, the fate depends on the comparison between the size $(b-a)$ of the interval $]a,b[$ and the critical value
\begin{eqnarray}
L_c = \frac{2\pi}{\sqrt{4R-f^2}}
\label{Lc}
\end{eqnarray}
as follows :

(ii-smaller) For smaller intervals $(b-a)<L_c$, the highest eigenvalue is negative $\Lambda<0$ : 
the averaged population decays exponentially towards extinction.

(ii-bigger) For bigger intervals $(b-a)>L_c$, the highest eigenvalue is positive $\Lambda>0$ : the averaged population grows exponentially and survives forever.

\subsection{ Discussion }

In summary, when one wishes to generalize the steady exit properties out of an interval $]a,b[$ of Eq. \ref{Exits1D}
concerning one-dimensional diffusions corresponding vanishing branching rate $R(u)=0$,
the presence of branching $R(u)>0$ producing a random number of descendants
introduces two essential changes : 
one needs to take into account the random numbers $(N_a,N_b)$ absorbed at each boundary,
but one also needs to analyze whether the surviving population $N$ decays towards extinction or not,
and this may depend on the size $(b-a)$ of the interval as seen on the example of Eq. \ref{Lc}.
While the analysis of extinction or survival on the infinite interval $]-\infty,b]$ will be discussed in section \ref{sec_infinite}, we will focus in the next section
on extinction events $N=0$ at infinite times $x \to + \infty$ 
in order to characterize the joint statistics of the eventual exit numbers $(N_a,N_b)$
via steady equations.


\section{ Statistics of the eventual exit numbers $(N_a,N_b)$    
out of the interval $[a,b]$ when $N=0$ for $x \to + \infty$   }

\label{sec_finite}

In this section, we focus on the extinction events $N=0$ at infinite times $x \to + \infty$
in order to analyze the joint statistics of the numbers $(N_a,N_b)$ of descendants 
that have eventually exit the finite interval 
$[a,b]$ via the boundary $a$ or via the boundary $b$. 
So we are interested in observables that can be obtained from the generating function $ P^{[z_a,z_b,z=0]}_{x \to + \infty}( u)$ of Eq. \ref{TripleGen} for the special values $z=0$ and $x \to + \infty$, that selects zero survival $N=0$ at infinite time as discussed in detail in subsection \ref{subsec_survivalab}
 \begin{eqnarray}
 E^{[z_a,z_b]}_{[a,b]}( u) \equiv 
P^{[z_a,z_b,z=0]}_{x=+\infty}( u) \equiv 
\sum_{N_a=0}^{+\infty} \sum_{N_b=0}^{+\infty} z_a^{N_a} z_b^{N_b} 
 P_{\infty}(N_a,N_b,N=0 \vert u)
\label{DoubleGen}
\end{eqnarray}
This new notation drops the special values $z=0$ and $x \to + \infty$
but stresses explicitly the interval $[a,b]$, and it will be convenient to introduce similarly
the probabilities
\begin{eqnarray}
E_{[a,b]}(N_a,N_b \vert u) 
\equiv P_{\infty}(N_a ,N_b ,N=0 \vert u)
 \label{Eabproba}
\end{eqnarray}


\subsection{ Time-independent versions of the non-linear equations }

This generating function satisfies the time-independent version of the non-linear differential equation of Eq. \ref{EqTripleGen}
\begin{eqnarray}
0   = \left[  D(u)  \frac{\partial^2}{\partial u^2} +   F(u) \frac{\partial}{\partial u}   \right] 
 E^{[z_a,z_b]}_{[a,b]}( u)   - R(u)E^{[z_a,z_b]}_{[a,b]}( u)  \left( 1-E^{[z_a,z_b]}_{[a,b]}( u)  \right)
\label{EqDoubleGen}
\end{eqnarray}
while the same boundary conditions as Eq. \ref{BCTripleGen}
 \begin{eqnarray}
 E^{[z_a,z_b]}_{[a,b]}( u=a) && =z_a
 \nonumber \\
E^{[z_a,z_b]}_{[a,b]}( u=b) && =z_b
\label{BCDoubleGen}
\end{eqnarray}
Since the parameters $z_a$ and $z_b$ only appear in the boundary conditions,
the non-linear equation of Eq. \ref{EqDoubleGen} is satisfied by many simpler observables
corresponding to special cases as described in the following subsections.

Equivalently, the complementary function 
\begin{eqnarray}
E^{[z_a,z_b]C}_{[a,b]}(u) \equiv 1-E^{[z_a,z_b]}_{[a,b]}(u)
\label{Eczz}
\end{eqnarray}
satisfies the time-independent version of the Fisher-KPP equation \ref{EqEcTriple}
 with the opposite sign for the term in $R(u)$
with respect to Eq. \ref{EqDoubleGen}
\begin{eqnarray}
0 &&  = \left[  F(u) \frac{\partial}{\partial u}  + D(u)  \frac{\partial^2}{\partial u^2} \right] E^{[z_a,z_b]C}_{[a,b]}(u)  + R(u)E^{[z_a,z_b]C}_{[a,b]}(u) \left( 1-E^{[z_a,z_b]C}_{[a,b]}(u) \right) 
\label{EqEc}
\end{eqnarray}
with the boundary conditions complementary to Eq. \ref{BCDoubleGen}
 \begin{eqnarray}
 E^{[z_a,z_b]C}_{[a,b]}(u=a) && =1-z_a
 \nonumber \\
E^{[z_a,z_b]C}_{[a,b]}(u=b) && =1-z_b
\label{BCEc}
\end{eqnarray}


\subsection{ Comparison of models via the change of variables  
towards the one-dimensional scale function $s(u)$ }

\label{subsec_variablesu}

The rewriting of Eq. \ref{EqDoubleGen} for 
the generating function with the simplified notation $E_{[a,b]}(u) \equiv E^{[z_a,z_b]}_{[a,b]}( u)$
after dividing by the diffusion coefficient $D(u)$
\begin{eqnarray}
0 &&  = \left[ \frac{\partial^2}{\partial u^2} 
+ \frac{F(u)}{D(u)} \frac{\partial}{\partial u}   \right] E_{[a,b]}( u)
  - \frac{R(u)}{D(u)}E_{[a,b]}( u) \left( 1-E_{[a,b]}( u) \right) 
\label{EqE+divided}
\end{eqnarray}
shows that the equation
 depends only on the two ratios $\frac{F(u)}{D(u)} $ and $\frac{R(u)}{D(u)} $.
 For $R(u)=0$, one recovers the property that the exit probabilities depend only
 on the ratio $\frac{F(u)}{D(u)} $ via the scale function $s(u)$ of Eq. \ref{Generator1Dscalesu}.

Let us make the change of variables 
towards the one-dimensional scale function $s(u)$, where $E_{[a,b]}( u) $
becomes the function ${\tilde E}_{[s_a,s_b]}(s(u)) $,
with the corresponding links between their derivatives
\begin{eqnarray}
E_{[a,b]}( u) &&  = {\tilde E}_{[s_a,s_b]}(s(u))
\nonumber \\
\frac{\partial}{\partial u} E_{[a,b]}( u) &&  
= s'(u) \frac{\partial}{\partial s} {\tilde E}_{[s_a,s_b]}(s(u))
\nonumber \\
\frac{\partial^2}{\partial u^2} E_{[a,b]}( u) &&  
= s''(u) \frac{\partial}{\partial s} {\tilde E}_{[s_a,s_b]}(s(u))
+ [s'(u)]^2 \frac{\partial^2}{\partial s^2} {\tilde E}_{[s_a,s_b]}(s(u))
\label{E+su}
\end{eqnarray}
Using $\frac{F(u)}{D(u)} = - \frac{ s''(u)}{s'(u) } $ of Eq. \ref{Generator1Dscalesu}, one obtains that
Eq. \ref{EqE+divided}
reduces for the new function $ {\tilde E}_{[s_a,s_b]}(s)$ to
\begin{eqnarray}
 \frac{\partial^2}{\partial s^2} {\tilde E}_{[s_a,s_b]}(s)
 - {\tilde R}(s) {\tilde E}_{[s_a,s_b]}(s) \left( 1-{\tilde E}_{[s_a,s_b]}(s) \right) =0
 \ \ \ \text{with } \ \ {\tilde R}(s) \equiv \frac{R(u)}{D(u) [s'(u)]^2} \bigg\vert_{u=u(s)}
\label{EqE+inscale}
\end{eqnarray}
In conclusion, the new model in the new variable $s$ involves
 the unit diffusion coefficient ${\tilde D}(s)=1 $ and the 
 vanishing force $ {\tilde F}(s)=0$ 
 \begin{eqnarray}
{\tilde D}(s) &&=1
\nonumber \\
{\tilde F}(s) &&=0
\label{FDs}
\end{eqnarray}
so that the only remaining parameter is the new branching rate ${\tilde R}(s) $ of Eq. \ref{EqE+inscale}
as a function of the new variable $s$.

Another useful change of variables towards a reduced differential equation involving a single parameter is described in subsection \ref{subsec_weierstrassKy}
of Appendix.


\subsection{ All-Up generating function $E^{[z_b]+}_{[a,b]}( u) \equiv E^{[z_a=0,z_b]}_{[a,b]}( u)$ 
and All-Up probability $E^+_{[a,b]}(u)\equiv E^{[z_a=0,z_b=1]}_{[a,b]}( u)$ }

For the special case $z_a=0$, the generating function of Eq. \ref{DoubleGen}
 \begin{eqnarray}
 E^{[z_a=0,z_b]}_{[a,b]}( u) \equiv 
P^{[z_a=0,z_b,z=0]}_{x=+\infty}( u) \equiv 
 \sum_{N_b=1}^{+\infty}  z_b^{N_b} 
 P_{\infty}(N_a=0,N_b,N=0 \vert u)\equiv E^{[z_b]+}_{[a,b]}( u)
\label{E+refined}
\end{eqnarray}
only involves the probabilities $P_{\infty}(N_a=0,N_b,N=0 \vert u) $ 
with $N_a=0=N$
and will thus be called the All-Up generating function $E^{[z_b]+}_{[a,b]}( u)$
of the number $N_b=1,2,..+\infty$ of descendants exiting via the upper boundary $b$.

The All-Up generating function $E^{[z_b]+}_{[a,b]}( u)$ satisfies the non-linear Eq. \ref{EqDoubleGen},
while the 
boundary conditions of Eq. \ref{BCDoubleGen} become
 \begin{eqnarray}
 E^{[z_b]+}_{[a,b]}( u=a) && =0
 \nonumber \\
E^{[z_b]+}_{[a,b]}( u=b) && =z_b
\label{BCE+refined}
\end{eqnarray}

The All-Up probability corresponds to the special case $z_b=1$ in Eq. \ref{E+refined}
 \begin{eqnarray}
E^{+}_{[a,b]}( u) =E^{[z_b=1]+}_{[a,b]}( u)
  =P^{[z_a=0,z_b=1,z=0]}_{x=+\infty}( u) \equiv 
 \sum_{N_b=1}^{+\infty}   
 P_{\infty}(N_a=0,N_b,N=0 \vert u)
\label{E+}
\end{eqnarray}



To analyze the properties of valleys in sections \ref{sec_valley}, it is useful to introduce the two partials derivatives with respect to $u$ evaluated at the two boundaries $u=a$ and $u=b$
 \begin{eqnarray}
 e^{[z_b]+}_{[a,b]} 
 \equiv  \partial_u E^{[z_b]+}_{[a,b]}(u)\vert_{u=a}
 = \sum_{N_b=1}^{+\infty} z_b^{N_b} 
\partial_u 
 P_{\infty}(N_a=0,N_b,N=0 \vert u)\vert_{u=a}
 \label{e+abz}
\end{eqnarray}
and
 \begin{eqnarray}
 \lambda^{[z_b]+}_{[a,b]} 
 \equiv  \partial_u E^{[z_b]+}_{[a,b]}(u)\vert_{u=b}
 =  \sum_{N_b=1}^{+\infty} z_b^{N_b} 
\partial_u  P_{\infty}(N_a=0,N_b,N=0 \vert u)\vert_{u=b}
 \label{lambda+abz}
\end{eqnarray}

In particular for $z_b=1$, the upward rate
 \begin{eqnarray}
 e^+_{[a,b]} 
 \equiv  \partial_u E^+_{[a,b]}(u)\vert_{u=a}
 \label{e+ab}
\end{eqnarray}
governs the expansion of the All-Up probability $E^+_{[a,b]}(u)$ when $u=a+\epsilon$
around the vanishing boundary condition at $u=a$  of Eq. \ref{BCE+refined}
\begin{eqnarray}
 E^+_{[a,b]}(a+\epsilon) 
  = \epsilon e^+_{[a,b]}  + O(\epsilon^2)
\label{E+eps}
\end{eqnarray}
while the expansion of the All-Up probability $E^+_{[a,b]}(u)$ when $u=b-\epsilon$
around the unity boundary condition at $u=b$  of Eq. \ref{BCE+refined}
\begin{eqnarray}
 E^+_{[a,b]}(b-\epsilon) 
  = 1- \epsilon \lambda^+_{[a,b]}  + O(\epsilon^2)
\label{E+epsleakexpansion}
\end{eqnarray}
is governed by the leak rate
 \begin{eqnarray}
 \lambda^+_{[a,b]} 
 \equiv  \partial_u E^+_{[a,b]}(u)\vert_{u=b}
 \label{lambda+ab}
\end{eqnarray}


\subsection{ Single-Down generating function $E^{[z_b]-}_{[a,b]}( u) \equiv \partial_{z_a}E^{[z_a,z_b]}_{[a,b]}( u) \vert_{z_a=0}$ 
and Single-Down probability $E^-_{[a,b]}(u)\equiv \partial_{z_a}E^{[z_a,z_b=1]}_{[a,b]}( u) \vert_{z_a=0}$ }

The Single-Down generating function
 \begin{eqnarray}
 E^{[z_b]-}_{[a,b]}( u) \equiv
\partial_{z_a} E^{[z_a,z_b]}_{[a,b]}( u) \vert_{z_a=0} = 
 \sum_{N_b=0}^{+\infty}  z_b^{N_b} 
 P_{\infty}(N_a=1,N_b,N=0 \vert u)
\label{E-Gen}
\end{eqnarray}
involves the probabilities $P_{\infty}(N_a=1,N_b,N=0 \vert u) $ with $N_a=1$ and $N=0$,
while the normalization for $z_b=1$ will be called the Single-Down probability
 \begin{eqnarray}
 E^{-}_{[a,b]}( u) \equiv E^{[z_b=1]-}_{[a,b]}( u) =
 \sum_{N_b=0}^{+\infty} 
 P_{\infty}(N_a=1,N_b,N=0 \vert u)
\label{E-}
\end{eqnarray}


\subsubsection{ Equation satisfied by the Single-Down generating function $E^{[z_b]-}_{[a,b]}( u) $  }

The derivative with respect to $z_a$ of $E^{[z_a,z_b]}_{[a,b]}( u) $ in Eq. \ref{E-Gen}
yields that $E^{[z_b]-}_{[a,b]}( u) $ satisfies the linear equation
\begin{eqnarray}
0  = \left[  D(u)  \frac{\partial^2}{\partial u^2} +   F(u) \frac{\partial}{\partial u}  
- R(u) + 2 R(u) E^{[z_b]+}_{[a,b]}( u) \right] 
 E^{[z_b]-}_{[a,b]}( u)   
\label{EqE-Gen}
\end{eqnarray}
where the All-Up generating function $E^{[z_b]+}_{[a,b]}( u) $ appears multiplicatively,
while the boundary conditions obtained from Eq. \ref{BCDoubleGen}
read
 \begin{eqnarray}
 E^{[z_b]-}_{[a,b]}( u=a)   && =1
 \nonumber \\
E^{[z_b]-}_{[a,b]}( u=b)   && =0
\label{BCE-refined}
\end{eqnarray}

Here also it will be useful to introduce the partial derivative with respect to $u$ evaluated at $u=b$
\begin{eqnarray}
 e^{[z_b]-}_{[a,b]} 
 \equiv  - \partial_u E^{[z_b]-}_{[a,b]}(u)\vert_{u=b}
 \label{e-abz}
\end{eqnarray}
that governs the expansion for $u=b-\epsilon$ around the vanishing boundary condition of Eq. \ref{BCE-refined}
\begin{eqnarray}
 E^{[z_b]-}_{[a,b]}(u=b-\epsilon) 
  = \epsilon e^{[z_b]-}_{[a,b]}  + O(\epsilon^2)
\label{E-epsz}
\end{eqnarray}


\subsubsection{ Rewriting $E^{[z_b]-}_{[a,b]}(u) $ in terms of $ E^{[z_b]+}_{[a,b]}(u)$ }

The partial derivative with respect to the lower boundary $a$
 \begin{eqnarray}
A^{[z_b]+}_{[a,b]}(u) \equiv \partial_a E^{[z_b]+}_{[a,b]}(u) 
 \label{A+}
\end{eqnarray}
satisfies the differential equation obtained by deriving Eq. \ref{EqDoubleGen}
with respect to $a$
\begin{eqnarray}
0 &&  = \left[  F(u) \frac{\partial}{\partial u}  + D(u)  \frac{\partial^2}{\partial u^2} \right] A^{[z_b]+}_{[a,b]}(u)- R(u)A^{[z_b]+}_{[a,b]}(u)
  + 2R(u)E^{[z_b]+}_{[a,b]}(u) A^{[z_b]+}_{[a,b]}(u) 
\label{EqE+deria}
\end{eqnarray}
that coincides with the differential Eq. \ref{EqE-Gen}
satisfied by $E^{[z_b]-}_{[a,b]}(u) $.
The boundary conditions of Eq. \ref{BCE+refined}
yield via derivation with respect to $a$
 \begin{eqnarray}
0 && = \partial_a  E^{[z_b]+}_{[a,b]}(u=b)  =A^{[z_b]+}_{[a,b]}(b)
 \nonumber \\
0 && = \partial_a \left(E^{[z_b]+}_{[a,b]}(u=a) \right)  =
\partial_a E^{[z_b]+}_{[a,b]}(u) \vert_{u=a}
+ \partial_u E^{[z_b]+}_{[a,b]}(u) \vert_{u=a}
= A^{[z_b]+}_{[a,b]}(a) + e^{[z_b]+}_{[a,b]}
\label{BCE+deria}
\end{eqnarray}
The comparison with Eq. \ref{BCE-refined}
shows that both $A^{[z_b]+}_{[a,b]}(u) $ and $E^{[z_b]-}_{[a,b]}(u) $
vanish for $u=b$, and that
 the only difference is their boundary values at $u=a$
\begin{eqnarray}
E^{[z_b]-}_{[a,b]}(u=a) && =1
 \nonumber \\
A^{[z_b]+}_{[a,b]}(u=a) && = - e^{[z_b]+}_{[a,b]}
\label{BCE+deriadiff}
\end{eqnarray}
so that the two solutions are simply proportional
\begin{eqnarray}
A^{[z_b]+}_{[a,b]}(u) && = - e^{[z_b]+}_{[a,b]}E^{[z_b]-}_{[a,b]}(u)
\label{Az-}
\end{eqnarray}

The final result is thus that $E^{[z_b]-}_{[a,b]}(u) $ can be computed from $ E^{[z_b]+}_{[a,b]}(u)$ as
\begin{eqnarray}
E^{[z_b]-}_{[a,b]}(u) = - \frac{A^{[z_b]+}_{[a,b]}(u) }{e^{[z_b]+}_{[a,b]} }
= - \frac{\partial_a E^{[z_b]+}_{[a,b]}(u) }{e^{[z_b]+}_{[a,b]} }
\label{E-fromE+partial}
\end{eqnarray}
so that one does not need to solve Eq. \ref{EqE-Gen}
once $ E^{[z_b]+}_{[a,b]}(u)$ is known.


\subsubsection{ Rewriting $e^{[z_b]-}_{[a,b]} $ in terms of $ e^{[z_b]+}_{[a,b]}$ }

The derivative with respect to $z_b$ of the generating function $ E^{[z_b]+}_{[a,b]}(u)$ 
 \begin{eqnarray}
\psi^{[z_b]+}_{[a,b]}(u) \equiv \partial_{z_b} E^{[z_b]+}_{[a,b]}(u)
\label{Psidef}
\end{eqnarray}
satisfies the differential equation obtained by differentiating Eq. \ref{EqDoubleGen} with respect to $z_b$
\begin{eqnarray}
0 
 && = \left[  F(u) \frac{\partial}{\partial u}  + D(u)  \frac{\partial^2}{\partial u^2} \right] \psi^{[z_b]+}_{[a,b]}(u)  
 - R(u)\psi^{[z_b]+}_{[a,b]}(u) 
 +2 R(u)  E^{[z_b]+}_{[a,b]}(u) \psi^{[z_b]+}_{[a,b]}(u) 
\label{EqE+refinedderipsi}
\end{eqnarray}
that coincides with the differential equation of Eq. \ref{EqE-Gen}
satisfied by $E^{[z_b]-}_{[a,b]}(u) $,
while the boundary conditions obtained from Eq. \ref{BCE+refined}
 \begin{eqnarray}
 \psi^{[z_b]+}_{[a,b]}(u=b) && =1
 \nonumber \\
\psi^{[z_b]+}_{[a,b]}(u=a) && =0
\label{BCE+refinedderipsi}
\end{eqnarray}
are different from the boundary conditions of Eq. \ref{BCE-refined}
satisfied by $E^{[z_b]-}_{[a,b]}(u) $.

Since $\psi^{[z_b]+}_{[a,b]}(u) $ and $E^{[z_b]-}_{[a,b]}(u) $ are two independent solutions of the same linear differential equation, it is useful to introduce
their wronskian
 \begin{eqnarray}
w^{[z_b]}_{[a,b]} (u) \equiv E^{[z_b]-}_{[a,b]}(u) \partial_u \psi^{[z_b]+}_{[a,b]}(u) 
- \psi^{[z_b]+}_{[a,b]}(u) \partial_u E^{[z_b]-}_{[a,b]}(u)
\label{wronskian}
\end{eqnarray}
Its derivative
 \begin{eqnarray}
\partial_u w^{[z_b]}_{[a,b]} (u) && = E^{[z_b]-}_{[a,b]}(u) \partial^2_u \psi^{[z_b]+}_{[a,b]}(u) 
- \psi^{[z_b]+}_{[a,b]}(u) \partial^2_u E^{[z_b]-}_{[a,b]}(u)
= - \frac{F(u)}{D(u)} w^{[z_b]}_{[a,b]} (u)
\label{wronskianderi}
\end{eqnarray}
satisfies the same first-order differential equation as the derivative $s'(u)$ of
the one-dimensional scale function $s(u)$ (see Eq. \ref{Generator1Dscalesu}),
so that the appropriate generalized wronskian that is independent of $u$ reads
 \begin{eqnarray}
W^{[z_b]}_{[a,b]} (u) \equiv \frac{w^{[z_b]}_{[a,b]} (u)}{s'(u)} = W^{[z_b]}_{[a,b]}
\ \ \ \text{ independent of $u$ }
\label{wronskianconserved}
\end{eqnarray}
Its value can be evaluated at $u=a$ and at $u=b$
using the boundary conditions of Eqs \ref{BCE-refined}
and \ref{BCE+refinedderipsi}
and using the definitions of the slopes of Eqs \ref{e+abz}
and \ref{e-abz}
 \begin{eqnarray}
W^{[z_b]}_{[a,b]} && = W^{[z_b]}_{[a,b]} (u=a) 
= \frac{ \partial_u \psi^{[z_b]+}_{[a,b]}(u) \vert_{u=a}}{s'(a)} 
= \frac{ \partial_{z_b} \partial_u E^{[z_b]+}_{[a,b]}(u)\vert_{u=a}}{s'(a)} 
= \frac{ \partial_{z_b} e^{[z_b]+}_{[a,b]}}{s'(a)} 
\nonumber \\
W^{[z_b]}_{[a,b]} && = W^{[z_b]}_{[a,b]} (u=b) 
= - \frac{  \partial_u E^{[z_b]-}_{[a,b]}(u) \vert_{u=b} }{s'(b)} 
= \frac{  e^{[z_b]-}_{[a,b]} }{s'(b)} 
\label{wronskianconservedab}
\end{eqnarray}
The identification between the two expressions yields that 
$ e^{[z_b]-}_{[a,b]}$ can be obtained from $e^{[z_b]+}_{[a,b]} $ via
 \begin{eqnarray}
 e^{[z_b]-}_{[a,b]}
= \frac{ s'(b)}{s'(a)} \partial_{z_b} e^{[z_b]+}_{[a,b]}
\label{identitye-e+}
\end{eqnarray}

The conclusion is thus that all the Single-Down properties can be obtained from the All-Up properties.

\subsection{ Simpler observables satisfying linear equations }

\label{subsec_linear}

Since the non-linear equations of Eqs \ref{EqDoubleGen} or \ref{EqEc}
cannot be solved explicitly in most models, it is useful to identify
some simpler observables that satisfy linear equations.

\subsubsection{ The probability $P_{\infty}(N_a=0,N_b=1,N=0 \vert u)$ 
to see a single exit via the upper boundary}

Plugging  the expansion in $z_b$ of the generating function of Eq. \ref{E+refined} 
\begin{eqnarray}
E^{[z_b]+}_{[a,b]}( u) 
 = z_b P_{\infty}(N_a=0,N_b=1,N=0 \vert u) + O(z_b^2)
\label{E+refinedexpansion}
\end{eqnarray}
into the non-linear differential Eq. \ref{EqDoubleGen}
yields that the probability $P_{\infty}(N_a=0,N_b=1,N=0 \vert u) $ satisfies the linear equation
\begin{eqnarray}
0 
 && = \left[ D(u)  \frac{\partial^2}{\partial u^2} + F(u) \frac{\partial}{\partial u}   - R(u)\right] 
 P_{\infty}(N_a=0,N_b=1,N=0 \vert u)
\label{EqE+refinedz}
\end{eqnarray}
corresponding to the diffusion of parameters $[D(u),F(u)]$
in the presence of the killing rate $R(u)$, since any branching event
  is forbidden here,
while the boundary conditions obtained from Eq. \ref{BCE+refined} read
 \begin{eqnarray}
 P_{\infty}(N_a=0,N_b=1,N=0 \vert u=b) && =1
 \nonumber \\
P_{\infty}(N_a=0,N_b=1,N=0 \vert u=a) && =0
\label{BCE+refinedz}
\end{eqnarray}

The decomposition of Eq. \ref{E+} yields that
$P_{\infty}(N_a=0,N_b=1,N=0 \vert u)  $
is always a lower bound for the All-Up-Exit probability $E^+_{[a,b]}( u)$
 \begin{eqnarray}
E^{+}_{[a,b]}( u)  \geq P_{\infty}(N_a=0,N_b=1,N=0 \vert u)
\label{E+borne}
\end{eqnarray}


\subsubsection{ Linear equations satisfied by the averaged values $N_a^{av}(u)$ and $N_b^{av}(u) $
in the extinction region where $E^{[z_a=1,z_b=1]}_{[a,b]}( u) =1$ }

The averaged values of $N_a$ and of $N_b$ when starting at $u$ can be obtained from the generating function
$E^{[z_a,z_b]}_{[a,b]}( u)$ of Eq. \ref{DoubleGen}
 via
 \begin{eqnarray}
N_a^{av}(u) && = \partial_{z_a} E^{[z_a,z_b]}_{[a,b]}( u) \vert_{z_a=1,z_b=1} 
=\sum_{N_a=0}^{+\infty} \sum_{N_b=0}^{+\infty} N_a   P_{\infty}(N_a,N_b,N=0 \vert u)
\nonumber \\
N_b^{av}(u) && = \partial_{z_b} E^{[z_a,z_b]}_{[a,b]}( u) \vert_{z_a=1,z_b=1} 
=\sum_{N_a=0}^{+\infty} \sum_{N_b=0}^{+\infty} N_b   P_{\infty}(N_a,N_b,N=0 \vert u)
\label{Averaged}
\end{eqnarray}
In the extinction region where $E^{[z_a=1,z_b=1]}_{[a,b]}( u) =1$,
they satisfy the linear equation obtained from Eq. \ref{EqDoubleGen}
\begin{eqnarray}
0 &&  = \left[  D(u)  \frac{\partial^2}{\partial u^2} +   F(u) \frac{\partial}{\partial u} +R(u)  \right] N_a^{av}(u)
\nonumber \\
0 && = \left[  D(u)  \frac{\partial^2}{\partial u^2} +   F(u) \frac{\partial}{\partial u} +R(u)  \right] N_b^{av}(u) 
\label{EqAveraged}
\end{eqnarray}
with their respective boundary conditions obtained from Eq. \ref{BCDoubleGen}
 \begin{eqnarray}
 N_a^{av}( u=a) && =1
 \nonumber \\
N_a^{av}( u=b) && =0
\label{BCNaav}
\end{eqnarray}
and
 \begin{eqnarray}
 N_b^{av}( u=a) && =0
 \nonumber \\
N_b^{av}( u=b) && =1
\label{BCNbav}
\end{eqnarray}


\subsection{ Discussion   }

In this section, we have focused
on extinction events $N=0$ at infinite times $x \to + \infty$ 
in order to characterize the joint statistics of the eventual exit numbers $(N_a,N_b)$
via steady equations. So the various discussed observables can be considered as the closest  
generalizations of the steady exit properties out of an interval $]a,b[$ of Eq. \ref{Exits1D}
concerning one-dimensional diffusions corresponding vanishing branching rate $R(u)=0$.


\section{ Exit properties  
out of the infinite interval $]-\infty,b]$ : Extinction or Survival   }

\label{sec_infinite}

Up to now, we have discussed the exit properties  
out of the finite interval $[a,b]$ for all the descendants of a single branch starting at $u \in ]a,b[$.
However when the lower boundary becomes infinite $a \to - \infty$,
one needs to adapt the previous framework without the number $N_a$.


\subsection{ Joint probability $P_x( N,N_b \vert u)$ at 'time' $x$ of the number $N$ of living descendants 
and of the number $N_b$ of absorbed descendants at $b$
 for a single branch starting at potential $u \in ]-\infty,b[$ at time $x=0$ }

To analyze this joint probability $P_x( N,N_b \vert u)$, 
it is convenient to introduce the generating function
 \begin{eqnarray}
P_x^{[z,z_b]}(  u) \equiv 
\sum_{N=0}^{+\infty} \sum_{N_b=0}^{+\infty} z^{N} z_b^{N_b} P_x( N,N_b \vert u)
\label{DoubleGeninfinity}
\end{eqnarray}
that satisfies Eq. \ref{EqTripleGen}
 \begin{eqnarray}
\partial_x P_x^{[z,z_b]}(  u) 
 = \left[  D(u)  \frac{\partial^2}{\partial u^2} +   F(u) \frac{\partial}{\partial u}   \right] 
 P_x^{[z,z_b]}(  u)   - R(u)P_x^{[z,z_b]}(  u) + R(u) \left( P_x^{[z,z_b]}(  u)  \right)^2
\label{EqDoubleGentime}
\end{eqnarray}
while $z_b$ only appears in the boundary condition of Eq. \ref{BCTripleGen}
 \begin{eqnarray}
P_x^{[z,z_b]}(  u=b)  =z_b
\label{BCDoubleGentime}
\end{eqnarray}
and $z$ only appears in the initial condition at time $x=0$ of Eq. \ref{BCTripleGenInitial}
 \begin{eqnarray}
P_{x=0}^{[z,z_b]}(  u)  = z
\label{BCDoubleGentimeinitial}
\end{eqnarray}


\subsubsection{ Case $z=0$  to analyze the probability of extinction at time $x$ (zero survival $N=0$ at time $x$) }

The special case $z=0$ involves the probabilities $P_x( N=0,N_b \vert u) $
where all descendants have been absorbed before the time $x$
 \begin{eqnarray}
P_x^{[z=0,z_b]}(  u) = 
 \sum_{N_b=0}^{+\infty}  z_b^{N_b} P_x( N=0,N_b \vert u)
\label{DoubleGeninfinityz0}
\end{eqnarray}
The value 
for $z_b=1$ represents
the probability of extinction before time $x$ (zero survival $N=0$ at time $x$)
 \begin{eqnarray}
P_x^{[z=0,z_b=1]}(  u) = 
 \sum_{N_b=0}^{+\infty}   P_x( N=0,N_b \vert u)
\label{DoubleGeninfinityz0zb1}
\end{eqnarray}

\subsubsection{ Case $z=0$ and $x \to + \infty$  to analyze the probability of extinction at infinite time }

For infinite time $x \to + \infty$, Eq. \ref{DoubleGeninfinityz0} becomes
 the All-Up generating function that generalizes Eq. \ref{E+refined} concerning finite intervals
 \begin{eqnarray}
 P^{[z_b]+}_{]-\infty,b]}( u) = P_{\infty}^{[z=0,z_b]}(  u) = 
 \sum_{N_b=1}^{+\infty}  z_b^{N_b} P_{\infty}( N=0,N_b \vert u)
  = z_b P_{\infty}( N=0,N_b=1 \vert u) +O(z_b^2)
\label{E+refinedinfty}
\end{eqnarray}
where the first term of order $z_b$ involves the probability $P_{\infty}( N=0,N_b=1 \vert u) $
of a single descendant $N_b=1$ reaching $b$, that satisfies the linear equation analogous to Eq. \ref{EqE+refinedz}
\begin{eqnarray}
0
 && = \left[  F(u) \frac{\partial}{\partial u}  + D(u)  \frac{\partial^2}{\partial u^2} - R(u)\right] 
 P_{\infty}( N=0,N_b=1 \vert u)  
\label{EqE+singleNb}
\end{eqnarray}
with the boundary condition at $u=b$
 \begin{eqnarray}
 P_{\infty}( N=0,N_b=1 \vert u=b)&& =1
\label{BCE+refinedN0Nb1}
\end{eqnarray}

The value of Eq. \ref{E+refinedinfty}
 for $z_b=1$ represents the All-Up probability $P^{+}_{]-\infty,b]}( u) $
that can be also interpreted as the probability of extinction (zero survival $N=0$ at infinite time)
\begin{eqnarray}
P^{+}_{]-\infty,b]}( u) && \equiv P^{[z_b=1]+}_{]-\infty,b]}( u)  =
 \sum_{N_b=1}^{+\infty}  P_{\infty}( N=0,N_b \vert u)
\nonumber \\
&& 
 \begin{cases}
 = 1 \ \text{ for every $u<b$ : all descendants will eventually reach the potential $b$ (Extinction)}
 \\ \ \ \ \ \ \ \text{ i.e. the landscape is 'confined' below the potential $b$}
\\
<1 \ \ \text{ some descendants of $u$ never reach the potential $b$ (Eternal Survival) }
\\ \ \ \ \ \ \ \text{ i.e. the landscape is 'unconfined' below the potential $b$}
\end{cases}
\label{Confined}
\end{eqnarray} 

As in Eq. \ref{E+borne}, the probability $P_{\infty}( N=0,N_b=1 \vert u) $ 
of Eq. \ref{EqE+singleNb}
is always a lower bound for the All-Up probability $P^{+}_{]-\infty,b]}( u) $
 \begin{eqnarray}
P^{+}_{]-\infty,b]}( u) && \equiv P^{[z_b=1]+}_{]-\infty,b]}( u)  =
 \sum_{N_b=1}^{+\infty}  P_{\infty}( N=0,N_b \vert u) \geq P_{\infty}( N=0,N_b=1 \vert u)
\label{E+borneinfty}
\end{eqnarray}


\subsection{ Survival properties on $u \in ]-\infty,b[$ with an
absorbing boundary condition at $u=b$  }

To analyze the survival properties on $u \in ]-\infty,b[$, it is convenient
to focus on the averaged number $N^{av}_x(u) $
of surviving descendants at time $x$
 that can be obtained from the generating function of Eq. \ref{DoubleGeninfinity}
via
 \begin{eqnarray}
N^{av}_x(u) = \partial_z P_x^{[z,z_b=1]}(  u) \vert_{z=1}= 
\sum_{N=0}^{+\infty} \sum_{N_b=0}^{+\infty} N  P_x( N,N_b \vert u)
\label{Navx}
\end{eqnarray}
and that satisfies the linear equation obtained from Eq. \ref{EqDoubleGentime}
via derivation with respect to $z$
\begin{eqnarray}
\partial_x N^{av}_x(u)  && =\left[  {\cal G}  + R(u) \right] N^{av}_x(u)
\nonumber \\
&&  = \left[D(u)  \frac{\partial^2}{\partial u^2} +  F(u) \frac{\partial}{\partial u}    + R(u) 
\right] N^{av}_x(u)
\label{EqSc}
\end{eqnarray}
with the absorbing boundary condition at $u=b$ 
 \begin{eqnarray}
N^{av}_x (u=b)=0
\label{BCSc}
\end{eqnarray}


\subsubsection{ Criterion based on the largest eigenvalue 
$\Lambda$ governing the asymptotic behavior $ N^{av}_x(u) $ for large $x$  }

In the large-time limit $x \to + \infty$, the asymptotic behavior of the 
the averaged number $N^{av}_x(u) $
of surviving descendants
\begin{eqnarray}
 N^{av}_x(u) && \oppropto_{x \to + \infty} e^{ \Lambda x}
\label{EqSceigen}
\end{eqnarray}
is governed by the highest eigenvalue $\Lambda$ of the differential operator on the right-hand side of Eq. \ref{EqSc} associated to the positive eigenvector $N_{\Lambda}(u) \geq 0$ satisfying
the absorbing B.C. at $b$
\begin{eqnarray}
\Lambda N_{\Lambda}(u) && =\left[  {\cal G}  + R(u) \right] N_{\Lambda}(u)  
\nonumber \\
&&  = \left[D(u)  \frac{\partial^2}{\partial u^2} +  F(u) \frac{\partial}{\partial u}    + R(u) 
\right] N_{\Lambda}(u)
\ \ \ \text{ with } N_{\Lambda}(u=b)=0
\label{EigenSc}
\end{eqnarray}
So the sign of the highest eigenvalue $\Lambda$ determines the fate of the population :
\begin{eqnarray}
 \begin{cases}
\Lambda <0  \ \text{:  Exponential convergence towards $N^{av}_{\infty}(u)=0$ (Extinction) so $P^+_{]-\infty,b]}(u)=1 $ [Confined]}
\\
\Lambda >0 \ \text { : Exponential growth of the population (Eternal survival) so $P^+_{]-\infty,b]}(u)<1 $
[Unconfined]}
\end{cases}
\label{FatePop}
\end{eqnarray}

Note that on the infinite interval $]-\infty,b[$, the spectrum of the differential operator of Eq. \ref{EigenSc}
may be continuous:
the 'highest eigenvalue' $\Lambda$ should be then understood as the upper edge of the spectrum,
where the exponential factor $e^{\Lambda x}$ can be accompanied by a power-law prefactor in $x$.
Let us describe an illustrative example in the next subsection.


\subsubsection{Example of the Branching Brownian potential with drift  : $F(u)=f$ and $D(u)=1$ and $R(u)=R$ }

\label{SurvivalBBf}

For the example of the Branching Brownian potential with drift  
corresponding to $F(u)=f$ and $D(u)=1$ and $R(u)=R$,
one can write explicitly the solution $ N^{av}_x(u) = e^{R x} S_x(u)$
where $S_x(u)$ is the survival probability of a single particle
that can be computed via the method of images.
For large time $x \to + \infty$, the corresponding
asymptotic behaviors depend on the sign of the drift $f$
\begin{eqnarray}
N^{av}_x(u)
\opsimeq_{x \to + \infty} 
 \begin{cases}
\frac{ 4 (b-u) e^{ \frac{f}{2} (b-u) } }{ f^2 \sqrt{4 \pi } x^{\frac{3}{2}} } e^{ \left( R- \frac{f^2}{4} \right) x}  \ & \text{with the growth rate $\Lambda=R- \frac{f^2}{4} $ for $f>0$}
\\
\frac{ (b-u) e^{R x} }{\sqrt{ \pi x} } \ & \text {with the growth rate $\Lambda=R $ for $f=0$ }
\\
(1- e^{- \vert f \vert (b-u) } ) e^{R x}  \ & \text{with the growth rate $\Lambda=R $ for $f<0$ } 
\end{cases}
\label{DurvivalDrift}
\end{eqnarray}
Note that in this example, the spectrum is continuous : 
for $f>0$, Eq. \ref{DurvivalDrift} involves the upper edge $\Lambda=R- \frac{f^2}{4}$ and the power-law prefactor $x^{-\frac{3}{2}}$;
for $f=0$, Eq. \ref{DurvivalDrift} involves the upper edge $\Lambda=R$ and the power-law prefactor $x^{-\frac{1}{2}}$.

The conclusion is that the fate of the population of Eq. \ref{FatePop}
displays a transition at the critical drift 
$f_c \equiv 2 \sqrt{R}$ :
\begin{eqnarray}
 \begin{cases}
\Lambda <0  \ \text{for $f> f_c \equiv 2 \sqrt{R}$ : Exponential extinction so $P^+_{]-\infty,b]}(u)=1 $ [Confined]}
\\
\Lambda =0  \ \text{ for $f= f_c \equiv 2 \sqrt{R} $ : Algebraic extinction so $P^+_{]-\infty,b]}(u)=1 $
 [Confined]} 
\\
\Lambda >0 \ \text { for $f< f_c \equiv 2 \sqrt{R}$ : Eternal survival so $P^+_{]-\infty,b]}(u)<1 $  [Unconfined]}
\end{cases}
\label{FatePopBrownian}
\end{eqnarray}

This transition at $f_c = 2 \sqrt{R}$ for the Branching Brownian motion in the presence of an absorbing boundary goes back to Kesten \cite{kesten}.


\subsection{ Criterion based on the oscillating or non-oscillating behavior of the solution $N_0(u) $ associated to the vanishing eigenvalue $\lambda=0$  }

\subsubsection{ Criterion in the initial variable $u$  }

Since one is not interested in the precise value of the highest eigenvalue $\Lambda$ of Eq. \ref{EigenSc}
but only on its sign that determines the fate of the population of Eq. \ref{FatePop},
one can analyze instead the solution $N_0(u) $ 
associated to the vanishing eigenvalue $\lambda =0 $ in Eq. \ref{EigenSc}
\begin{eqnarray}
0 && = \left[ {\cal G}  + R(u) \right] N_0(u)  
\nonumber \\
&&  = \left[D(u)  \frac{\partial^2}{\partial u^2} +  F(u) \frac{\partial}{\partial u}    + R(u) 
\right] N_0(u)
\label{EqMarginal}
\end{eqnarray}
and use the Perron-Frobenius theorem and the node-counting property of the Sturm oscillation theory \cite{SimonSturm}
to obtain the following criterion for the solution $N_0(u)$ that vanishes at $u=b$ : 

(i) if the solution $N_0(u)$ changes sign on $u \in ]-\infty,b[$, then the highest eigenvalue $\Lambda$
associated to the positive eigenvector $N_{\Lambda}(u) \geq 0$ is strictly positive $\Lambda>0$

(ii) if the solution $N_0(u) $ remains positive on $u \in ]-\infty,b[$, then the highest eigenvalue $\Lambda$
associated to the positive eigenvector $N_{\Lambda}(u) \geq 0$ is negative $\Lambda \leq 0$

In summary, the discussion of Eq. \ref{FatePop} involving the sign of the highest eigenvalue $\Lambda$
can be replaced by the following criterion involving the solution $N_0(u)$ :
\begin{eqnarray}
 \begin{cases}
\text { $N_0(u) $ remains positive on $u \in ]-\infty,b[$ then 
$P^+_{]-\infty,b]}(u)=1 $ [Confined]}
\\
\text { $N_0(u)$ changes sign on $u \in ]-\infty,b[$ then $P^+_{]-\infty,b]}(u)<1 $
[Unconfined]}
\end{cases}
\label{FatePop0}
\end{eqnarray}

In practice, one should first analyze the solution $N_0(u) $ in the region $u \to - \infty$ to see if 
there are oscillations or not. This is the analog of one-dimensional quantum mechanics
where one considers the eigenvalue equation at large distances $(\pm \infty)$ to determine if the asymptotic solutions
are oscillating plane waves or normalizable bound states.
If there are oscillations in the region $u \to - \infty$, 
one can directly conclude that the landscape is unconfined. 
If there are no oscillations in the region $u \to - \infty$, one should then analyze 
what happens to the solution on the whole
domain $u \in ]-\infty,b[$.

\subsubsection{ When the highest eigenvalue $\Lambda(b)$ depends on $b$ : transition at the value $b^*$ where $\Lambda(b^*)=0$   }

While in some cases as in Eq. \ref{FatePopBrownian}, the highest eigenvalue $\Lambda$ 
does not depend on $b$, there are other cases 
where the highest eigenvalue $\Lambda(b)$ depends on $b$
and vanishes $\Lambda(b^*)=0$ at some value $b^*$ that separates
 the two regions $b<b^*$ and $b>b^*$ with different properties :
 \begin{eqnarray}
 \begin{cases}
\text{ $ b=b^* $ with  $\Lambda(b^*)=0$ : exact positive eigenvector $N_0(u)$ on $u \in ]-\infty,b[$ }
 \\
\text{$ b< b^*$ then $\Lambda(b)<\Lambda(b^*)=0$ (Extinction) so 
$P^+_{]-\infty,b]}(u)=1 $ [Confined]}
\\
\text{ $ b> b^*$ then $\Lambda(b)>\Lambda(b^*)=0$ (Survival) so $P^+_{]-\infty,b]}(u)<1 $
[Unconfined]}
\end{cases}
\label{b*SeaLevel}
\end{eqnarray}
as shown on the simple example of the next subsection.


\subsubsection{Example with the restoring force $F(u)=- f \rm{sgn}(u) $ and $D(u)=1$ and $R(u)=R$ }

For this model with the restoring force $F(u)=- f \rm{sgn}(u) $ towards the origin of parameter $f>0$, Eq. \ref{EqMarginal} reads
\begin{eqnarray}
0  = \left[  \frac{\partial^2}{\partial u^2} - f \rm{sgn}(u) \frac{\partial}{\partial u}    + R 
\right] N_0(u)
\ \ \ \text{ with } \ \ N_0(u=b) =0
\label{EqMarginalVshape}
\end{eqnarray}
and can be transformed via the change of function
\begin{eqnarray}
 N_0(u) &&   = e^{ \frac{f}{2} \vert u \vert} \psi(u)
\label{SVpsi}
\end{eqnarray}
into the following Schr\"odinger equation of vanishing energy for the wave function $\psi(u)$
\begin{eqnarray}
 - \psi''(u) + V(u) \psi(u) = 0 \ \ \text{ for $u \in ]-\infty,b] $ with $\psi(u=b)=0 $}
\label{Hpsi}
\end{eqnarray}
where the scalar potential $V(u)$ remains constant apart from an attractive delta potential at the origin
\begin{eqnarray}
 V(u) = V_0 - f \delta(u) \ \ \ \text{ with the constant value $V_0 \equiv \frac{f^2}{4} -R$}
\label{Vpsi}
\end{eqnarray}
with the following consequences :

(i) if $V_0 \equiv \frac{f^2}{4} -R<0$, the solutions in the region $u \to - \infty$
are oscillating plane-waves $e^{ \pm i u \sqrt{ -V_0} }$, 
and one can directly conclude that the landscape is unconfined.

(ii) if $V_0 \equiv \frac{f^2}{4} -R>0$, then the solutions in the region $u \to - \infty$
are non-oscillating exponentials $e^{ \pm  u \sqrt{ V_0} }$,
and the physical solution is the one that decays at $u \to - \infty$
\begin{eqnarray}
 \psi(u) \oppropto_{u \to - \infty} e^{ u \sqrt{ V_0} }
\label{SVpsiinfty}
\end{eqnarray}

Let us now determine when the highest eigenvalue vanishes $\Lambda(b^*)=0$
with an eigenvector remaining positive on $u \in ]-\infty,b^*]$
and satisfying the vanishing boundary condition at $b^*$.
The solution of Eq. \ref{SVpsiinfty} is actually valid on the whole domain $u \in ]-\infty,0[$ 
\begin{eqnarray}
 \psi(u) = \psi(0)  e^{ u \sqrt{ V_0} }\ \ \text{ for } \ \ u \in ]-\infty,0[
\label{SVpsiinftyhalf}
\end{eqnarray}
If $b^*<0$, it is not possible to satisfy the vanishing boundary condition at $b^*$.
If $b^*>0$, the solution on $[0,b^*]$ that vanishes at $u=b^*$ reads
\begin{eqnarray}
\psi_0(u) &&= \psi(0) \frac{\sinh [\sqrt{ V_0} (b^*-u)]}{ \sinh [\sqrt{ V_0} b^*]} \ \ \text{ for $u \in ]0,b^*[$}
\label{LambdaBound}
\end{eqnarray}
We have already taken into account the continuity of the solution $\psi(u=0)$ 
at the origin between the two domains of Eq. \ref{SVpsiinftyhalf}
and \ref{LambdaBound},
while the discontinuity of the logarithmic derivative of $\psi(u)$ around the origin is imposed by the integration of Eq. \ref{Hpsi} involving the delta potential at the origin
\begin{eqnarray}
f  = \frac{\psi_0'(0^-)}{\psi_0(0)}   - \frac{\psi_0'(0^+)}{\psi_0(0)}
   =  \sqrt{ V_0} +  \sqrt{ V_0}  \frac{\cosh [\sqrt{ V_0} b^*]}{\sinh [\sqrt{ V_0} b^*]} 
   = \frac{ 2 \sqrt{ V_0}}{ 1- e^{- 2  b^* \sqrt{ V_0}} }
\label{LambdaBounddiscontinuity}
\end{eqnarray}
So one obtains the value of $b^*$ as a function of the parameters $(f,R)$ of the model
\begin{eqnarray}
b^*(f,R)   = - \frac{1}{2 \sqrt{ V_0} } \ln \left( 1 - \frac{ 2 \sqrt{ V_0}}{f} \right) 
= - \frac{1}{ \sqrt{ f^2 -4 R} } \ln \left( 1 - \frac{  \sqrt{ f^2- 4 R}}{f} \right)
\begin{cases}
\displaystyle \opsimeq_{R \to \frac{f^2}{4} } \frac{1}{f}
\\
\displaystyle \opsimeq_{R \to 0 } +\infty
\end{cases}
\label{bkappaBound}
\end{eqnarray}

The final conclusion is thus
   \begin{eqnarray}
\begin{cases}
\frac{f^2}{4} <R : \text{ $V_0<0$ so oscillations :  the landscape is unconfined} 
\\
\frac{f^2}{4} >R : \text{ $V_0>0$ so no-oscillations :  Confined for $b<b^*(f,R)$ 
and Unconfined for $b>b^*(f,R)$  } 
\\
\frac{f^2}{4} =R : \text{ $V_0=0$ :   Confined for $b<b^*=\frac{1}{f}$ and Unconfined for $b>b^*=\frac{1}{f}$}
\end{cases}
\label{LambdaVPop}
\end{eqnarray}



\subsubsection{ General case : concrete criterion using the one-dimensional scale function $s(u)$ as variable
when $s(u=-\infty)=-\infty$}

To obtain a concrete criterion for the general tree model, it is useful to make the change of variables 
towards the one-dimensional scale function $s(u)$ 
discussed in the subsection \ref{subsec_variablesu}. 
We are interested in models where $s(u=-\infty)=-\infty$, 
so that in the one-dimensional case
without branching $R(u)=0$, 
the single branch cannot survive forever below the absorbing boundary condition at $b$,
i.e. the one-dimensional exit probability of Eq. \ref{Exits1D}
\begin{eqnarray}
\text { 1D exit probability : } E^+_{]-\infty,b]}(u) && = \lim_{a \to - \infty} \left( \frac{ s(u)-s(a)}{s(b)-s(a) } \right) =1
\label{Exits1Dinfty}
\end{eqnarray}

Then the marginal equation of Eq. \ref{EqMarginal} for $N_0(u) $
becomes for the new function ${\tilde N}_0( s) $ of the new variable s
\begin{eqnarray}
0 && = \left[   \frac{\partial^2}{\partial s^2}  +{\tilde R}(s)  \right] {\tilde N}_0( s)
\ \ \ \text{ with } \ \ {\tilde N}_0( s=s_b) =0
\label{EqScsteadys}
\end{eqnarray}
in terms of the new branching rate ${\tilde R}(s) $ introduced in Eq. \ref{EqE+inscale}.
The transition between oscillations and non-oscillations 
is then given by the Kneser criterion \cite{Kneser,Hille} for second-order differential equations
\begin{eqnarray}
 \begin{cases}
 \displaystyle \lim_{s \to -\infty} \left( s^2 {\tilde R}(s) \right) > \frac{1}{4} : \ \text{  oscillations 
so $P^+_{]-\infty,b]}(u)<1 $ [Unconfined]}
\\
\displaystyle \lim_{s \to -\infty} \left( s^2 {\tilde R}(s) \right) < \frac{1}{4} :  \ \text{ no oscillations
so $P^+_{]-\infty,b]}(u)=1 $ is possible for $b<b^*$ [Confined]
}
\end{cases}
\label{Kneser}
\end{eqnarray}
that can be understood as follows : 
with the power-law asymptotic behavior of the effective branching rate ${\tilde R}(s) $ for $s \to - \infty$
\begin{eqnarray}
{\tilde R}(s)  \opsimeq_{s \to - \infty} \frac{q}{s^2}
\label{Rqs2}
\end{eqnarray}
the solutions of Eq. \ref{EqScsteadys} have the following power-law behaviors for  $s \to - \infty$
\begin{eqnarray}
 {\tilde N}_0( s) \opsimeq_{s \to - \infty} \vert s \vert^{\nu} \ \ \ \text{ with exponents} 
\ \ \nu_{\pm}  
= \begin{cases}
\frac{ 1 \pm \sqrt{ 1-4 q}}{2}  \text{ real for $q<\frac{1}{4}$ : no oscillations }
\\
 \frac{ 1 \pm i \sqrt{ 4 q -1 }}{2}  \text{ complex-conjugate for $q>\frac{1}{4}$ : oscillations}
\end{cases}
\label{powerlawq}
\end{eqnarray}
Note that at the transition $q_c=\frac{1}{4}$, the two independent solutions are $\vert s \vert^{\frac{1}{2}} $ and $\vert s \vert^{\frac{1}{2}} \ln \vert s \vert $ that are not oscillatory, but this marginal case should be analyzed in more details for each specific model (see \cite{Hille} for the refined criteria involving logarithmic corrections).


\subsubsection{ Example of Branching Brownian  with drift $F(u)=f$ and $D(u)=1$ and $R(u)=R$}

For the branching Brownian with drift $F(u)=f$ and $D(u)=1$ and $R(u)=R$
the change of variable towards the scale function $s(u)= - e^{- fu}$ of Eq. \ref{scaleBBf}
   produces the new branching rate
  \begin{eqnarray}
 {\tilde R}(s) \equiv \frac{R(u)}{D(u) [s'(u)]^2} \bigg\vert_{u=u(s)}
 =\frac{R}{[f e^{-f u}]^2} \bigg\vert_{u=u(s)} = \frac{R}{ f^2 s^2} \equiv \frac{q}{s^2} \ \ \text{ with } \ q=\frac{R}{ f^2 }
\label{RatesuBBfasymp}
\end{eqnarray}
so that the Kneser transition at $q_c=\frac{1}{4}$ of Eq. \ref{powerlawq}
is in agreement with the transition of Eq. \ref{FatePopBrownian}
found via the criterion of the highest eigenvalue $\Lambda$.


\subsubsection{ Example of Branching Cauchy potential  : $F(u)=0$ and $D(u)=1+u^2$ and $R(u)=R$}

\label{sec_cauchy}

When the branching rate vanishes $R=0$, the one-dimensional model has for steady state the Cauchy distribution
\begin{eqnarray}
  P^{[R=0]}_{eq}(u)
  =  \frac{1}{ \pi (1+u^2)}
    \label{cauchy}
  \end{eqnarray}
  and for scale function 
  \begin{eqnarray}
s(u)=u
    \label{sucauchy}
  \end{eqnarray}

So Eq. \ref{EqMarginal} for the Branching Cauchy model 
\begin{eqnarray}
0  = \left[ (1+u^2)  \frac{\partial^2}{\partial u^2}  +R  \right] N_0( u) 
\label{EqMarginalCauchy}
\end{eqnarray}
corresponds directly in the initial variable $u=s(u)$ of Eq. \ref{sucauchy} to the new branching rate
\begin{eqnarray}
{\tilde R}(u) = \frac{R}{1+u^2}  \opsimeq_{u \to -\infty} \frac{R}{u^2}
\label{Rtildecauchy}
\end{eqnarray}
So one can directly apply
 the Kneser criterion of Eq. \ref{Kneser} based on the asymptotic behavior for $u \to -\infty $
 to obtain the following transition at the critical value $R_c=\frac{1}{4} $
\begin{eqnarray}
 \begin{cases}
 R > R_c \equiv\frac{1}{4} :  \text{ Oscillations 
 so  $P^+_{]-\infty,b]}(u) <1 $  [Unconfined]}
\\
R < R_c \equiv\frac{1}{4} : \text{ No oscillations
so $P^+_{]-\infty,b]}(u) =1 $ for $b<b_*(R)$ [Confined below $b_*(R) $]
}
\end{cases}
\label{KneserCauchy}
\end{eqnarray}
where $b_*(R)$ can be found by solving Eq. \ref{EqMarginalCauchy} in the presence of the boundary condition $N_0( u=b) =0$
in terms of hypergeometric functions.


\subsection{Consequences for 'Confined Landscapes' satisfying $P^+_{]-\infty,b]}(u)=1 $ }

\label{subsec_confined}

For confined landscape where the All-Up probability associated to the infinite interval $]-\infty,b]$
is unity $P^+_{]-\infty,b]}(u)=1 $, the All-Up probability $E^+_{[a,b]}(u) $ as a function of the lower boundary $a \in ]-\infty,u[$ of the finite intervals $[a,b]$ can be interpreted as the cumulative distribution
associated to probability distribution $M(u_0 \vert u , b)$ of the minimal potential $u_0$
reached by the descendants of the branch starting from u before their exits via $b$ 
\begin{eqnarray}
 E^+_{[a,b]}(u) = \int_a^u du_0 M(u_0 \vert u , b) \ \ \text{ with the normalization} \ \ 
 \int_{-\infty}^u du_0 M(u_0 \vert u , b) =P^+_{]-\infty,b]}(u) = 1
\label{Probaminu0confinedCumul}
\end{eqnarray}
The probability distribution itself $M(. \vert u , b) $ is obtained via derivation with respect to $a$
that can be rewritten using Eq. \ref{E-fromE+partial} for $z=1$
\begin{eqnarray}
M(a \vert u , b)  = - \partial_a E^+_{[a,b]}(u) = E^{-}_{[a,b]}(u) e^{+}_{[a,b]}
\label{Probaminu0confined}
\end{eqnarray}
that involves the Single-Down-Exit probability $E^{-}_{[a,b]}(u)$ 
from the starting potential $u$ towards the minimum $a$
and then the upward rate $e^{+}_{[a,b]}$ to reach $b$ from the minimum $a$. 

For the special case $u=b-\epsilon$, one can plug Eq. \ref{E+epsleakexpansion}
and Eq. \ref{E-epsz}
\begin{eqnarray}
 E^+_{[a,b]}(u=b-\epsilon) 
&&  = 1- \epsilon \lambda^+_{[a,b]}  + O(\epsilon^2)
\nonumber \\
 E^-_{[a,b]}(u=b-\epsilon) 
 && = \epsilon e^-_{[a,b]}  + O(\epsilon^2)
\label{E+-ubepsexpansion}
\end{eqnarray}
into Eqs \ref{Probaminu0confinedCumul} with Eq. \ref{Probaminu0confined}
\begin{eqnarray}
 \epsilon \lambda^+_{[a,b]} +O(\epsilon^2) && = 1 - E^+_{[a,b]}(u=b-\epsilon) 
 = \int_{-\infty}^{a}  du_0 E^-_{[u_0,b]} (u=b-\epsilon) e^{+}_{[u_0,b]}
 \nonumber \\
 && =\epsilon \int_{-\infty}^{a}  du_0  e^-_{[u_0,b]} e^{+}_{[u_0,b]} + O(\epsilon^2)
\label{Probaminu0confinedCumuleps}
\end{eqnarray}
to obtain the following decomposition of the leak rate $\lambda^+_{[a,b]} $ from $b$ towards $a$
\begin{eqnarray}
 \lambda^+_{[a,b]} = \int_{-\infty}^{a}  du_0  e^-_{[u_0,b]} e^{+}_{[u_0,b]} 
\label{lambda+e+e-}
\end{eqnarray}
with respect to the minimum $u_0 \in ]-\infty,a] $ that is actually reached.

As a consequence, the corresponding normalized probability distribution of the minimum $u_0$ 
conditioned to be below $a$
can be written in terms of the
downward rate $e^-_{[u_0,b]} $, the upward rate $e^{+}_{[u_0,b]} $, and the leak rate $\lambda^+_{[a,b]} $ as
\begin{eqnarray}
{\cal M}_{[a,b]}(u_0) = \frac{  e^-_{[u_0,b]} e^{+}_{[u_0,b]} } { \lambda^+_{[a,b]}} 
 \ \ \ \text{ for } \ \ u_0 \in ]-\infty,a]
\label{Vu_0}
\end{eqnarray}
with the cumulative distribution
\begin{eqnarray}
\int_{-\infty}^{a' }  du_0 {\cal M}_{[a,b]}(u_0) = \frac{  \lambda^+_{[a',b]} } { \lambda^+_{[a,b]}} 
 \ \ \ \text{ for } \ \ a' \in ]-\infty,a]
\label{Vu_0cumularive}
\end{eqnarray}


\subsection{ Discussion }

In this section, we have discussed the exit properties out of the infinite interval $]-\infty,b]$
for the descendants of a single branch starting at $u \in ]-\infty,b[$
and explained the classification of landscapes into the two 
categories 'Confined' and 'Unconfined', that have very different properties for their valleys statistics
as will be described in the following sections.


\section{ Statistical properties of a $\Gamma$-valley of minimum $u_0$}

\label{sec_valley}

In this section, the goal is
to analyze the statistical properties of a $\Gamma$-valley of minimum $u_0$.
This valley is naturally decomposed into two parts that will be called 'right' and 'left' :

(i)  the right-side of the $\Gamma$-valley after its minimum $u_0$
involves all the descendants of the branch starting at $u=(u_0+\epsilon)$
that should all exit from the interval $[a=u_0,b=u_0+\Gamma]$ via the upper boundary $b=u_0+\Gamma$.

(ii) the left-side of the $\Gamma$-valley before its minimum $u_0$
involves a starting point at $b=u_0+\Gamma$ 
with a Single-Down descending branch towards the minimum $u_0$,
while all the other descendants should exit the interval $[a=u_0,b=u_0+\Gamma]$ via 
the upper boundary $b=u_0+\Gamma$.

So we can use the exit probabilities discussed in the previous sections
to analyze the statistical properties of the two sides of the valleys
in the two next subsections.


\subsection{ Statistical properties of the right-side of a $\Gamma$-valley after its minimum $u_0$}

In this section, we use the exit probabilities discussed in the previous section
to analyze the statistical properties of the right-side of a $\Gamma$-valley after its minimum $u_0$,
where the relevant interval is $a=u_0$ and $b=u_0+\Gamma$.
It will be thus convenient to introduce the notation
\begin{eqnarray}
E^+_{[u_0,u_0+\Gamma]}(N_R \vert u) 
\equiv P_{\infty}(N_{(a=u_0)}=0,N_{(b=u_0+\Gamma) }=N_R ,N=0 \vert u)
 \label{EprobaRight}
\end{eqnarray}

\subsubsection{ The upward-rate $e^+_{[u_0,u_0+\Gamma]} $ } 

In a $\Gamma$-valley of minimum $u_0$, all descendants should reach the  value $(u_0+\Gamma)$ without returning to $u_0$.
Since the All-Up probability $E^+_{[a=u_0,b=u_0+\Gamma]}(u)$
vanishes at $u=u_0$, one needs to consider the 
upward-rate $e^+_{[a=u_0,b=u_0+\Gamma]} $ of Eq. \ref{e+ab}
\begin{eqnarray}
 e^+_{[u_0,u_0+\Gamma]} 
 \equiv  \partial_u E^+_{[u_0,u_0+\Gamma]}(u)\vert_{u=u_0}
 \label{e+Gammau0}
\end{eqnarray}
that governs the expansion of Eq. \ref{E+eps}
\begin{eqnarray}
 E^+_{[u_0,u_0+\Gamma]}(u_0+\epsilon)
  = \epsilon e^+_{[u_0,u_0+\Gamma]}  + O(\epsilon^2)
\label{E+epsu_0}
\end{eqnarray}

\subsubsection{ Statistics of the number $N_R$ of exits on the right side of the $\Gamma$-valley} 

Similarly, the generating function of Eq. \ref{E+refined}
of the number $N_R$ of exits at $b=(u_0+\Gamma)$ of the right-side of the valley
 \begin{eqnarray}
E^{[z]+}_{[u_0,u_0+\Gamma]}( u) = 
\sum_{N_R=1}^{+\infty} z^{N_R} 
E^+_{[u_0,u_0+\Gamma]}(N_R \vert u)
\label{Refined+Genu_0}
\end{eqnarray}
vanishes at $u=u_0$ and one should consider
the partial derivative of Eq. \ref{e+abz}
 \begin{eqnarray}
 e^{[z]+}_{[u_0,u_0+\Gamma]} 
 \equiv \partial_u E^{[z]+}_{[u_0,u_0+\Gamma]}(u)\vert_{u=u_0} 
 =\sum_{N_R=1}^{+\infty} z^{N_R} 
\partial_u E^+_{[u_0,u_0+\Gamma]}(N_R \vert u) \vert_{u=u_0} 
 \label{e+abzu0}
\end{eqnarray}

Then the probability $P^R_{[u_0,u_0+\Gamma]}(N_R)$
of the number $N_R$ of exits at $(u_0+\Gamma)$ on the right-side of the 
$\Gamma$-valley after the minimum $u_0$ 
is obtained from the ratio
 \begin{eqnarray}
P^R_{[u_0,u_0+\Gamma]}(N_R)
= \lim_{\epsilon \to 0 } \frac{ E^+_{[u_0,u_0+\Gamma]}(N_R \vert u_0+\epsilon)}
{E^+_{[u_0,u_0+\Gamma]}( u_0+\epsilon)}
 \label{PJointRight}
\end{eqnarray}
and has thus for generating function 
 \begin{eqnarray}
P^{[z]R}_{[u_0,u_0+\Gamma]} \equiv \sum_{N_R=1}^{+\infty} z^{N_R}  P^R_{[u_0,u_0+\Gamma]}(N_R)
 =\lim_{\epsilon \to 0 } \frac{ E^{[z]+}_{[u_0,u_0+\Gamma]}(u_0+\epsilon)}
{E^+_{[u_0,u_0+\Gamma]}( u_0+\epsilon)}
= \frac{e^{[z]+}_{[u_0,u_0+\Gamma]} }{e^+_{[u_0,u_0+\Gamma]}}
 \label{NRGen}
\end{eqnarray}

In particular, the averaged value of the number $N_R$ 
can be obtained via the first derivative of Eq. \ref{NRGen}
with respect to $z$ evaluated at $z=1$
 \begin{eqnarray}
 \langle N_R \rangle_{[u_0,u_0+\Gamma]} \equiv \sum_{N_R=1}^{+\infty} N_R  P^R_{[u_0,u_0+\Gamma]}(N_R)
 = \partial_z P^{[z]R}_{[u_0,u_0+\Gamma]}\vert_{z=1} 
 =  \frac{ \partial_ze^{[z]+}_{[u_0,u_0+\Gamma]} \vert_{z=1}}{e^+_{[u_0,u_0+\Gamma]}}
 \label{NRav}
\end{eqnarray}


\subsection{ Statistical properties of the left-side of a $\Gamma$-valley before its minimum $u_0$}

\subsubsection{ The downward rate $e^-_{[u_0,u_0+\Gamma]} $ } 

The left-side of a $\Gamma$-valley before its minimum $u_0$
involves the Single-Down-Exit probability $E^-_{[a=u_0,b=u_0+\Gamma]}(u)$
that vanishes at $u=u_0+\Gamma$, so that one is interested into the 
downward-rate $e^-_{[a=u_0,b=u_0+\Gamma]} $ of Eq. \ref{e-abz}
\begin{eqnarray}
 e^-_{[u_0,u_0+\Gamma]} 
 \equiv  - \partial_u E^-_{[u_0,u_0+\Gamma]}(u)\vert_{u=u_0+\Gamma}
 \label{e-abu0}
\end{eqnarray}
that governs the expansion 
\begin{eqnarray}
 E^-_{[u_0,u_0+\Gamma]}(u_0+\Gamma-\epsilon) 
  = \epsilon  e^-_{[u_0,u_0+\Gamma]}   + O(\epsilon^2)
\label{E-epsu0}
\end{eqnarray}

\subsubsection{ Statistics of the number $N_L$ of exits on the left side of the valley} 

Here it will be convenient to introduce the notation
\begin{eqnarray}
E^-_{[u_0,u_0+\Gamma]}(N_L \vert u) 
\equiv P_{\infty}(N_{(a=u_0)}=1,N_{(b=u_0+\Gamma) }=N_L ,N=0 \vert u)
 \label{EprobaLeft}
\end{eqnarray}

The generating function of Eq. \ref{E-Gen}
of the number $N_L$ of exits at $(u_0+\Gamma)$ 
besides the single descendant reaching $u_0$
 \begin{eqnarray}
E^{[z]-}_{[u_0,u_0+\Gamma]}( u) = 
\sum_{N_L=0}^{+\infty} z^{N_L} 
E^-_{[u_0,u_0+\Gamma]}(N_L \vert u)
\label{Refined-Genu_0}
\end{eqnarray}
vanishes at $u=u_0+\Gamma$ and one should consider
the partial derivative of Eq. \ref{e-abz}
 \begin{eqnarray}
 e^{[z]-}_{[u_0,u_0+\Gamma]} 
 \equiv - \partial_u E^{[z]-}_{[u_0,u_0+\Gamma]}(u)\vert_{u=u_0+\Gamma} 
 =-\sum_{N_L=0}^{+\infty} z^{N_L} 
\partial_u E^-_{[u_0,u_0+\Gamma]}(N_L \vert u) \vert_{u=u_0+\Gamma} 
 \label{e-abzu0}
\end{eqnarray}

Then the probability $P^L_{[u_0,u_0+\Gamma]}(N_L)$
of the number $N_L$ of exits at $(u_0+\Gamma)$ 
 besides the single descendant reaching $u_0$
is obtained from the ratio
 \begin{eqnarray}
P^L_{[u_0,u_0+\Gamma]}(N_L)
= \lim_{\epsilon \to 0 } \frac{ E^-_{[u_0,u_0+\Gamma]}(N_L \vert u_0+\Gamma- \epsilon)}
{E^-_{[u_0,u_0+\Gamma]}( u_0+\Gamma-\epsilon)}
 \label{PJointLeft}
\end{eqnarray}
and has thus for generating function 
 \begin{eqnarray}
 P^{[z]L}_{[u_0,u_0+\Gamma]}
\equiv \sum_{N_L=0}^{+\infty} z^{N_L}  P^L_{[u_0,u_0+\Gamma]}(N_L)
 && =\lim_{\epsilon \to 0 } 
 \frac{ E^{[z]-}_{[u_0,u_0+\Gamma]}(u_0+\Gamma-\epsilon)}
{E^-_{[u_0,u_0+\Gamma]}( u_0+\Gamma-\epsilon)}
= \frac{e^{[z]-}_{[u_0,u_0+\Gamma]} }{e^-_{[u_0,u_0+\Gamma]}}
 \label{NLGen}
\end{eqnarray}

In particular, the averaged value of the number $N_L$ 
can be obtained via the first derivative of Eq. \ref{NLGen}
with respect to $z$ evaluated at $z=1$
 \begin{eqnarray}
 \langle N_L \rangle_{[u_0,u_0+\Gamma]} 
 \equiv \sum_{N_L=0}^{+\infty} N_L  P^L_{[u_0,u_0+\Gamma]}(N_L)
 =  \frac{ \partial_ze^{[z]-}_{[u_0,u_0+\Gamma]} \vert_{z=1}}{e^-_{[u_0,u_0+\Gamma]}}
 \label{NLav}
\end{eqnarray}


\subsubsection{ Relations with the properties of the right-side of the valley} 

The function $E^{[z]-} $ can be obtained from $E^{[z]+} $ via Eq. 
\ref{E-fromE+partial}
\begin{eqnarray}
E^{[z]-}_{[u_0,u_0+\Gamma]}(u) 
= - \frac{\partial_a E^{[z]+}_{[a,u_0+\Gamma]}(u) \vert_{a=u_0}}{ e^{[z]+}_{[u_0,u_0+\Gamma]} }
\label{E-fromE+partialu0}
\end{eqnarray}
while $e^{[z]-} $ can be obtained from $e^{[z]+} $ and the scale function derivative
$s'(u)$ via Eq. \ref{identitye-e+} 
 \begin{eqnarray}
 e^{[z]-}_{[u_0,u_0+\Gamma]}
= \frac{ s'(u_0+\Gamma)}{s'(u_0)} \partial_z e^{[z]+}_{[u_0,u_0+\Gamma]}
\label{identitye-e+u_0}
\end{eqnarray}
In particular for $z=1$, one obtains 
that the downward-rate $e^-_{[u_0,u_0+\Gamma]} $
involves the upward rate $ e^+_{[u_0,u_0+\Gamma]}$
and the averaged number of $N_R$ of Eq. \ref{NRav}
 \begin{eqnarray}
 e^{-}_{[u_0,u_0+\Gamma]}
&& = \frac{ s'(u_0+\Gamma)}{s'(u_0)} \partial_z e^{[z]+}_{[u_0,u_0+\Gamma]} \vert_{z=1}
\nonumber \\
&& = \frac{ s'(u_0+\Gamma)}{s'(u_0)}e^+_{[u_0,u_0+\Gamma]}\langle N_R \rangle_{[u_0,u_0+\Gamma]}
\label{identitye-e+u_0z1}
\end{eqnarray}

As a consequence, the generating function of $N_L$ of Eq. \ref{NLGen}
corresponding to the ratio between Eq. \ref{identitye-e+u_0}
and Eq. \ref{identitye-e+u_0z1} 
can be rewritten in terms of the generating function of $N_R$ of Eq. \ref{NRGen}
 \begin{eqnarray}
\sum_{N_L=0}^{+\infty} z^{N_L}  P^L_{[u_0,u_0+\Gamma]}(N_L)
 && 
= \frac{e^{[z]-}_{[u_0,u_0+\Gamma]} }{e^-_{[u_0,u_0+\Gamma]}}
= \frac{  \frac{ \partial_z e^{[z]+}_{[u_0,u_0+\Gamma]} }{e^+_{[u_0,u_0+\Gamma]}} }
{\langle N_R \rangle_{[u_0,u_0+\Gamma]}}
 =  \frac{  1 }
{\langle N_R \rangle_{[u_0,u_0+\Gamma]}}
 \partial_z \sum_{N_R=1}^{+\infty} z^{N_R}  P^R_{[u_0,u_0+\Gamma]}(N_R)
\nonumber \\
&& =  \frac{  1 }
{\langle N_R \rangle_{[u_0,u_0+\Gamma]}}
  \sum_{N_R=1}^{+\infty} N_R z^{N_R-1}  P^R_{[u_0,u_0+\Gamma]}(N_R)
 \label{NLGenvia+}
\end{eqnarray}
The identification of the powers in $z$ yields 
that the probability $P^L_{[u_0,u_0+\Gamma]}(N_L) $
of the number $N_L$ of exits on the left side is directly related to the probability
$P^R_{[u_0,u_0+\Gamma]}(N_R=N_L+1) $ of $N_R=N_L+1$ on the right side
 \begin{eqnarray}
  P^L_{[u_0,u_0+\Gamma]}(N_L)
  =  \frac{  (N_L+1)   P^R_{[u_0,u_0+\Gamma]}(N_R=N_L+1) }
{\langle N_R \rangle_{[u_0,u_0+\Gamma]}}  
\label{PLintermsPRu}
\end{eqnarray}
In particular, the averaged number of $N_L$ reads
 \begin{eqnarray}
\langle N_L \rangle_{[u_0,u_0+\Gamma]} && =\sum_{N_L=0}^{+\infty} N_L  P^L_{[u_0,u_0+\Gamma]}(N_L)
  =  \frac{ \displaystyle \sum_{N_R=1}^{+\infty} (N_R-1) N_R   P^R_{[u_0,u_0+\Gamma]}(N_R) }
{\langle N_R \rangle_{[u_0,u_0+\Gamma]}}  
\nonumber \\
&& = \frac{  \langle N_R^2 \rangle_{[u_0,u_0+\Gamma]}    }
{\langle N_R \rangle_{[u_0,u_0+\Gamma]}} -1
\label{PLintermsPRav}
\end{eqnarray}

\subsection{ Simpler observables of the $\Gamma$-valley satisfying linear equations :
application to the Brownian landscapes}

As explained in subsection \ref{subsec_linear}, it is useful to consider 
some simpler observables that satisfy linear equations.

\subsubsection{ The probabilities $E^{Single \pm}_{[u_0,u_0+\Gamma]}(u) $ 
to see a single exit either via the upper boundary or the lower boundary} 

\label{subsec_Single}

The probability  $E^{Single+}_{[u_0,u_0+\Gamma]}(u) \equiv  E_{[a=u_0,b=u_0+\Gamma]}( N_a=0,N_b=1 \vert u)$ to see $N_a=0$ and $N_b=1$
satisfies the linear equation of Eq. \ref{EqE+refinedz}
\begin{eqnarray}
0  = \left[ D(u)  \frac{\partial^2}{\partial u^2} + F(u) \frac{\partial}{\partial u}   - R(u)\right] 
 E^{Single+}_{[u_0,u_0+\Gamma]}(u) 
\label{EqE+Single}
\end{eqnarray}
with the boundary conditions
\begin{eqnarray}
  E^{Single+}_{[u_0,u_0+\Gamma]}(u=u_0+\Gamma) && =1
 \nonumber \\
 E^{Single+}_{[u_0,u_0+\Gamma]}(u=u_0) && =0
\label{BCEqE+Single}
\end{eqnarray}

Similarly the probability $E^{Single-}_{[u_0,u_0+\Gamma]}(u) \equiv  E_{[a=u_0,b=u_0+\Gamma]}( N_a=1,N_b=0 \vert u)$ to see $N_a=1$ and $N_b=0$ satisfies the same linear equation of Eq. \ref{EqE+Single}
 with the different boundary conditions
\begin{eqnarray}
  E^{Single-}_{[u_0,u_0+\Gamma]}(u=u_0+\Gamma)  &&=0
 \nonumber \\
 E^{Single-}_{[u_0,u_0+\Gamma]}(u=u_0)  &&=1
\label{EqE-Single}
\end{eqnarray}

To be more concrete, let us describe the application to the Brownian landscape in the next subsection.

\subsubsection{ Application to the Brownian landscape with drift $F(u)=f$ and $D(u)=1$ and $R(u)=R$  } 

Here the problem is invariant by translation so one can focus on the case $u_0=0$ to simplify the notations.
The general solution of Eq. \ref{EqE+Single} 
\begin{eqnarray}
0 
 && = \left[ \frac{\partial^2}{\partial u^2} + f \frac{\partial}{\partial u}      - R\right] 
E^{Single+}_{[0,\Gamma]}(u)
\label{EqE+SingleBBf}
\end{eqnarray}
is a linear combination of two exponential functions
\begin{eqnarray}
E^{Single+}_{[0,\Gamma]}(u) = c_+ e^{ \alpha_+ u} + c_- e^{\alpha_- u}
\ \ \text{ with } \ \ \alpha_{\pm} = \frac{-f\pm \sqrt{ f^2+4R}}{2}
\label{EqE+SingleBBfCL}
\end{eqnarray}
The boundary conditions of Eq. \ref{BCEqE+Single}
determine the two constants $c_{\pm}$ 
\begin{eqnarray}
E^{Single+}_{[0,\Gamma]}(u) = \frac{ e^{ \alpha_+ u} - e^{\alpha_- u} }
{  e^{ \alpha_+ \Gamma} - e^{\alpha_- \Gamma}}
\label{EqE+SingleBBfres}
\end{eqnarray}
The corresponding partial derivative with respect to $u$ evaluated at $u=0$
can be interpreted as the Single-Upward rate
\begin{eqnarray}
e^{Single+}_{[0,\Gamma]} \equiv \partial_u E^{Single+}_{[0,\Gamma]}(u) \vert_{u=0} 
&& = \frac{  \alpha_+  - \alpha_-  }
{  e^{ \alpha_+ \Gamma} - e^{\alpha_- \Gamma}}
= \frac{\sqrt{ f^2+4R}}{e^{ \frac{ \sqrt{ f^2+4R}-f}{2} \Gamma} - e^{- \frac{f + \sqrt{ f^2+4R}}{2} \Gamma}}
\nonumber \\
&& \opsimeq_{\Gamma \to +\infty} \sqrt{ f^2+4R} e^{ - \alpha_+ \Gamma} = \sqrt{ f^2+4R} 
e^{ - \frac{ \sqrt{ f^2+4R}-f}{2} \Gamma}
\label{EqE+SingleBBfresrate}
\end{eqnarray}

Similarly the solution for $E^{Single-}_{[0,\Gamma]}(u) $ satisfying the boundary conditions
of Eq. \ref{EqE-Single} reads
\begin{eqnarray}
E^{Single-}_{[0,\Gamma]}(u) = \frac{ e^{ \alpha_+ (u-\Gamma)} - e^{\alpha_- (u-\Gamma)} }
{  e^{ -\alpha_+ \Gamma} - e^{-\alpha_- \Gamma}}
\label{EqE+SingleBBfres-}
\end{eqnarray}
The opposite corresponding partial derivative with respect to $u$ evaluated at $u=\Gamma$
can be interpreted as the Single-Downward rate
\begin{eqnarray}
e^{Single-}_{[0,\Gamma]} \equiv - \partial_u E^{Single-}_{[0,\Gamma]}(u) \vert_{u=\Gamma} 
&& = - \frac{ \alpha_+  - \alpha_- }
{  e^{ -\alpha_+ \Gamma} - e^{-\alpha_- \Gamma}}
= - \frac{\sqrt{ f^2+4R}}{e^{ - \frac{ \sqrt{ f^2+4R}-f}{2} \Gamma} - e^{ \frac{f + \sqrt{ f^2+4R}}{2} \Gamma}}
\nonumber \\
&&  \opsimeq_{\Gamma \to +\infty}  \sqrt{ f^2+4R}e^{\alpha_- \Gamma} =   \sqrt{ f^2+4R}e^{ - \frac{f + \sqrt{ f^2+4R}}{2} \Gamma}
\label{EqE+SingleBBfres-deri}
\end{eqnarray}


\subsubsection{ The averaged values $N^{av \pm}_{[u_0,u_0+\Gamma]}(u) $ 
of the number of exits via the upper boundary and via the lower boundary} 

\label{subsec_NavValley}

In the extinction region where $E^{[z_a=1,z_b=1]}_{[u_0,u_0+\Gamma]}( u) =1$,
the averaged values $N^{av \pm}_{[u_0,u_0+\Gamma]}(u) $ 
of the number of exits via the upper boundary and via the lower boundary
satisfy the linear equation of Eq. \ref{EqAveraged}
\begin{eqnarray}
0 &&  = \left[  D(u)  \frac{\partial^2}{\partial u^2} +   F(u) \frac{\partial}{\partial u} +R(u)  \right] 
N^{av \pm}_{[u_0,u_0+\Gamma]}(u)
\label{EqAveragedpm}
\end{eqnarray}
with their respective boundary conditions of Eq. \ref{BCNaav}
 \begin{eqnarray}
 N^{av -}_{[u_0,u_0+\Gamma]}(u=u_0) && =1
 \nonumber \\
N^{av -}_{[u_0,u_0+\Gamma]}(u=u_0+\Gamma) && =0
\label{BCNaav-}
\end{eqnarray}
and Eq. \ref{BCNbav}
 \begin{eqnarray}
N^{av +}_{[u_0,u_0+\Gamma]}(u=u_0) && =0
 \nonumber \\
N^{av +}_{[u_0,u_0+\Gamma]}(u=u_0+\Gamma) && =1
\label{BCNbav+}
\end{eqnarray}
Let us describe the application to the Brownian landscape in the next subsection. 


\subsubsection{ Application to the Brownian landscape with drift $F(u)=f$ and $D(u)=1$ and $R(u)=R$  } 

Again as a consequence of the translation invariance,
 one can focus on the case $u_0=0$ to simplify the notations.
 
The extinction region $\Lambda<0$ of Eq. \ref{Nlarge}
 corresponds to $|f|\geq f_c\equiv 2\sqrt R$ or to $|f|<f_c$ with $\Gamma < \Gamma_c \equiv \frac{2\pi}{\sqrt{4R-f^2}}$.
The general solution of Eq. \ref{EqAveragedpm}
\begin{eqnarray}
0 
 && = \left[ \frac{\partial^2}{\partial u^2} + f \frac{\partial}{\partial u}      + R\right] 
N^{av \pm}_{[0,\Gamma]}(u)
\label{EqAveragedpmf}
\end{eqnarray}
is a linear combination of two exponential functions
\begin{eqnarray}
N^{av \pm}_{[0,\Gamma]}(u)
 = n^{\pm}_+ e^{ \sigma_+ u} + n^{\pm}_- e^{\sigma_- u}
\ \ \text{ with } \ \ \sigma_{\pm} = \frac{-f\pm \sqrt{ f^2-4R}}{2}
\begin{cases}
\text{ real for $f^2 > 4R$ }
\\
\text{ complex-conjugate for $f^2 < 4R$ } 
\end{cases}
\label{Navpmf}
\end{eqnarray}

The boundary conditions of Eq. \ref{BCNbav+} yields
\begin{eqnarray}
N^{av +}_{[0,\Gamma]}(u) = \frac{ e^{ \sigma_+ u} - e^{\sigma_- u} }
{  e^{ \sigma_+ \Gamma} - e^{\sigma_- \Gamma}}
\label{Nav+f}
\end{eqnarray}
that vanishes at $u=0$, so that it is useful to write
the partial derivative with respect to $u$ evaluated at $u=0$
\begin{eqnarray}
n^{av +}_{[0,\Gamma]} \equiv \partial_u N^{av +}_{[0,\Gamma]}(u) \vert_{u=0} 
&& = \frac{  \sigma_+  - \sigma_-  }
{  e^{ \sigma_+ \Gamma} - e^{\sigma_- \Gamma}}
= e^{ \frac{f}{2} \Gamma  }  \frac{  \sqrt{ f^2-4R}  }
{  e^{ \frac{ \sqrt{ f^2-4R}}{2} \Gamma} - e^{-\frac{ \sqrt{ f^2-4R}}{2} \Gamma}}
\nonumber \\
&& 
\begin{cases}
\displaystyle \opsimeq_{\Gamma \to +\infty}  \sqrt{ f^2-4R} \ e^{ \frac{f- \sqrt{ f^2-4R}}{2} \Gamma} = \sqrt{ f^2-4R} e^{-\sigma_+ \Gamma}  \text{ for $f^2 > 4R$ }
\\
= e^{ \frac{f}{2} \Gamma  }  \frac{  \sqrt{ 4R -f^2}  }{  2 \sin \left(  \frac{\sqrt{ 4R- f^2}}{2} \Gamma \right) } :
\text{ diverges at $\Gamma_c = \frac{ 2 \pi}{\sqrt{ 4R-  f^2}} $
   for $f^2 < 4R$ } 
\end{cases}
\label{enav+f}
\end{eqnarray}
i.e. in the limit of an infinite interval $\Gamma \to +\infty$,  one recovers the transition between 'confined' and 'unconfined' at $f_c= 2 \sqrt{R}$ discussed in the previous section (Eqs \ref{FatePopBrownian}
and \ref{RatesuBBfasymp}) and at the mirror value $(-f_c)$, the value $\Gamma_c$ corresponding to the critical length of Eq. \ref{Lc}.

The boundary conditions of Eq. \ref{BCNaav-} yields
\begin{eqnarray}
N^{av -}_{[0,\Gamma]}(u) = \frac{ e^{ \sigma_+ (u-\Gamma)} - e^{\sigma_- (u-\Gamma)} }
{  e^{ -\sigma_+ \Gamma} - e^{-\sigma_- \Gamma}}
\label{Nav-f}
\end{eqnarray}
that vanishes at $u=\Gamma$, so that it is useful to write
the partial derivative with respect to $u$ evaluated at $u=\Gamma$
\begin{eqnarray}
n^{av -}_{[0,\Gamma]} \equiv - \partial_u N^{av -}_{[0,\Gamma]}(u) \vert_{u=\Gamma} 
&& = - \frac{ \sigma_+  - \sigma_- }
{  e^{ -\sigma_+ \Gamma} - e^{-\sigma_- \Gamma}}
= e^{ - \frac{f}{2} \Gamma  }  \frac{  \sqrt{ f^2-4R}  }
{  e^{ \frac{ \sqrt{ f^2-4R}}{2} \Gamma} - e^{-\frac{ \sqrt{ f^2-4R}}{2} \Gamma}}
\nonumber \\
&& 
\begin{cases}
\displaystyle \opsimeq_{\Gamma \to +\infty}  \sqrt{ f^2-4R} \ e^{ - \frac{f+ \sqrt{ f^2-4R}}{2} \Gamma} = \sqrt{ f^2-4R} e^{\sigma_- \Gamma}  \text{ for $f^2 > 4R$ }
\\
= e^{ -\frac{f}{2} \Gamma  }  \frac{  \sqrt{ 4R -f^2}  }{  2 \sin \left(  \frac{\sqrt{ 4R-  f^2}}{2} \Gamma \right) } :
\text{ diverges at $\Gamma_c = \frac{ 2 \pi}{\sqrt{ 4R-  f^2}} $ for $f^2 < 4R$ } 
\end{cases}
\label{nav-f}
\end{eqnarray}
with the similar transition as in Eq. \ref{enav+f}.

Let us mention how the previous results for $f \ne f_c$ change
when the force takes its critical value $f=f_c \equiv 2 \sqrt{R}$.
The two roots $\sigma_{\pm} $ in Eq. \ref{Navpmf}
coincide
\begin{eqnarray}
\sigma_{\pm} = - \frac{f_c}{2} = - \sqrt{R} \equiv \sigma_c
\label{sigmacriti}
\end{eqnarray}
so that the two independent solutions are $ e^{ \sigma_c u}$ and $u   e^{ \sigma_c u}$
\begin{eqnarray}
N^{av \pm}_{[0,\Gamma]}(u)
 = n^{\pm}_1 e^{ \sigma_c u} + n^{\pm}_2 u e^{\sigma_c u}
\label{Navpmfc}
\end{eqnarray}
The boundary conditions of Eq. \ref{BCNbav+} yields
\begin{eqnarray}
N^{av +}_{[0,\Gamma]}(u) = \frac{ u  e^{\sigma_c u} }
{  \Gamma e^{\sigma_c \Gamma}}
\label{Nav+fc}
\end{eqnarray}
and
\begin{eqnarray}
n^{av +}_{[0,\Gamma]} \equiv \partial_u N^{av +}_{[0,\Gamma]}(u) \vert_{u=0} 
&& = \frac{   e^{-\sigma_c \Gamma} }{  \Gamma } = \frac{   e^{\sqrt{R} \Gamma} }{  \Gamma }
\label{enav+fc}
\end{eqnarray}
i.e. the exponential growth of the confined phase of Eq. \ref{enav+f}
is modified by the power-law prefactor $\frac{1}{\Gamma}$.

The boundary conditions of Eq. \ref{BCNaav-} yields
\begin{eqnarray}
N^{av -}_{[0,\Gamma]}(u) = \frac{  (\Gamma-u) e^{\sigma_c u} }
{ \Gamma  }
\label{Nav-fc}
\end{eqnarray}
and
\begin{eqnarray}
n^{av -}_{[0,\Gamma]} \equiv - \partial_u N^{av -}_{[0,\Gamma]}(u) \vert_{u=\Gamma} 
&& =\frac{   e^{\sigma_c \Gamma} }{ \Gamma  }
=  \frac{   e^{- \sqrt{R} \Gamma} }{  \Gamma }
\label{nav-fc}
\end{eqnarray}
i.e. the exponential decay of the confined phase of Eq. \ref{nav-f}
is modified by the power-law prefactor $\frac{1}{\Gamma}$.

So from the point of view of the averaged number of exits, the critical point is similar to the confined phase,
while the unconfined phase is completely different.


\subsubsection{ Discussion } 

In summary,
the observables satisfying linear equations like the probability of a single exit
via the upper or lower boundaries, and the averaged numbers of exits via the upper or lower boundaries
are already very useful to characterize important properties of the $\Gamma$-valleys
even when the non-linear equations cannot be solved explicitly.
For the example of the Brownian landscape, these linear equations 
corresponding to diffusions in the presence of the killing rate $R$ 
or in the presence of the reproducing rate $R$ show the role played
by the four roots $\alpha_{\pm}$ and $\sigma_{\pm}$
that govern the exponential behaviors of important observables for large $\Gamma$,
and that will be useful to interpret the results of the two next sections
devoted to the two simplest examples of unconfined and confined landscapes respectively
where the non-linear equations can be solved explicitly.


\section{Branching Brownian $D(u)=1$ and $R(u)=R$ with zero-drift $F(u)=0$ [Unconfined]}

\label{sec_BB}

In this section, we focus on the simplest example of Branching Brownian potential
when the force vanishes $F(u)=0$, while the diffusion coefficient is unity $D(u)=1$,
and the branching rate is constant $R(u)=R$, that belongs to the family of 'Unconfined Landscape'
as explained around Eq. \ref{FatePopBrownian}.

Note that the solutions written in this section could be adapted for all tree models
whose effective branching rate ${\tilde R}(s) $ of Eq. \ref{EqE+inscale} in the scale function variable $s$
takes a value $R$ independent of $s$
\begin{eqnarray}
 {\tilde R}(s) \equiv \frac{R(u)}{D(u) [s'(u)]^2} \bigg\vert_{u=u(s)} =R
\label{EqE+inscaleBB}
\end{eqnarray}


\subsection{ Explicit solution for the All-Up generating function $E^{[z]+}_{[a,b]}(u)$
via separation of variables   }

For the Branching Brownian case, Eq. \ref{EqDoubleGen}
for the All-Up generating function $ E^{[z]+}_{[a,b]}(u)  $ 
denoted here temporarily 
with the simplified notation $ E(u) \equiv E^{[z]+}_{[a,b]}(u)$ reduces to
\begin{eqnarray}
0   =   E''(u)    - R  E(u) + R E^2(u)
\label{EqE+refinedBB}
\end{eqnarray}
The multiplication by the first derivative $ E'(u) $
leads to a total derivative
\begin{eqnarray}
0  && = E'(u) E''(u)   - R E'(u) E(u) + R E'(u) E^2(u)
 \nonumber \\
&& = \frac{d}{du} \left( \frac{ \left[ E'(u) \right]^2 }{2}  
 - R  \frac{E^2(u)}{2}+ R \frac{E^3(u)}{3} \right) 
\label{EqE+refinedBBtotalderi}
\end{eqnarray}
The boundary conditions at $u=a$ of Eq. \ref{BCE+refined}
and the notation of Eq. \ref{e+abz}
 \begin{eqnarray}
E(u=a) && = E^{[z]+}_{[a,b]}(u=a)  =0
 \nonumber \\
E'(u=a) && =\partial_u E^{[z]+}_{[a,b]}(u)\vert_{u=a}
= e^{[z]+}_{[a,b]}  
\label{BCE+refinedBBa}
\end{eqnarray}
yields 
\begin{eqnarray} 
\frac{ \left[ E'(u) \right]^2 }{2}  
 - R  \frac{E^2(u)}{2}+ R \frac{E^3(u)}{3}  
 = \left( \frac{ \left[ E'(u) \right]^2 }{2}  
 - R  \frac{E^2(u)}{2}+ R \frac{E^3(u)}{3}  \right)_{u=a}
 = \frac{ \left[ e^{[z]+}_{[a,b]} \right]^2 }{2}
\label{EqE+refinedBBinteg}
\end{eqnarray}
The positive solution for the derivative $E'(u)$ of the growing function $E(u)$  
\begin{eqnarray} 
\frac{ dE}{du}   
 = \sqrt{ \left[ e^{[z]+}_{[a,b]} \right]^2 + R  E^2(u)-  \frac{2}{3} R E^3(u)    } 
\label{Eprimeu}
\end{eqnarray}
leads to the separation of variables
\begin{eqnarray} 
du = \frac{ dE}{ \sqrt{ \left[ e^{[z]+}_{[a,b]} \right]^2 + R  E^2-  \frac{2}{3} R E^3    } }
\label{Eprimeusep}
\end{eqnarray}
that can be integrated over the interval $[a,u]$ with the boundary condition
$E(u=a)   =0 $ to obtain
\begin{eqnarray} 
u-a = \int_0^{E(u) } \frac{ dE}{ \sqrt{ \left[ e^{[z]+}_{[a,b]} \right]^2 + R  E^2-  \frac{2}{3} R E^3    } }
\label{Eprimeuinteg}
\end{eqnarray}
where one should impose the boundary condition of Eq. \ref{BCE+refined}
at $u=b$
 \begin{eqnarray}
E(u=b) = E^{[z]+}_{[a,b]}(u=b) && =z
\label{BCE+refinedBB}
\end{eqnarray}
to obtain
\begin{eqnarray} 
b-a = \int_0^{z } \frac{ dE}{ \sqrt{ \left[ e^{[z]+}_{[a,b]} \right]^2 + R  E^2-  \frac{2}{3} R E^3    } }
\label{Eprimeuintegslope}
\end{eqnarray}
that determines the value of the slope $e^{[z]+}_{[a,b]} $ 
as a function of $z$ and of the interval $[a,b]$.

The slope $\lambda^{[z]+}_{[a,b]}= E'(u=b) $ is then obtained via Eq. \ref{Eprimeu}
at $u=b$ with $E(u=b)=z$
\begin{eqnarray} 
\lambda^{[z]+}_{[a,b]}= E'(u=b)
 = \sqrt{ \left[ e^{[z]+}_{[a,b]} \right]^2 + R  z^2 -  \frac{2}{3} R z^3    } 
\label{lambdaBB}
\end{eqnarray}


\subsection{ Analysis of deep valleys when $\Gamma \equiv (b-a) $ is large  $ \Gamma \to + \infty$ }

As expected with the translation invariance of the model, 
Eq. \ref{Eprimeuintegslope} depends only on $\Gamma=b-a$ 
that reads for the slope $ e^{[z]+}_{[a,b]} \to  e^{[z]+}_{\Gamma}$
\begin{eqnarray} 
\Gamma = \int_0^{z } \frac{ dE}{ \sqrt{ \left[ e^{[z]+}_{\Gamma} \right]^2 + R  E^2-  \frac{2}{3} R E^3    } }
\label{eGammaBBinteg}
\end{eqnarray}

For large $\Gamma \to +\infty$, the slope $e^{[z]+}_{\Gamma} $
should be small to be near the logarithmic divergence of the integral when $e^{[z]+}_{\Gamma} $ vanishes. 
To analyze the behavior of the integral when $\epsilon \equiv e^{[z]+}_{\Gamma}$ is small, 
it is thus useful to separate the singular and regular contributions
as follows
\begin{eqnarray} 
\Gamma && = I_{sing}(\epsilon) + I_{reg}(\epsilon)
\label{SingReg}
 \\
I_{sing}(\epsilon) && =\int_0^{z } \frac{ dE}{ \sqrt{ \epsilon^2 + R  E^2   } }
= \frac{1}{ \sqrt{R} } \ln \left( \frac{\sqrt{R} z}{\epsilon} + \sqrt{ 1+ \frac{R z^2}{\epsilon^2} } \right) \opsimeq_{ \epsilon \to 0} 
\frac{1}{ \sqrt{R} } \ln \left( \frac{2\sqrt{R} z}{\epsilon}  \right)
\nonumber \\
 I_{reg}(\epsilon) && =
 \int_0^{z } dE \left[ \frac{ 1}{ \sqrt{ \epsilon^2 + R  E^2-  \frac{2}{3} R E^3    } }
 -  \frac{ 1}{ \sqrt{ \epsilon^2 + R  E^2   } }\right]
\nonumber \\
&& \opsimeq_{ \epsilon \to 0}
 I_{reg}(0) =
 \int_0^{z } dE \left[ \frac{ 1}{ \sqrt{ R  E^2-  \frac{2}{3} R E^3    } }
 -  \frac{ 1}{ \sqrt{ R  E^2   } }\right]
  =  \int_0^{z } \frac{dE}{ \sqrt{R} E }  \left[ \frac{ 1}{ \sqrt{   1-  \frac{2}{3}  E    } }
 -  1\right]
 = \frac{2}{\sqrt R} \ln \left( \frac{2}{1+\sqrt{ 1- \frac{2z}{3}}} \right)
\nonumber
\end{eqnarray}

So Eq. \ref{SingReg} reads for large $\Gamma$ and small $\epsilon=e^{[z]+}_{\Gamma}$
 \begin{eqnarray} 
\Gamma \simeq \frac{1}{ \sqrt{R} } \ln \left( \frac{2\sqrt{R} z}{e^{[z]+}_{\Gamma}}  \right)
+  \frac{2}{\sqrt R} \ln \left( \frac{2}{1+\sqrt{ 1- \frac{2z}{3}}} \right)
\label{eGammaBBlarge}
\end{eqnarray}
and one obtains the asymptotic behavior
 \begin{eqnarray} 
e^{[z]+}_{\Gamma} \opsimeq_{ \Gamma \to + \infty}     
    \frac{8 \sqrt{R} z}{\left(1+\sqrt{ 1- \frac{2z}{3}} \right)^2}  e^{- \sqrt{R}\Gamma  }
\label{eGammaBBz}
\end{eqnarray}


\subsection{ Upward rate $e^{+}_{\Gamma} $ for large $\Gamma  $    }

For $z=1$, Eq. \ref{eGammaBBz} yields that the 
Upward rate $e^{+}_{\Gamma} $ decays exponentially for large $\Gamma  $
 \begin{eqnarray} 
e^{+}_{\Gamma} \opsimeq_{ \Gamma \to + \infty}     
    \frac{8 \sqrt{R} }{\left(1+\sqrt{  \frac{1}{3}} \right)^2}   
   e^{- \sqrt{R}\Gamma  }
   = \frac{12 \sqrt{R} }{2+\sqrt{ 3} }      e^{- \sqrt{R}\Gamma  }
\label{eGammaBB}
\end{eqnarray}
as a consequence of the branching rate $R>0$, in contrast to
the one-dimensional Brownian behavior $e^{+}_{\Gamma} = \frac{1}{\Gamma} $. 


\subsection{ Statistics of the number $N_R$ of exits on the right-side of the $\Gamma$-valley for large $\Gamma  $    }

For large $\Gamma  $, the generating function of the number $N_R$ of exits 
on the right-side of the $\Gamma$-valley 
is obtained by plugging Eqs \ref{eGammaBBz}
and \ref{eGammaBB}
into Eq. \ref{NRGen}
 \begin{eqnarray}
P^{[z]R}_{[0,\Gamma]} && \equiv \sum_{N_R=1}^{+\infty} z^{N_R}  P^R_{[0,\Gamma]}(N_R)
= \frac{e^{[z]+}_{\Gamma} }{e^+_{\Gamma}}
\nonumber \\
&& \opsimeq_{\Gamma \to + \infty}  
 \frac{2 (2+\sqrt{ 3}) z}{ 3 \left(1+\sqrt{ 1- \frac{2z}{3}} \right)^2}    
 = (2+\sqrt{ 3})  \frac{  1-\sqrt{ 1- \frac{2z}{3}} }
 {  1+\sqrt{ 1- \frac{2z}{3}}  }
 \equiv P^{[z]R}_* 
 \label{NRGenBB}
\end{eqnarray}
i.e. it converges towards the $\Gamma$-independent generating function
$P^{[z]R}_* $.  The corresponding probability distribution involves the Catalan numbers $C_{N_R}$
 \begin{eqnarray}
P^R_*(N_R) = (2+\sqrt{ 3}) \frac{C_{N_R}}{6^{N_R}} \opsimeq_{ N_R \to + \infty}
\frac{2+\sqrt{ 3}}{\sqrt{\pi}} \left( \frac{2}{3} \right)^{N_R}  N_R^{-\frac{3}{2}}
 \label{NRGenBBcatalan}
\end{eqnarray}
with the first values
 \begin{eqnarray}
P^R_*(N_R=1) = \frac{ 2+ \sqrt{3}}{6} \simeq 0.622
\nonumber \\
P^R_*(N_R=2) = \frac{ 2+ \sqrt{3}}{18} \simeq 0.207
 \label{NRGenBBcatalanfirst}
\end{eqnarray}
while the averaged value of Eq. \ref{NRav} reads
 \begin{eqnarray}
  \langle N_R \rangle_* \equiv \sum_{N_R=1}^{+\infty} N_R  P^R_*(N_R)
 = \partial_z P^{[z]R}_*\vert_{z=1} 
 =  \sqrt{3}
 \label{NavBB}
\end{eqnarray}

Note that the appearance of Catalan numbers $C_{N_R} $ in Eq. \ref{NRGenBBcatalan}
suggests that the exits of a deep valley can be understood in terms of a binary branching genealogy.



\subsection{ Downward rate $e^{-}_{\Gamma} $ for large $\Gamma  $    }

Using $s'(u)=1$ as well as Eqs \ref{eGammaBB}
and \ref{NavBB},
one obtains the asymptotic behavior for large $\Gamma$
of
 the Downward rate $e^{-}_{\Gamma} $ 
obtained via Eq. \ref{identitye-e+u_0z1} 
 \begin{eqnarray}
 e^{-}_{\Gamma}
=  \partial_z e^{[z]+}_{\Gamma} \vert_{z=1}
= e^+_{\Gamma}\langle N_R \rangle_{\Gamma}
\opsimeq_{ \Gamma \to + \infty}    
\frac{12 \sqrt{ 3}   }{2+\sqrt{ 3} }   \sqrt{R}   e^{- \sqrt{R}\Gamma  }
\label{eGammaBB-}
\end{eqnarray}
displays the same exponential decay as $e^{- \sqrt{R}\Gamma  } $ as Eq. \ref{eGammaBB}.


\subsection{ Statistics of the number $N_L$ of exits on the left-side of the $\Gamma$-valley for large $\Gamma  $    }

Using $s'(u)=1$ as well as Eq. \ref{eGammaBBz},
one obtains that $  e^{[z]-}_{\Gamma}$ behaves for large $\Gamma$ as 
 \begin{eqnarray}
 e^{[z]-}_{\Gamma}
= \partial_z e^{[z]+}_{\Gamma}
\opsimeq_{ \Gamma \to + \infty}     
 \partial_z    \frac{8 \sqrt{R} z}{\left(1+\sqrt{ 1- \frac{2z}{3}} \right)^2}  e^{- \sqrt{R}\Gamma  }
 = 
  \frac{8 \sqrt{R} }{\sqrt{ 1- \frac{2z}{3}}\left(1+\sqrt{ 1- \frac{2z}{3}} \right)^2}  e^{- \sqrt{R}\Gamma  }
\label{identitye-e+u_0BBz}
\end{eqnarray}

For large $\Gamma  $, the generating function of the number $N_L$ of exits 
on the left side of the $\Gamma$-valley 
is obtained by plugging Eqs \ref{identitye-e+u_0BBz}
and \ref{eGammaBB-}
into Eq. \ref{NLGen}
 \begin{eqnarray}
 P^{[z]L}_{\Gamma}
\equiv \sum_{N_L=0}^{+\infty} z^{N_L}  P^L_{\Gamma}(N_L)
 && = \frac{e^{[z]-}_{\Gamma} }{e^-_{\Gamma}}
 \opsimeq_{ \Gamma \to + \infty} 
  \frac{2 ( 2+\sqrt{ 3}) }{3 \sqrt{ 3}\sqrt{ 1- \frac{2z}{3}}\left(1+\sqrt{ 1- \frac{2z}{3}} \right)^2}   \equiv P^{[z]L}_{*}
 \label{NLGenBB}
\end{eqnarray}
and thus converges towards the $\Gamma$-independent generation function
$P^{[z]L}_* $ with the normalization $P^{[z=1]L}_* =1$.  The corresponding probability distribution 
can be obtained from Eq. \ref{PLintermsPRu}
using Eq. \ref{NRGenBBcatalan}
 \begin{eqnarray}
  P^L_*(N_L)
  =  \frac{  (N_L+1)   P^R_*(N_R=N_L+1) }
{\langle N_R \rangle_*}  
=  \frac{  (N_L+1)    }
{\sqrt{3} }   (2+\sqrt{ 3}) \frac{C_{N_L+1}}{6^{N_L+1}}
\label{PLintermsPR}
\end{eqnarray}
with the first values
 \begin{eqnarray}
  P^L_*(N_L=0)
  && =  \frac{   P^R_*(N_R=1) }
{\sqrt{3} } = \frac{ 2+ \sqrt{3}}{6 \sqrt{3}} \simeq 0.359
\nonumber \\
 P^L_*(N_L=1)
&&  =  \frac{  2   P^R_*(N_R=2) }
{\sqrt{3}}  \simeq 0.239
 \label{NLGenBBcatalanfirst}
\end{eqnarray}
while the averaged value of Eq. \ref{NLav} reads
 \begin{eqnarray}
  \langle N_L \rangle_* \equiv \sum_{N_L=0}^{+\infty} N_L  P^L_*(N_L)
 = \partial_z P^{[z]L}_*\vert_{z=1} 
 =  \sqrt{3} \simeq 1.73
 \label{NLavBB}
\end{eqnarray}


\subsection{ Generalization to deep $\Gamma$-valleys in other unconfined landscapes }

The fact that the numbers $N_R$ and $N_L$ of exits remain finite 
in a deep $\Gamma$-valley for the Brownian Branching model for vanishing force $F(u)=0$ suggests
that the same phenomenon could occur in other unconfined landscapes,
and that the single exit probabilities $E^{Single}_{[u_0,u_0+\Gamma]}(u) 
\equiv  E_{[a=u_0,b=u_0+\Gamma]}( N_a=0,N_b=1 \vert u)$ discussed in subsection \ref{subsec_Single}
is then enough to obtain the relevant scaling in $\Gamma$, while the non-linear terms only determine the prefactors.

In particular, for the Brownian Branching model with positive drift $F(u)=f>0$ in the unconfined phase
$f<f_c=2 \sqrt{R}$,
one expects that :

(i) the true upward rate $e^+_{[0,\Gamma]} $
will display the same exponential decay in $\Gamma$ 
in the unconfined phase $f<f_c$
as the Single-Upward rate $e^{Single+}_{[0,\Gamma]} $ of Eq. \ref{EqE+SingleBBfresrate}
\begin{eqnarray}
e^+_{[0,\Gamma]} \oppropto_{\Gamma \to +\infty} e^{Single+}_{[0,\Gamma]}
\oppropto_{\Gamma \to +\infty}  e^{ - \alpha_+ \Gamma} = 
e^{ - \frac{ \sqrt{ f^2+4R}-f}{2} \Gamma}
\label{EqE+SingleBBfresrateup}
\end{eqnarray}
in agreement with the decay as $ e^{- \sqrt{R}\Gamma  } $ for $f=0$ found in Eq. \ref{eGammaBB}.

(ii) the true downward rate $e^-_{[0,\Gamma]} $
will display the same exponential decay in $\Gamma$ as 
in the unconfined phase $f<f_c$
as the Single-Downward rate $e^{Single-}_{[0,\Gamma]} $ of
Eq \ref{EqE+SingleBBfres-deri}
\begin{eqnarray}
e^-_{[0,\Gamma]} \oppropto_{\Gamma \to +\infty} e^{Single-}_{[0,\Gamma]}
\oppropto_{\Gamma \to +\infty}  e^{  \alpha_- \Gamma} = 
e^{ - \frac{ \sqrt{ f^2+4R}+f}{2} \Gamma}
\label{EqE+SingleBBfresrateupf}
\end{eqnarray}
in agreement with the decay as $ e^{- \sqrt{R}\Gamma  } $ for $f=0$ found in Eq. \ref{eGammaBB-}.

(iii) the asymptotic behavior of Eq. \ref{NRGenBBcatalan} for large $N_R$ 
is expected to generalize in the unconfined phase $f<f_c$ into
\begin{eqnarray}
P^R_*(N_R)  \oppropto_{N_R \to +\infty} [z_c(f)]^{-N_R} N_R^{- \frac{3}{2}}
\label{NRasympGeneric}
\end{eqnarray}
where $z_c(f)>1$ depends on the force $f$, with the explicit value $z_c(f=0)=\frac{3}{2} $
found in Eq. \ref{NRGenBBcatalan},
and with the limit $z_c(f \to f_c ) \to 1$ at the transition towards the confined phase,
where the averaged number of exits diverges.


\section{Branching Brownian $D(u)=1$ and $R(u)=R$
with integrable drift $F(u) = f_* \equiv \frac{5}{ \sqrt{6}} \sqrt{ R} >f_c $ [Confined] }

\label{sec_BBintegrable}

 In this section, we focus on the integrable case 
 $F(u) = f_* \equiv \frac{5}{ \sqrt{6}} \sqrt{ R} >f_c $ \cite{KPPintegrable}
 that leads to the Weierstrass equation as explained in detail in Appendix A.


\subsection{  Change of variables towards the Weierstrass differential equation} 

Before focusing on the integrable drift $F(u)=f_*$, it is interesting
to apply the method described in subsection \ref{subsec_weierstrassKy} of Appendix A
to the Branching Brownian $D(u)=1$ and $R(u)=R$
with an arbitrary constant force $F(u)=f$.

\subsubsection{  Change of variables for an arbitrary drift $f$}

The change of variables of Eq. \ref{ECLw}
involves two independent solutions of the linear equation of Eq. \ref{EqLinearLu} 
\begin{eqnarray}
0 && =   L''(u) + f L'(u) + R L(u)
\label{EqLinearLuf}
\end{eqnarray}
that leads to the two exponential solutions
\begin{eqnarray}
L_{\pm}(u) = e^{- \nu_{\pm} u }\ \ \text{ with } \ \ \nu_{\pm} = \frac{f \pm \sqrt{ f^2-4R}}{2}
\label{EqLinearLufpm}
\end{eqnarray}
The variable $y$ of Eq. \ref{ECLw} given by the ratio of two solutions is then also exponential
\begin{eqnarray}
y(u) = \frac{ L_+(u)}{L_-(u)} = e^{ (\nu_--\nu_+)  u } = e^{ - u \sqrt{ f^2-4R}  } 
\label{yuratio}
\end{eqnarray}

The function of Eq. \ref{kyreduced} is then an exponential in $u$ but a power-law in $y$
\begin{eqnarray}
  K(y) =  \frac{R L_-(u) }{ [y'(u)]^2} \bigg\vert_{u=u(y)}
  && =  \frac{R  }{ (f^2-4R) } e^{ \frac{ 5\sqrt{ f^2-4R} - f }{2} u } \bigg\vert_{u=u(y)}
  =  \frac{R  }{ (f^2-4R) } y^{ \frac{ f- 5\sqrt{ f^2-4R}  }{2 \sqrt{ f^2-4R}}  } 
  \nonumber \\
  && =  \theta (\theta+1)  y^{ \theta-2 } 
  \ \ \ \text{ with } \ \ \theta \equiv \frac{1}{2} 
  \left( \frac{ f}{ \sqrt{ f^2-4R}} -1 \right)
\label{kyreducedf}
\end{eqnarray}
In summary, for the Brownian tree with the uniform parameters $[D=1,f,R]$, the reduced equation of Eq. \ref{weierstrassK} 
\begin{eqnarray}
    G''(y)  = K(y) G^2(y)  =\theta (\theta+1)  y^{ \theta-2 } G^2(y)
\label{weierstrassKf}
\end{eqnarray}
is the Emden-Fowler equation $G''(y)=A y^n G^m(y) $ for the special case of quadratic non-linearity $m=2$
with the power $n=\theta-2$, and the coefficient $A=\theta (\theta+1)=(n+2)(n+3)$ depending on the power $n$. Further work is needed to see if this reformulation in terms of the Emden-Fowler equation
can be used to obtain results for an arbitrary force $f$ or for some special values of $f$
different from the two cases $f=0$ and $f=f_*$ considered in the present paper.

Note that for the critical case $f_c=2 \sqrt{R} $ where the two roots of Eq. \ref{EqLinearLufpm}
coincide $ \nu_{\pm} = \frac{f_c }{2} = \sqrt{R} \equiv \nu_c$, the ratio of the two solutions 
$L_-(u)= e^{- \sqrt{R} u}$ and $L_+(u)= u e^{- \sqrt{R} u} $ reduces to $y(u)=u$ instead of the exponential function of Eq. \ref{yuratio}, so that the corresponding reduced differential equation in the variable $u$ 
\begin{eqnarray}
    G''(u)  = K_c(u) G^2(u)  \ \ \ \text{with} \ \ K_c(u) = R e^{- \sqrt{R} u}
\label{weierstrassKfc}
\end{eqnarray}
involves the exponential function $K_c(u) = R e^{- \sqrt{R} u} $ instead of the power-law function $K(y)$ of Eq. \ref{kyreducedf}.


\subsubsection{  Change of variables for the integrable value $f_*\equiv 5 \sqrt{ \frac{R}{ 6}}$} 

The function $K(y)$ of Eq. \ref{kyreducedf}
remains constant if the power $(\theta-2)$ of $y$ vanishes
\begin{eqnarray}
0=f- 5 \sqrt{ f^2-4R} \ \ \text{ for } \ \ f=f_* \equiv 5 \sqrt{ \frac{R}{ 6} }
\label{EqwKfcte}
\end{eqnarray}
i.e. one recovers the integrable value $f_*$ of Eq. \ref{FIntegrableConstant}, 
and the corresponding constant value of Eq. \ref{kyreducedf} is 6
\begin{eqnarray}
  K(y) =  6 \ \ \ \ \ \text{ for } \ \ f=f_* \equiv 5 \sqrt{ \frac{R}{ 6} }
\label{kyreducedfstar}
\end{eqnarray}

To analyze this integrable case $f_*\equiv 5 \sqrt{ \frac{R}{ 6}}$, it is convenient to introduce the 
following parametrization to simplify the notations
\begin{eqnarray}
R && = 6 \rho^2
\nonumber \\
f_* && = 5 \rho
\label{Integrablerho}
\end{eqnarray}
Then the solution $L_-(u)$ of Eq. \ref{EqLinearLuf} reads
\begin{eqnarray}
L_-(u) = e^{- \nu_- u }\ \ \text{ with } \ \ \nu_- = \frac{f_* - \sqrt{ f_*^2-4R}}{2}
=  \frac{5 \rho - \sqrt{ 25\rho^2-24 \rho^2}}{2} = 2 \rho
\label{EqLinearLufrho}
\end{eqnarray}
while the new variable of Eq. \ref{yuratio}
is
\begin{eqnarray}
y(u) = e^{ - u \sqrt{ f_*^2-4R}  } = e^{- \rho u}
\label{EqLinearrho}
\end{eqnarray}

In summary, the change of variables of Eq. \ref{ECLw} with Eqs \ref{EqLinearLufrho} and \ref{EqLinearrho}
\begin{eqnarray}
E^{[z_a,z_b]C}_{[a,b]}(u)  &&  = L_-(u) G\left( y(u) \equiv \frac{L_+(u)}{L_-(u) }\right)
= e^{- 2 \rho u} G( y=e^{- \rho u}) = y^2 G(y)
\nonumber \\
\partial_u E^{[z_a,z_b]C}_{[a,b]}(u) &&
= \partial_u \left(e^{- 2 \rho u} G( y=e^{- \rho u}) \right)
= - 2 \rho e^{- 2 \rho u} G( y=e^{- \rho u})
- \rho e^{- 3 \rho u} G'( y=e^{- \rho u})
\nonumber \\
&& =  - 2 \rho y^2 G( y)- \rho y^3 G'( y)
\label{ECLwrho}
\end{eqnarray}
for the function $E^{[z_a,z_b]C}_{[a,b]}(u) $
satisfying the non-linear differential equation of Eq. \ref{EqEc}
with the boundary conditions of Eq. \ref{BCEc}
leads to the Weierstrass equation $G''(y)  = 6 G^2(y) $ of Eq. \ref{weierstrass}
\begin{eqnarray}
    G''(y)  = 6 G^2(y)  
\label{weierstrassf}
\end{eqnarray}
with the boundary conditions of Eq. \ref{BCEc}
 \begin{eqnarray}
 E^{[z_a,z_b]C}_{[a,b]}(u=a) && =1-z_a = y_a^2 G( y_a=e^{- \rho a})
 \nonumber \\
E^{[z_a,z_b]C}_{[a,b]}(u=b) && =1-z_b= y_b^2 G( y_b=e^{- \rho b})
\label{BCEctrad}
\end{eqnarray}


\subsection{ Integration of the Weierstrass differential equation via separation of variables }

\label{subsec_WeierstrassSepa}

The Weierstrass Equation of Eq. \ref{weierstrassf} 
can be interpreted as a Newton equation in a one-dimensional potential :
it can be multiplied 
by $G'(y)$ and integrated to obtain the 'conservation of energy' involving some constant $g$
\begin{eqnarray}
 [G'(y)]^2 = 4  G^3(y) +g
\label{weierstrassinteg}
\end{eqnarray} 

The derivative $G'(y)$ can be then written by taking the square-root
\begin{eqnarray}
 \frac{ dG}{dy} = \pm \sqrt{4  G^3(y) +g }
\label{weierstrassintegsquareroot}
\end{eqnarray} 
and one obtains the separation of variables
\begin{eqnarray}
  dy = \pm  \frac{ dG}{ \sqrt{4  G^3 +g } }
\label{weierstrassseparation}
\end{eqnarray} 
that can be integrated to take into account the boundary conditions of Eq. \ref{BCEctrad}.
To be more concrete, let us now focus to a $\Gamma$-valley observable in the next subsection.



\subsection{ Properties of the right-side of a $\Gamma$-valley }

\subsubsection{ Explicit solution for the All-Up generating function $E^{[z]+}_{[0,\Gamma]}( u) \equiv E^{[z_a=0,z_b=z]}_{[0,\Gamma]}( u) = 1 - E^{[z_a=0,z_b=z]C}_{[0,\Gamma]}(u)=1-y^2 G(y)$} 

For $u \in [a=0,b=\Gamma]$, the new variable of Eq. \ref{EqLinearrho}
is in the interval $y(u) =  e^{- \rho u} \in [e^{-\rho \Gamma},1 ]$ with the boundary conditions of Eq. \ref{BCEctrad} for $z_a=0$ and $z_b=z$
\begin{eqnarray}
G(y=1) && = 1
\nonumber \\
G( y_{\Gamma} \equiv e^{-\rho \Gamma} ) && = \frac{1-z}{y_{\Gamma}^2 } = (1-z) e^{2 \rho \Gamma}
\label{BCWeierstrass}
\end{eqnarray}

To simplify the discussion, we will only consider the region where $z$ is sufficiently close to unity
in order for $G(y)$ to be a growing function on the whole interval $y \in [y_{\Gamma},1]$.
Although this region of validity
shrinks exponentially for large $\Gamma$, 
 it is nevertheless sufficient to compute the moments of $N_R$ 
 via the derivatives with respect to $z$ at $z=1$.

The separation of variables of Eq. \ref{weierstrassseparation} 
then yields how the constant $g=g_{\Gamma}^{[z]}$ depends on the parameters $\Gamma$ and $z$ 
\begin{eqnarray}
1- e^{-\rho \Gamma} = \int_{y_{\Gamma}}^1 dy 
= \int_{ G( y_{\Gamma})}^{G(1)} \frac{ dG }{ \sqrt{4  G^3 +g} }
= \int_{(1-z) e^{2 \rho \Gamma}}^1 \frac{ dG }{ \sqrt{4  G^3 +g} }
\ \ \ \text{ yields $g=g_{\Gamma}^{[z]}$}
\label{weierstrassseparationinteg}
\end{eqnarray}

The derivative $G'(y)$ of Eq. \ref{weierstrassintegsquareroot}
at the two boundaries
\begin{eqnarray}
G'(1) && = \sqrt{4  G^3(y) +g } \vert_{y=1} = \sqrt{4   +g }
\nonumber \\
G'( y_{\Gamma}  ) && = \sqrt{4  G^3(y) +g } \vert_{y=y_{\Gamma}} =  \sqrt{4 (1-z)^3 e^{6 \rho \Gamma} +g }
\label{BCWeierstrassderi}
\end{eqnarray}
will be also needed to compute
the two rates of Eqs \ref{e+abz}
and \ref{lambda+abz} via
 \begin{eqnarray}
 e^{[z]+}_{\Gamma} 
&& =  \partial_u E^{[z]+}_{[0,\Gamma]}( u)\vert_{u=0} = - \partial_u E^C(u) \vert_{u=0}
= \left[2 \rho y^2   G(y)   + \rho y^3 G'(y)   \right]_{y=1}
\nonumber \\
&& = 2 \rho  + \rho  G'(1) = 2 \rho + \rho  \sqrt{4   +g }
\nonumber
 \\
 \lambda^{[z]+}_{\Gamma} 
&& =  \partial_u E^{[z]+}_{[0,\Gamma]}( u)\vert_{u=\Gamma} =  - \partial_u E^C(u) \vert_{u=\Gamma}
 =  \left[2 \rho y^2   G(y)   + \rho y^3 G'(y)   \right]_{y=y_{\Gamma}}
 = 2 \rho (1-z)   + \rho y_{\Gamma}^3 G'(y_{\Gamma}) 
 \nonumber \\
 &&
 = 2 \rho (1-z)   + \rho  \sqrt{4 (1-z)^3  +g e^{-6 \rho \Gamma}}
   \label{e+lambda+weierstrass}
\end{eqnarray}


\subsubsection{ Explicit solutions for $z=1$ for the upward rate $e^{+}_{\Gamma} $ 
and the leak rate $\lambda_{\Gamma} $} 

For $z=1$, Eq. \ref{weierstrassseparationinteg} yields that $g=g_{\Gamma}^{[z=1]}=g_{\Gamma} $ is determined by
\begin{eqnarray}
1- e^{-\rho \Gamma} =  \int_{0}^1 \frac{ dG }{ \sqrt{ 4  G^3 +g_{\Gamma} }}
\label{weierstrassseparationz1}
\end{eqnarray} 
while the rates of Eq. \ref{e+lambda+weierstrass}
reduce to
\begin{eqnarray}
e^{+}_{\Gamma} &&= e^{[z=1]+}_{\Gamma} 
 = 2 \rho  + \rho  \sqrt{4   +g_{\Gamma} }
  \nonumber
 \\
\lambda^{+}_{\Gamma} &&= \lambda^{[z=1]+}_{\Gamma} 
 =  \rho e^{-3 \rho \Gamma}  \sqrt{g_{\Gamma} }
\label{e+lambda+weierstrassz1}
\end{eqnarray}

For large $\Gamma$, $g_{\Gamma} $ converges towards the finite value $g_{\infty} $ satisfying
\begin{eqnarray}
1 =  \int_{0}^1 \frac{ dG }{ \sqrt{4  G^3 +g_{\infty}} } \ \ \ \to  g_{\infty} \simeq 0.487
\label{weierstrassseparationz1infty}
\end{eqnarray} 
so that the upward rate of Eq. \ref{e+lambda+weierstrassz1} has also an asymptotic finite value
for $\Gamma \to \infty$
\begin{eqnarray}
e^{+}_{\Gamma=+\infty}  
 = 2 \rho  + \rho  \sqrt{4   +g_{\infty} }
\label{e+weierstrassz1infty}
\end{eqnarray}
while the leak rate decays exponentially 
\begin{eqnarray}
\lambda^{+}_{\Gamma} && \opsimeq_{\Gamma \to + \infty}  
   \rho  \sqrt{g_{\infty} } e^{-3 \rho \Gamma} 
\label{lambda+weierstrassz1}
\end{eqnarray}

The physical meaning is thus that in this 'confined landscape', 
after the minimum at $u=0$ of the valley, all the descendants are able to exit via 
the upper potential $\Gamma$ of the valley with a finite probability even in the limit of large $\Gamma$.


\subsubsection{ Statistics of the number $N_R$ of exits on the right-side of the valley } 

The generating function of the number $N_R$ of exits on the right-side of the valley
of Eq. \ref{NRGen} reads using Eq. \ref{e+lambda+weierstrass}
 \begin{eqnarray}
P^{[z]R}_{\Gamma} 
= \frac{e^{[z]+}_{\Gamma} }{e^+_{\Gamma}}
= \frac{ 2  +   \sqrt{4   +g^{[z]}_{\Gamma} } }{ 2  +   \sqrt{4   +g_{\Gamma} }}
 \label{NRGenf}
\end{eqnarray}
while the averaged value of Eq. \ref{NRav}
 \begin{eqnarray}
 \langle N_R \rangle_{\Gamma}
 =  \frac{ \partial_ze^{[z]+}_{\Gamma} \vert_{z=1}}{e^+_{\Gamma}}
 =  \frac{ \partial_z g^{[z]}_{\Gamma} \vert_{z=1}}
 { 2 \sqrt{4   +g_{\Gamma} } 
 \left[2  +   \sqrt{4   +g_{\Gamma} } \right] }
 \label{NRavf}
\end{eqnarray}
only requires the derivative $ \partial_z g^{[z]}_{\Gamma} \vert_{z=1}$ besides $g_{\Gamma}$ already discussed in the previous subsection.
So let us derive Eq. \ref{weierstrassseparationinteg} with respect to $z$
\begin{eqnarray}
0 && = \frac{ \partial}{ \partial z}  \int_{(1-z) e^{2 \rho \Gamma}}^1 \frac{ dG }{ \sqrt{4  G^3 +g_{\Gamma}^{[z]} } }
\nonumber \\
&& =  \frac{ e^{2 \rho \Gamma} }{ \sqrt{ 4  [(1-z) e^{2 \rho \Gamma} ] ^3 +g_{\Gamma}^{[z]} }}
- \frac{1}{2} \left( \partial_z g_{\Gamma}^{[z]}  \right) 
 \int_{(1-z) e^{2 \rho \Gamma}}^1  \frac{ dG }{ \left[ 4  G^3 +g_{\Gamma}^{[z]} \right]^{\frac{3}{2}} }
\label{weierstrassseparationderi}
\end{eqnarray} 
and evaluate at $z=1$ to obtain
\begin{eqnarray}
0 &&  =  \frac{ e^{2 \rho \Gamma} }{ \sqrt{ g_{\Gamma}} }
- \frac{1}{2} \left( \partial_z g_{\Gamma}^{[z]} \vert_{z=1} \right) 
 \int_{0}^1  \frac{ dG }{ \left[ 4  G^3 +g_{\Gamma} \right]^{\frac{3}{2}} }
\label{weierstrassseparationderiz1}
\end{eqnarray} 
Plugging the derivative $\left( \partial_z g_{\Gamma}^{[z]} \vert_{z=1} \right) $ into Eq. \ref{NRavf}
 \begin{eqnarray}
 \langle N_R \rangle_{\Gamma}
 =  \frac{   e^{2 \rho \Gamma}}
 { \sqrt{ g_{\Gamma}} \sqrt{4   +g_{\Gamma} } 
 \left[2  +   \sqrt{4   +g_{\Gamma} } \right] 
 \int_{0}^1  \frac{ dG }{ \left[ 4  G^3 +g_{\Gamma} \right]^{\frac{3}{2}}}}
 \label{NRavfrescalcul}
\end{eqnarray}
yields that the averaged number of exits of the right side of the valley grows exponentially as $e^{2 \rho \Gamma} $
for large $\Gamma$
using the finite value $g_{\infty} \simeq 0.487$ of Eq. \ref{weierstrassseparationz1infty}
 \begin{eqnarray}
 \langle N_R \rangle_{\Gamma}
 \opsimeq_{\Gamma \to + \infty}   \frac{   e^{2 \rho \Gamma}}
 { \sqrt{ g_{\infty}} \sqrt{4   +g_{\infty} } 
 \left[2  +   \sqrt{4   +g_{\infty} } \right] 
 \int_{0}^1  \frac{ dG }{ \left[ 4  G^3 +g_{\infty} \right]^{\frac{3}{2}}}}
 \label{NRavfres}
\end{eqnarray}


\subsection{ Properties of the left-side of a $\Gamma$-valley } 

The Single-Down rate $ e^{-}_{\Gamma} $ can be computed via  Eq. \ref{identitye-e+} for the interval $[a=0,b=\Gamma]$ with $z_b=z=1$ 
using the scale function $s(u)  = - e^{- f_*u} =   - e^{- 5 \rho u}$ of Eq. \ref{scaleBBf} with the parametrization of Eq. \ref{Integrablerho}  using $e_{\Gamma}^+ $ of Eq. \ref{e+lambda+weierstrassz1}
and $\langle N_R \rangle_{\Gamma} $ of Eq. \ref{NRavfrescalcul}
 \begin{eqnarray}
 e^{-}_{\Gamma}
&& = \frac{ s'(\Gamma)}{s'(0)} \partial_z e^{[z]+}_{\Gamma} \vert_{z=1}
= e^{- 5 \rho \Gamma} e_{\Gamma}^+\langle N_R \rangle_{\Gamma}
= \frac{ \rho  e^{-3 \rho \Gamma}}
 { \sqrt{ g_{\Gamma} } \sqrt{4   +g_{\Gamma} } 
 \int_{0}^1  \frac{ dG }{ \left[ 4  G^3 +g_{\Gamma} \right]^{\frac{3}{2}}}}
\label{identitye-e+f}
\end{eqnarray}
and thus decays exponentially as $e^{-3 \rho \Gamma} $ for large $\Gamma$
using the finite value $g_{\infty} \simeq 0.487$ of Eq. \ref{weierstrassseparationz1infty}
 \begin{eqnarray}
 e^{-}_{\Gamma}
&& \opsimeq_{\Gamma \to \infty} \frac{ \rho  e^{-3 \rho \Gamma}}
 { \sqrt{ g_{\infty} } \sqrt{4   +g_{\infty} } 
 \int_{0}^1  \frac{ dG }{ \left[ 4  G^3 +g_{\infty} \right]^{\frac{3}{2}}}}
\label{identitye-e+fgammalarge}
\end{eqnarray}

The averaged value of the number $N_L$ of exits on the left side of the valley
obtained via Eq. \ref{PLintermsPRav}
 \begin{eqnarray}
\langle N_L \rangle_{[u_0,u_0+\Gamma]} &&  = \frac{  \langle N_R^2 \rangle_{[u_0,u_0+\Gamma]}    }
{\langle N_R \rangle_{[u_0,u_0+\Gamma]}} -1
\oppropto_{ \Gamma \to + \infty} e^{2 \rho \Gamma}
\label{PLintermsPRavf}
\end{eqnarray}
displays the same exponential growth as $e^{2 \rho \Gamma} $ as  
$ \langle N_R \rangle_{\Gamma}$ of Eq. \ref{NRavfres}.


\subsection{ Exact solution for the All-Up generating function $P^{[z_b]+}_{]-\infty,b]} (u) $   
on the infinite interval $]-\infty,b]$ }

 The All-Up generating function $P^{[z_b]+}_{]-\infty,b]} (u) $ of Eq. \ref{E+refinedinfty}
satisfies the non-linear Eq. \ref{EqDoubleGen} with the B.C. of Eq. 
\ref{BCDoubleGentime}. Via the change of variables from $u\in ]-\infty,b]$ 
\begin{eqnarray}
P^{[z_b]+}_{]-\infty,b]} (u) = 1 - y^2 G(y) \ \ \text{ with } \ \ y= e^{- \rho u} \in [e^{- \rho b}, +\infty[
\label{P+G}
\end{eqnarray}
one needs to solve the Weierstrass equation on the infinite half-line domain $y \in [e^{- \rho b}, +\infty[$
with the boundary condition at $u=b$ corresponding to $y=y_b=e^{- \rho b}$
\begin{eqnarray}
P^{[z_b]+}_{]-\infty,b]} (u=b) = z_b= 1- y_b^2 G( y_b=e^{- \rho b})
\label{BCPctrad}
\end{eqnarray}
Here for $y \to + \infty$, the constant $g$ in Eq. \ref{weierstrassinteg} must vanish
\begin{eqnarray}
 [G'(y)]^2 = 4  G^3(y) 
\label{weierstrassinteg0}
\end{eqnarray} 
so that the separation of variables of Eq. \ref{weierstrassseparation} simplifies into
\begin{eqnarray}
  dy = -  \frac{  dG }{ 2 G^{ \frac{3}{2}} } 
\label{weierstrassseparation0}
\end{eqnarray} 
The integration with the boundary condition at $y_b=e^{- \rho b}$
\begin{eqnarray}
y - e^{- \rho b} =y-y_b = \int_{y_b}^y dy   = - \int_{ (1-z_b) e^{2 \rho b}}^{G(y)} \frac{  dG }{ 2 G^{ \frac{3}{2}} } 
=  G^{- \frac{1}{2} }(y) - \left[ (1-z_b) e^{2 \rho b}\right]^{- \frac{1}{2} }
\label{weierstrassseparationinteg0}
\end{eqnarray} 
leading to
\begin{eqnarray}
G(y) = \frac{1}{ \left( y + \left[ (1-z_b)^{- \frac{1}{2}} -1 \right] e^{- \rho b} \right)^2}
\label{weierstrassseparationGy}
\end{eqnarray} 
that can be plugged into Eq. \ref{P+G} and returning to the variable $u$ via $y= e^{- \rho u} $
\begin{eqnarray}
P^{[z_b]+}_{]-\infty,b]} (u) = 1 - y^2 G(y) 
= 1- \frac{1}{ \left( 1 + \left[ (1-z_b)^{- \frac{1}{2}} -1 \right] e^{- \rho (b-u) } \right)^2}
\label{P+Gfinal}
\end{eqnarray}
The expansion in $(1-z_b)$ 
\begin{eqnarray}
P^{[z_b]+}_{]-\infty,b]} (u) =
1 - e^{2\rho(b-u)} (1-z_b) + 2e^{2\rho(b-u)}[e^{\rho(b-u)}-1](1-z_b)^{3/2} + O((1-z_b)^2)
\label{P+Gfinalzb}
\end{eqnarray}
leads to the following conclusions :

(i) the normalization unity for $z_b=1$ means that all descendants of $u$ reach $b$,
as expected for a confined potential

(ii) the regular term in $(1-z_b)$ yields the 
 averaged-value of the number $N_b$ of descendants exiting via $b$
\begin{eqnarray}
\langle N_b \rangle_{]-\infty,b]} (u) = e^{2\rho(b-u)} 
\label{P+GfinalNbav}
\end{eqnarray}

(iii) the singular term in $(1-z_b)^{3/2} $ means that the probability distribution of $N_b$ decays only as
a power-law for large $N_b$
\begin{eqnarray}
P^{+}_{]-\infty,b]} (N_b \vert u) \opsimeq_{ N_b \to + \infty} 
\frac{3}{2 \sqrt{\pi}}  e^{2\rho(b-u)}[e^{\rho(b-u)}-1]
N_b^{- \frac{5}{2}}
\label{P+GfinalNbPower}
\end{eqnarray}
and that the variance is infinite.


\subsection{ Generalization to deep $\Gamma$-valleys in other confined landscapes }

\label{subsec_otherconfined}

For the present case of $R=6 \rho^2 $ and $f_*  = 5 \rho $
of Eq. \ref{Integrablerho}, the upward rate $e^{+}_{\Gamma=+\infty} $
 remains finite (Eq. \ref{e+weierstrassz1infty}), while
the averaged numbers of exits  
found in Eqs \ref{NRavfres} and \ref{PLintermsPRavf}
diverges exponentially in $\Gamma$ 
 \begin{eqnarray}
\langle N_{R,L} \rangle_{[u_0,u_0+\Gamma]} 
\oppropto_{ \Gamma \to + \infty} e^{2 \rho \Gamma}
\label{NRL}
\end{eqnarray}
The coefficient $(2 \rho)$ coincides with the exponent $(-\sigma_+)$
governing the asymptotic behavior of $n^{av +}_{[0,\Gamma]}  $ of Eq. \ref{enav+f}
\begin{eqnarray}
n^{av +}_{[0,\Gamma]}  \oppropto_{\Gamma \to +\infty} 
e^{-\sigma_+ \Gamma} = e^{ \frac{f_*- \sqrt{ f_*^2-4R}}{2} \Gamma}  =  e^{2 \rho \Gamma}
\label{enav+f*}
\end{eqnarray}
This suggests that the same phenomenon could occur in other confined landscapes,
i.e. that the upward rate $e^{+}_{\Gamma=+\infty} $
 remains finite,
and that $n^{av +}_{[0,\Gamma]} $ obtained from a linear equation
is enough to obtain the relevant scaling in $\Gamma$, while the non-linear terms only determine the prefactors.

In particular, for the Brownian Branching model with positive drift in the confined phase
$F(u)=f>f_c=2 \sqrt{R}$,
one expects that the averaged numbers of exits
of a deep $\Gamma$-valley will display the same exponential divergence as
$n^{av +}_{[0,\Gamma]}  $ of Eq. \ref{enav+f}
\begin{eqnarray}
\langle N_{R,L} \rangle_{[u_0,u_0+\Gamma]} 
\oppropto_{ \Gamma \to + \infty}
n^{av +}_{[0,\Gamma]}  \opsimeq_{\Gamma \to +\infty} 
e^{-\sigma_+ \Gamma}= e^{ \frac{f- \sqrt{ f^2-4R}}{2} \Gamma}  \ \ \   \text{ for $f^2 > 4R$ }
\label{enav+fNRNL}
\end{eqnarray}

The result of Eq. \ref{P+GfinalNbPower} for $f=f_*$ is a special case of the general result
obtained by Maillard \cite{maillard} for the whole confined phase $f>f_c$
\begin{eqnarray}
P_{]-\infty,b]} (N_b \vert u) \oppropto_{ N_b \to + \infty}
K \left[ e^{- \sigma_- (b-u)} - e^{- \sigma_+ (b-u)} \right] N_b^{- 1 - \frac{\sigma_-}{\sigma_+}}
\label{MaillardConfined}
\end{eqnarray}
The result of Eq. \ref{P+GfinalNbPower} concerning the integrable case $f=f_*$ where $\sigma_+=-2 \rho$ and $\sigma_-=-3 \rho$ is in agreement with 
this Maillard theorem that involves the exponent $\left( 1+\frac{\sigma_-}{\sigma_+} \right) = \frac{5}{2}$
and the dependence $\left[ e^{3 \rho (b-u)} - e^{2 \rho (b-u)} \right]$ with respect to the starting point $u$.

At criticality $f=f_c$ where $\sigma_{\pm}=\sigma_c=- \sqrt{R}$, Maillard \cite{maillard} has also obtained
the following asymptotic behavior for the cumulative distribution
\begin{eqnarray}
P_{]-\infty,b]} (N_b > n \vert u) \opsimeq_{ n \to + \infty}  \frac{ \sqrt{R} (b-u) e^{\sqrt{R} (b-u)} }{ n (\ln n)^2 }
\label{MaillardCritical}
\end{eqnarray}
i.e. the power-law $n^{- \frac{\sigma_-}{\sigma_+}}$ of the cumulative distribution associated to Eq. \ref{MaillardConfined}
becomes $n^{-1}$ with a logarithmic correction : the statistics of the number of exits at criticality is thus also similar to the confined phase up to prefactors.
This confirms that the critical point resembles the confined phase up to prefactors,
as already stressed after Eq. \ref{nav-fc}.


\section{ Conclusions and perspectives}

\label{sec_conclusion}

\subsection{ Conclusions concerning the statistical properties of $\Gamma$-valleys of diffusive potentials on random trees }

For a diffusive potential $u(\cdot)$ living on a continuous random tree, where each branch evolves with diffusion coefficient $D(u)$ and Ito force $F(u)$ and splits into two independent branches with rate $R(u)$, we have analyzed the statistical properties of $\Gamma$-valleys, i.e. of the regions around a local minimum $u_0$ that are bordered by drawups of amplitude at least $\Gamma$.

The main idea is that with respect to the one-dimensional diffusive potentials corresponding to $R(u)=0$,
the presence of branching $R(u)>0$ requires the analysis of the exit properties out of an interval $[a,b]$ for all the descendants of a single branch. We have explained how the two sides of valleys 
could be analyzed via the All-Up and Single-Down observables.

From the technical point of view, we have explained 
why two changes of variables are useful :

(i) the changes of variables from $u$ towards the one-dimensional scale function $s(u)$
leads to models with unit diffusion coefficient ${\tilde D}(s)=1 $ and  vanishing force $ {\tilde F}(s)=0$, while the relevant parameter is the effective branching rate ${\tilde R}(s) \equiv \frac{R(u)}{D(u) [s'(u)]^2}\vert_{u=u(s)}$ of Eq. \ref{EqE+inscale} that gives the concrete 
Kneser criterion of Eq. \ref{Kneser} to identify if the landscape is confined or unconfined.

(ii) the change of variables in the Fisher-KPP non-linear equations 
based on the two solutions of the corresponding linear equation
is useful to identify the models leading to the Weierstrass equation
that is integrable via separation of variables.

The general framework was illustrated with the Branching Brownian landscape with unity diffusion coefficient $D(u)=1$ and constant branching rate $R(u)=R$, either in the unconfined phase with the vanishing force $F(u)=0$, or in the confined phase with the positive force $F(u)= f_* = \frac{5}{ \sqrt{6}} \sqrt{ R}  $, since these two cases lead via separation of variables to explicit solutions. In particular, the averaged number of exits out of a deep $\Gamma$-valley remains finite for $F(u)=0 $ and grows exponentially with $\Gamma$ for $F(u)= f_*$. The behaviors for large $\Gamma$ of the main observables
 discussed in sections \ref{sec_valley}, \ref{sec_BB} and \ref{sec_BBintegrable}
 are summarized in Table \ref{table_summary}.


\begin{table}[h]
\caption{Summary of the main observables for $\Gamma$-valleys of the Branching Brownian landscape with $D(u)=1$, $R(u)=R$ and constant force $F(u)=f \geq 0$ with the three regions separated by the critical force $f_c=2 \sqrt{R}$ :
the observables $e^{Single \pm}_{[0,\Gamma]}$ and $n^{av \pm}_{[0,\Gamma]}$ satisfying linear equations governed by the roots $\alpha_{\pm}$ and $\sigma_{\pm}$ are known for any force $f$,
while the rates $e^{\pm}_{\Gamma}$ and the averaged numbers $\langle N_{R} \rangle$ and $\langle N_{L} \rangle$ of exits of a deep $\Gamma$-valley satisfying non-linear equations
were computed only for the vanishing force $f=0$ (section \ref{sec_BB}) and for the integrable force $f=f_*=\frac{5}{\sqrt 6} \sqrt{R}$ (section \ref{sec_BBintegrable}), with discussions on the generalizations to the whole unconfined and confined phases at the ends of sections \ref{sec_BB} and \ref{sec_BBintegrable} respectively.
 }
\label{table_summary}
\begin{ruledtabular}
\begin{tabular}{llll}
 & $f<f_c$ : Unconfined & $f=f_c$ : Critical & $f>f_c$ : Confined \\
\hline
Roots $\alpha_{\pm}$ (Eq. \ref{EqE+SingleBBfCL})
& \multicolumn{3}{l}{$\alpha_{\pm} = \frac{-f\pm \sqrt{ f^2+4R}}{2}$ : real with $\alpha_-<0<\alpha_+$ in the three regions} \\[4pt]
$e^{Single+}_{[0,\Gamma]}$ (Eq. \ref{EqE+SingleBBfresrate})
& \multicolumn{3}{l}{$\simeq \sqrt{ f^2+4R} \ e^{ - \alpha_+ \Gamma} $ in the three regions} \\[4pt]
$e^{Single-}_{[0,\Gamma]}$ (Eq. \ref{EqE+SingleBBfres-deri})
& \multicolumn{3}{l}{$\simeq \sqrt{ f^2+4R} \ e^{ \alpha_- \Gamma} $ in the three regions} \\[4pt]
\hline
Roots $\sigma_{\pm}$ (Eq. \ref{Navpmf})
& $- \frac{f}{2} \pm \frac{i}{2} \sqrt{ 4R- f^2} $
& $\sigma_{\pm}=\sigma_c=- \sqrt{R}$
& $\sigma_- < - \sqrt{R} < \sigma_+ <0$  \\[4pt]
$\Lambda=R- \frac{f^2}{4}$ (Eq. \ref{FatePopBrownian})
& $\Lambda>0$ & $\Lambda=0$ & $\Lambda<0$ \\[4pt]
$n^{av +}_{[0,\Gamma]}$ (Eqs \ref{enav+f}, \ref{enav+fc})
& diverges at $\Gamma_c = \frac{ 2 \pi}{\sqrt{ 4R-  f^2}} $
& $\frac{ e^{\sqrt{R} \Gamma} }{  \Gamma }$
& $\simeq \sqrt{ f^2-4R} \ e^{-\sigma_+ \Gamma} $ \\[4pt]
$n^{av -}_{[0,\Gamma]}$ (Eqs \ref{nav-f}, \ref{nav-fc})
& diverges at $\Gamma_c = \frac{ 2 \pi}{\sqrt{ 4R-  f^2}} $
& $\frac{ e^{- \sqrt{R} \Gamma} }{  \Gamma }$
& $\simeq \sqrt{ f^2-4R} \ e^{\sigma_- \Gamma} $ \\[4pt]
Upward rate $e^+_{\Gamma}$
& $f=0$ : $\propto e^{- \sqrt{R} \Gamma}$ (Eq. \ref{eGammaBB})
&
& $f=f_*$ : finite limit (Eq. \ref{e+weierstrassz1infty}) \\[4pt]
Downward rate $e^-_{\Gamma}$
& $f=0$ : $\propto e^{- \sqrt{R} \Gamma}$ (Eq. \ref{eGammaBB-})
&
& $f=f_*$ : $\propto e^{-3 \rho \Gamma}$ (Eq. \ref{identitye-e+fgammalarge}) \\[4pt]
$\langle N_{R} \rangle$, $\langle N_{L} \rangle$
& $f=0$ : $\sqrt{3}$ (Eqs \ref{NavBB}, \ref{NLavBB})
&
& $f=f_*$ : $\propto e^{2 \rho \Gamma}$ (Eq. \ref{NRL})  \\
\end{tabular}
\end{ruledtabular}
\end{table}

 
 \subsection{ Links with well-known results 
 in other contexts involving branching trees }
 
 I am very grateful to the referee who has pointed out many relations with well-known results 
 in other contexts involving branching trees, where they have different physical meanings,
 in particular the following areas. 
 
 \subsubsection{ Relations with the freezing transitions of logarithmically correlated landscapes }

The link with the freezing transition of directed polymers on trees \cite{spohn} can be
understood as follows.
The lowest potential among the branches at the length $x$ behaves for large $x$ as
\begin{eqnarray}
u_{min}(x) \simeq (f - 2 \sqrt{R} ) x = (f-f_c) x
\label{uminVelocity}
\end{eqnarray}
where $f_c=2 \sqrt{R}$ is the velocity of the front of the Fisher-KPP equation \cite{1937,mckean,bramson}. As a consequence,
for $f<f_c$, the lowest branch goes towards $(-\infty)$ and the landscape is unconfined,
while for $f>f_c$, even the lowest branch goes towards $(+\infty)$ and the landscape is confined.
This freezing transition 
for directed polymers on trees \cite{spohn},
has been also much studied for other logarithmically-correlated random energy landscapes
\cite{CarpentierLeDoussal,FyodorovBouchaud,FLDR,FyodorovReview,FyodorovKeating}.

The referee also pointed out how many other properties can be translated, in particular :

$\bullet$ the exponential growth $\langle N_{R,L} \rangle \propto e^{-\sigma_+ \Gamma}$ of the numbers of exits in the confined phase
(Eq. \ref{enav+fNRNL}, with $e^{2 \rho \Gamma}$ for $f=f_*$ in Eq. \ref{NRL})
is the growth of the annealed partition function in the high-temperature phase.

$\bullet$ the two real roots $\sigma_{\pm}$ of Eq. \ref{Navpmf}
that have for product $\sigma_+ \sigma_- = R$ are 
on both sides $\sigma_- < - \sqrt{R} < \sigma_+$ of the double root $\sigma_c=-\sqrt{R}$
of the critical force $f=f_c$ (Eq. \ref{sigmacriti}), and each root determines the other via $\sigma_- = \frac{R}{\sigma_+}$. This relation is known as a duality in temperature
in the studies on logarithmic random energy models \cite{FyodorovBouchaud,FLDR},
where $(-\sigma_+)$ and $(-\sigma_-)$ correspond to an inverse temperature and to its dual,
on both sides of the critical inverse temperature $\sqrt{R}$ of the freezing transition. 

 \subsubsection{ Relations with random walks in random environment whose potential is a branching random walk }
 
 For one-dimensional random potentials, the detailed analysis of valleys at scale $\Gamma$ was motivated
by the random walks in such random potentials \cite{igloi98c,rgsinaishort,rgsinailong}.
On trees, the natural counterpart is thus
  random walks in the random potentials behaving as branching random walks :
in the limit of zero-temperature $T \to 0$, the recurrence/transience criterion 
obtained in Lyons and Pemantle \cite{LyonsPemantle} coincides
with the transition between the confined and unconfined phases of the 
Branching Brownian landscape at $f_c$,
while slow logarithmic behaviors in the critical recurrent case and related regimes have been analyzed by Hu and Shi \cite{HuShiSlow,HuShiSubdiffusive,HuShiSlowRegime}.

 Further work is needed to see if the present statistical analysis of a single $\Gamma$-valley
can be used as a starting point to understand
 the global structure of the whole landscape at scale $\Gamma$
and its renormalization flow as $\Gamma$
grows, in order to formulate the tree generalization of the Strong-Disorder RG procedure 
concerning the one-dimensional diffusive potentials \cite{c_RGdiff}.


\appendix

\section{ Changes of variables to identify the integrable models via separation of variables}

\label{app_Integrable}

Since the general solution of the non-linear equations of Eqs \ref{EqDoubleGen} or \ref{EqEc}
cannot be written explicitly for arbitrary parameters $[D(u),F(u),R(u)]$, it is useful to identify the 
specific models 
that can lead, after an appropriate change of variables, to the Weierstrass equation 
\begin{eqnarray}
    G''(y)  = 6 G^2(y)  
\label{weierstrass}
\end{eqnarray}
that is the simplest form one can hope to obtain, and that is integrable via separation of variables
 (see subsection \ref{subsec_WeierstrassSepa} of the main text).
The first step will be to obtain some reduced equation for any tree model
as described in the next subsection.


\subsection{  Change of variables towards the reduced equation $G''(y) = K(y) G^2(y) $ for any tree model } 

\label{subsec_weierstrassKy}

In this subsection, the goal is to transform 
the non-linear equations of Eq. \ref{EqEc} for $E^C(u) \equiv E^{[z_a,z_b]C}_{[a,b]}(u)$
\begin{eqnarray}
  D(u) \frac{d^2 E^C(u)}{d u^2} +   F(u) \frac{d E^C(u)}{d u}      + R(u)E^C( u) = R(u) \left( E^C(u) \right)^2
\label{EqEcsimpli}
\end{eqnarray}
into the reduced equation
\begin{eqnarray}
    G''(y)  = K(y) G^2(y)  
\label{weierstrassK}
\end{eqnarray}
via the change of variables 
\begin{eqnarray}
E^C(u)  &&  = L_1(u) G\left( y(u) \equiv \frac{L_2(u)}{L_1(u) }\right)
\label{ECLw}
\end{eqnarray}
where $L_1(u)$ and $L_2(u)$ are two independent solutions
of the linear equation associated to Eq. \ref{EqEcsimpli}
\begin{eqnarray}
  D(u) L''(u) + F(u) L'(u) + R(u) L(u) =0
\label{EqLinearLu}
\end{eqnarray}
The derivative of $y(u)$
\begin{eqnarray}
y'(u) = \frac{d}{du} \left( \frac{L_2(u)}{L_1(u) }\right)
= \frac{ L_1(u)L_2'(u)  - L_1'(u) L_2(u)}{L_1^2(u) } \equiv \frac{ w(u)}{ L_1^2(u)}
\label{ELw}
\end{eqnarray}
involves the wronskian $w(u) $, whose derivative reads using Eq. \ref{EqLinearLu}
for the two solutions $L_1(u)$ and $L_2(u)$
\begin{eqnarray}
w'(u) = \frac{d}{du} \left(  L_1(u)L_2'(u)  - L_1'(u) L_2(u) \right)
=  L_1(u)L_2''(u)  - L_1''(u) L_2(u) = - \frac{F(u) }{D(u) } w(u)
\label{Wprime}
\end{eqnarray}
i.e. $w(u)$ satisfies the same first-order differential equation as the scale function derivative $s'(u)$
of Eq. \ref{Generator1Dscalesu} and it is thus proportional to $s'(u)$ up to some constant $W$
\begin{eqnarray}
w(u) = W s'(u)
\label{Wsprime}
\end{eqnarray}
So the change of variables of Eq. \ref{ECLw} is well-defined,
and the further derivative of Eq. \ref{ELw}
with respect to $u$ reads
\begin{eqnarray}
y''(u) && = \frac{d}{du} \left( \frac{ w(u)}{ L_1^2(u)}\right)
= \frac{ w'(u)}{L_1^2(u) }-2 \frac{ w(u) L_1'(u) }{ L_1^3(u)}
=  - \left( \frac{F(u) }{D(u) } + 2 \frac{  L_1'(u) }{ L_1(u)} \right) \frac{ w(u)}{L_1^2(u) }
\nonumber \\
&& =- \left( \frac{F(u) }{D(u) } + 2 \frac{  L_1'(u) }{ L_1(u)} \right) y'(u)
\label{ELwderi}
\end{eqnarray}

The change of variables of Eq. \ref{ECLw} and its two first derivatives with respect to $u$
\begin{eqnarray}
E^C(u)  &&  = L_1(u) G\left( y(u) \right)
\nonumber \\
\frac{d E^C(u)}{d u} && = L_1'(u) G\left( y(u) \right) +  L_1(u) y'(u) G'\left( y(u) \right)
\nonumber \\
\frac{d^2 E^C(u)}{d u^2}&& = L_1''(u) G\left( y(u) \right) + 2 L_1'(u) y'(u) G'\left( y(u) \right) 
+  L_1(u) y''(u) G'\left( y(u) \right)+  L_1(u) [y'(u)]^2 G''\left( y(u) \right)
\label{ECLwderi}
\end{eqnarray}
can be plugged into Eq. \ref{EqEcsimpli} to obtain using Eq. \ref{EqLinearLu} for $L_1(u)$
and Eq. \ref{ELwderi} for $y''(u)$
\begin{eqnarray}
R(u) L_1^2(u) G^2 (y)  && 
= D(u) \left[ L_1''(u) G(y) + 2 L_1'(u) y'(u) G'(y) +  L_1(u) y''(u) G'(y)+  L_1(u) [y'(u)]^2 G''(y) \right]
\nonumber \\
&& +   F(u) \left[ L_1'(u) G(y) +  L_1(u) y'(u) G'(y) \right]      + R(u)L_1(u) G(y) 
\nonumber \\
&& = D(u)  L_1(u) [y'(u)]^2 G''(y)    
\label{EqEcsimpliplug}
\end{eqnarray}
In summary, one obtains the reduced equation of Eq. \ref{weierstrassK} for $G(y)$
with the following function $K(y)$ that can also be rewritten using $y'(u)=
\frac{ w(u)}{ L_1^2(u)}=\frac{ W s'(u)}{ L_1^2(u)}$ 
of Eqs \ref{ELw}
and \ref{Wsprime}
\begin{eqnarray}
  K(y) =  \frac{R(u)L_1(u) }{D(u) [y'(u)]^2} \bigg\vert_{u=u(y)}
  =  \frac{R(u)L_1^5(u) }{D(u) w^2(u)} \bigg\vert_{u=u(y)}
  = \frac{R(u)L_1^5(u) }{D(u) W^2 [s'(u)]^2} \bigg\vert_{u=u(y)}
\label{kyreduced}
\end{eqnarray}
For an arbitrary tree model, the function $K(y)$ depends on $y$,
so in the next subsection, we determine the specific models where $K(y)=6$
to recover the Weierstrass equation.


\subsection{  Specific models where $G(y)$ satisfies the Weierstrass equation $G''(y)=6 G^2(y)$   } 

The reduced form of Eq. \ref{weierstrassK} simplifies into the Weierstrass equation of Eq. \ref{weierstrass}
only if the function $K(y)$ of Eq. \ref{kyreduced} takes the constant value 6
\begin{eqnarray}
  K(y(u))   \equiv \frac{R(u)L_1^5(u) }{D(u) W^2 [s'(u)]^2} =6  
\label{Ku6}
\end{eqnarray}
So the logarithmic derivative with respect to $u$ should vanish,
and one obtains using $\frac{ s''(u)}{s'(u) } = - \frac{ F(u)}{D(u) } $ 
of Eq. \ref{Generator1Dscalesu}
\begin{eqnarray}
 0 && =  \frac{d}{du} \ln \left(\frac{R(u)L_1^5(u) }{D(u) W^2 [s'(u)]^2} \right)
 =  \frac{d}{du} \ln \left(\frac{R(u) }{D(u) }  \right)
 + 5 \frac{ L_1'(u)}{L_1(u) } - 2 \frac{s''(u)}{s'(u) }
\nonumber \\
&& =  \frac{d}{du} \ln \left(\frac{R(u) }{D(u) }  \right)
 + 5 \frac{ L_1'(u)}{L_1(u) } + 2 \frac{ F(u)}{D(u) }
\label{DerilogK}
\end{eqnarray}
i.e. the logarithmic derivative of $L_1(u)$ should read in terms the three parameters $[D(u),F(u),R(u)]$
of the model 
\begin{eqnarray}
  \frac{ L'(u)}{L(u) } 
 = - \frac{2}{5} \left( \frac{ F(u)}{D(u) } \right) - \frac{1}{5}  \frac{d}{du} \ln \left(\frac{R(u) }{D(u) }  \right) 
\label{DerilogKforLu}
\end{eqnarray}

It is thus useful to rewrite the linear Equation of Eq. \ref{EqLinearLu} for $L_1(u)$
as a Riccati equation for its logarithmic derivative 
\begin{eqnarray}
\frac{d}{du} \left(\frac{ L'(u)}{L(u) } \right) 
&& = \frac{ L''(u)}{L(u)} - \left(\frac{ L'(u)}{L(u) } \right)^2
= - \frac{  F(u) L'(u)+R(u) L(u) }{ D(u) L(u)} - \left(\frac{ L'(u)}{L(u) } \right)^2
\nonumber \\
&& =  - \frac{  F(u)  }{ D(u)}\left(\frac{ L'(u)}{L(u) } \right) - \frac{ R(u)  }{ D(u) }
 - \left(\frac{ L'(u)}{L(u) } \right)^2
\label{EqRicLu}
\end{eqnarray}

In conclusion, the tree model of parameters $[D(u),F(u),R(u)]$ can be analyzed via the 
Weierstrass Equation 
if the combination of Eq. \ref{DerilogKforLu}
\begin{eqnarray}
 \omega(u) 
 \equiv - \frac{2}{5} \left( \frac{ F(u)}{D(u) } \right) - \frac{1}{5}  \frac{d}{du} \ln \left(\frac{R(u) }{D(u) }  \right) 
\label{DefomegaderilogL}
\end{eqnarray}
satisfies the Riccati equation of Eq. \ref{EqRicLu}
\begin{eqnarray}
0 = \omega'(u) +  \omega^2(u)  + \frac{  F(u)  }{ D(u)} \omega(u)  + \frac{ R(u)  }{ D(u) }
\label{EqRicomega}
\end{eqnarray}

Let us give two examples in the two following subsections.


\subsubsection { Models with unit diffusion coefficient $D(u)=1$ and constant branching rate $R(u)=R$}

 For models with unit diffusion coefficient $D(u)=1$ and constant branching rate $R(u)=R$,
Eq. \ref{DefomegaderilogL} only contains the force $F(u)$
\begin{eqnarray}
 \omega(u)  \equiv - \frac{2}{5}  F(u)
\label{DefomegaonlyF}
\end{eqnarray}
that should satisfy the Riccati Equation of Eq. \ref{EqRicomega}
\begin{eqnarray}
 F'(u) = -  \frac{3}{5}  F^2(u)    +\frac{5}{2} R = \frac{3}{5} \left[\frac{25}{6} R - F^2(u) \right]
 = \frac{3}{5} \left[f_*^2 - F^2(u) \right]
 \ \ \ \text{ with } \ \ f_* \equiv 5 \sqrt{\frac{R}{6} }
\label{EqRicomegaOnlyF}
\end{eqnarray}

The simplest solutions correspond to the constant force \cite{KPPintegrable}
\begin{eqnarray}
  \pm F(u) = f_* \equiv    5 \sqrt{ \frac{R}{6}  }
\label{FIntegrableConstant}
\end{eqnarray}
that is analyzed in detail in section \ref{sec_BBintegrable},
while two other solutions involve the hyperbolic tangent and cotangent respectively
\begin{eqnarray}
   F(u) && = f_* \tanh \left( \frac{3}{5} f_* u\right)
   \nonumber \\
    F(u) && = f_* \coth \left( \frac{3}{5} f_* u\right) 
\label{FIntegrableHyperbolic}
\end{eqnarray}


\subsubsection { Models with unit diffusion coefficient $D(u)=1$ and vanishing force $F(u)=0$}

 For models with unit diffusion coefficient $D(u)=1$ and vanishing force $F(u)=0$,
Eq. \ref{DefomegaderilogL} only contains the logarithmic derivative of the branching rate $R(u)$
\begin{eqnarray}
 \omega(u) 
 \equiv  - \frac{1}{5}  \frac{d}{du} \ln R(u) =   - \frac{R'(u)}{5 R(u)}
\label{DefomegaOnlyR}
\end{eqnarray}
that should satisfy Eq. \ref{EqRicomega}
\begin{eqnarray}
 \frac{R''(u)}{R(u) } = \frac{6}{5} \left( \frac{R'(u)}{ R(u)} \right)^2   + 5 R(u) 
\label{EqRicomegaOnlyR}
\end{eqnarray}
The simplest solution corresponds to the power-law
\begin{eqnarray}
R(u) = \frac{6}{25 u^2} 
\label{IntegrableRuSimplest}
\end{eqnarray}


\subsection{ Analogous analysis if one starts with the non-linear equation with respect to the scale function $s$    } 

\subsubsection{ Function $ {\tilde K}({\tilde y}) $ of the reduced non-linear equation 
${\tilde G}''({\tilde y})  = {\tilde K}({\tilde y}) {\tilde G}^2({\tilde y}) $ for any tree model }

The analysis described above when one starts from the initial model in the variable $u$
that involves the three parameters $[D(u),F(u),R(u)]$ can be 
also applied if one starts instead with the effective model after the change of variables towards
the one-dimensional scale function $s(u)$ that involves the parameters of Eqs \ref{EqE+inscale}
and \ref{FDs}
 \begin{eqnarray}
{\tilde D}(s) &&=1
\nonumber \\
{\tilde F}(s) && =0
\nonumber \\
{\tilde R}(s) && = \frac{R(u)}{D(u) [s'(u)]^2} \bigg\vert_{u=u(s)}
\label{FDRs}
\end{eqnarray}

Then the corresponding function of Eq. \ref{kyreduced} simplifies into
\begin{eqnarray}
  {\tilde K}({\tilde y})  
  = \frac{{\tilde R}(s) {\tilde L_1}^5(s) }{ {\tilde w}^2 } \bigg\vert_{s=s({\tilde y})}
\label{ksreduced}
\end{eqnarray}
in terms of the two solutions ${\tilde L_1}(s) $ and ${\tilde L_2}(s) $
of the corresponding linear equation of Eq. \ref{EqLinearLu}
\begin{eqnarray}
   {\tilde L}''(s)  + {\tilde R}(s) {\tilde L}(s)  =0
\label{EqLinearLs}
\end{eqnarray}
and of their constant wronskian
\begin{eqnarray}
{\tilde w} = {\tilde L_1}(s) {\tilde L_2}'(s)  - {\tilde L_1}'(s){\tilde L_2}(s)
\label{tildeW}
\end{eqnarray}


\subsubsection{ Models where $ {\tilde K}({\tilde y}) =6$ leading to the Weierstrass equation }

In this formulation, the requirement that the function $ {\tilde K}({\tilde y})$ of Eq. \ref{ksreduced}
should take the constant value $6$
\begin{eqnarray}
  {\tilde K}({\tilde y}(s))  
  \equiv \frac{{\tilde R}(s) {\tilde L_1}^5(s) }{ {\tilde w}^2 } =6
\label{ksreduced6}
\end{eqnarray}
can be used directly to rewrite the effective branching rate 
\begin{eqnarray}
 {\tilde R}(s) = \frac{ 6{\tilde w}^2}{ {\tilde L_1}^5(s)}
\label{Rs6}
\end{eqnarray}
that can be plugged into the linear equation of Eq. \ref{EqLinearLs}
satisfied by ${\tilde L_1}(s) $
to obtain the following closed equation for ${\tilde L_1}(s) $
\begin{eqnarray}
0 =   {\tilde L}_1''(s)  + {\tilde R}(s) {\tilde L}_1(s)  =  {\tilde L}_1''(s)  + \frac{ 6{\tilde w}^2}{ {\tilde L_1}^4(s)}
\label{EqLinearLs1}
\end{eqnarray}
The multiplication by $ {\tilde L}_1'(s)  $ yields after integration with some constant $C$ to
\begin{eqnarray}
    [{\tilde L}_1'(s)]^2 = \frac{ 4 {\tilde w}^2}{ {\tilde L_1}^3(s)}+ C
\label{EqLinearLs1integ}
\end{eqnarray}
One can then take the square-root
\begin{eqnarray}
    {\tilde L}_1'(s) = \pm \sqrt{ \frac{ 4 {\tilde w}^2}{ {\tilde L_1}^3(s)}+ C }
\label{EqLinearLs1sqrt}
\end{eqnarray}
and separate the variables
\begin{eqnarray}
   ds = \pm \frac{ d {\tilde L}_1}{ \displaystyle \sqrt{ \frac{ 4 {\tilde w}^2}{ {\tilde L_1}^3}+ C } }
\label{EqLinearLs1separ}
\end{eqnarray}

The simplest solution corresponds to the vanishing constant $C=0$
\begin{eqnarray}
     ds && =  \frac{ {\tilde L_1}^{\frac{3}{2}} d {\tilde L}_1}{ 2 {\tilde w} }
\nonumber \\
     s && =  \frac{ {\tilde L_1}^{\frac{5}{2}} }{ 5 {\tilde w} } 
     \ \ \ \ \to \ \ \  {\tilde L_1}(s) = (5 {\tilde w} s )^{\frac{2}{5}}
\label{EqLinearLs1c0}
\end{eqnarray}
so that the effective rate of Eq. \ref{Rs6}
\begin{eqnarray}
 {\tilde R}(s) = \frac{ 6{\tilde w}^2}{ {\tilde L_1}^5(s)} = \frac{ 6{\tilde w}^2}{ (5 {\tilde w} s )^2}
 = \frac{6}{25 s^2}
\label{ksreduced6final}
\end{eqnarray}
has the same form as Eq. \ref{IntegrableRuSimplest}.



\begin{thebibliography}{99}




\bibitem{c_RGdiff} 
C. Monthus, arXiv:2611.04853 



\bibitem{igloi05review}
F. Igl\'oi and C. Monthus, 
Phys. Rep. 412, 277 (2005).

\bibitem{igloiMiniReview}
F. Igl\'oi and C. Monthus, Eur. Phys. J. B (2018) 91: 290
 


\bibitem{ma79}       
       S.-K. Ma, C. Dasgupta, and C.-k. Hu,
       Phys. Rev. Lett. 43, 1434 (1979) ; \\
      C. Dasgupta and S.-K. Ma
       Phys. Rev. B 22, 1305 (1980).
       
  \bibitem{danielantiferro}
D. S. Fisher 
Phys. Rev. B 50, 3799 (1994) 

\bibitem{fisher92}
D. S. Fisher,
Phys. Rev. Lett. 69, 534 (1992) ; \\
D. S. Fisher,
Phys. Rev. B 51, 6411 (1995).

\bibitem{rgfinitesize}
D.S. Fisher and A. P. Young, 
Phys. Rev. B 58, 9131 (1998) 

\bibitem{danielreview}
D.S. Fisher, Physica A 263 (1999) 222 


\bibitem{igloi98}
F. Igl\'oi and H. Rieger.
       Phys. Rev. B {\bf 57} (1998) 11404 

\bibitem{dharyoung}
A. Dhar and A.P. Young, 
Phys. Rev. B 68, 134441 (2003) 

\bibitem{microcano}
 C. Monthus, Phys. Rev. B 69, 054431 (2004)    


\bibitem{igloi98c} F. Igl\'oi and H. Rieger, Phys. Rev. E{\bf 58}, 4238 (1998)

\bibitem{rgsinaishort}
 D. Fisher, P. Le Doussal and C. Monthus, Phys. Rev. Lett. 80  (1998) 3539


\bibitem{rgsinailong}
 D. S. Fisher, P. Le Doussal and C. Monthus,   Phys. Rev. E 59  (1999) 4795

\bibitem{rgrfim}
 D. S. Fisher, P. Le Doussal and C. Monthus,  Phys. Rev. E 64 (2001) 66107   

\bibitem{rgreadiff}
 P. Le Doussal and C. Monthus,  Phys. Rev. E 60 (1999) 1212   

\bibitem{locgolosov}
C. Monthus and  P. Le Doussal,   Phys. Rev. E 65 (2002) 66129 


\bibitem{energysinai}
 C. Monthus and P. Le Doussal, Physica A 334 (2004) 78 



\bibitem{rgtoy}
P. Le Doussal and C. Monthus,  Physica A  317  (2003) 140   

\bibitem{schehr10}
G. Schehr and P. Le Doussal,
J. Stat. Mech.  P01009 (2010).



\bibitem{c_RGruntumble}
C. Monthus, arXiv:2611.18270




\bibitem{Neveu}
J. Neveu and J. Pitman, 
Séminaire de Probabilités XXIII, Lecture Notes in Mathematics 1372, 239 (1989).

\bibitem{Foggionato}
A. Faggionato, Stochastic Processes and their Applications 119, 1765 (2009).



\bibitem{Taylor75}
H.M. Taylor, Annals of Prob. 3, 234 (1975).

\bibitem{Lehoczky77}
J.P. Lehoczky, Annals of Prob. 5, 601 (1977).


\bibitem{2009}
L. Pospisil, J. Vecer and O. Hadjiliadis, Stochastic Processes and their Applications 119(8), 2563 (2009).

\bibitem{Z2012}
H. Zhang and O. Hadjiliadis, Methodology and Computing in Applied Probability 14(3), 739 (2012).

\bibitem{Z2015}
H. Zhang, Advances in Applied Probability 47, 210 (2015)

\bibitem{proof}
P.J. Fitzsimmons, arXiv:2209.04695


\bibitem{Salminen}
P. Salminen and P. Vallois, 	
ESAIM: Probability and Statistics 29, 357 (2025)

\bibitem{BookZhang}
H. Zhang, "Stochastic drawdowns", World Scientific Publishing Singapore (2018)


\bibitem{1937}
R. A. Fisher, The wave of advance of advantageous genes, Ann. Eugen.7, 355 (1937).

\bibitem{harris}
T. E. Harris, The Theory of Branching Processes, Springer, 1963.

\bibitem{mckean}
H. P. McKean,  Communications on Pure and Applied Mathematics 28 (1975), 323–331.

\bibitem{kesten}
H. Kesten, Stochastic Processes and their Applications 7 (1978), 9–47.

\bibitem{bramson}
M. D. Bramson, Comm. Pure Appl. Math. 31, 531 (1978).

\bibitem{bovier}
L.-P. Arguin, A. Bovier, and N. Kistler, 
Communications on Pure and Applied Mathematics 64, 1647–1676 (2011).

\bibitem{maillard}
P. Maillard, Annales de l'I.H.P. Probabilit\'es et statistiques, Tome 49 (2013) no. 2, pp. 428-455

\bibitem{Hesse}
S. C. Harris, M. Hesse, A. E. Kyprianou
Ann. Probab. 44(1): 235-275 (2016).

\bibitem{Cortines}
A. Cortines, L. Hartung and O. Louidor, Ann. Probab. 47, 2257 (2019).




\bibitem{spohn}
B. Derrida and H. Spohn, Journal of Statistical Physics 51, 817–840 (1988).

\bibitem{simon}
B. Derrida and D. Simon, Europhysics Letters 78, 60006 (2007).

\bibitem{derrida}
E. Brunet, B. Derrida, and D. Simon, Physical Review E 78, 061102 (2008).

\bibitem{brunetLett}
E. Brunet and B. Derrida, Europhys.
Lett. 87, 60010 (2009).

\bibitem{brunet}
E. Brunet and B. Derrida, Journal of Statistical Physics 143, 420–446 (2011).

\bibitem{ramola1}
 K. Ramola, S. N. Majumdar and G. Schehr, 
Phys. Rev. Lett., 112, 210602 (2014).

\bibitem{ramola2}
 K. Ramola, S. N. Majumdar and G. Schehr, Chaos, Solitons and
Fractals, 74, 79 (2015).

\bibitem{ramola3}
 K. Ramola, S. N. Majumdar and G. Schehr, Phys. Rev. E 91, 042131 (2015).

\bibitem{mottishaw}
B. Derrida and P. Mottishaw, Europhysics Letters 115, 40005 (2016).

\bibitem{brunet2017}
J. Berestycki, E. Brunet, S. C. Harris, P. Milos, Journal of Functional Analysis (Vol. 273, Issue 6, pp. 2107–2143)


\bibitem{satya}
S. N. Majumdar, A. Rosso, J. Phys. A: Math. Theor. 58, 475001 (2025)



\bibitem{KPPintegrable}
M. J. Ablowitz and A. Zeppetella,
 Bulletin of Mathematical Biology, Vol. 41. pp. 835 840 (1979)



\bibitem{CarpentierLeDoussal}
D. Carpentier and P. Le Doussal, Phys. Rev. E 63, 026110 (2001).

\bibitem{FyodorovBouchaud}
Y. V. Fyodorov and J.-P. Bouchaud, J. Phys. A: Math. Theor. 41, 372001 (2008).

\bibitem{FLDR}
Y. V. Fyodorov, P. Le Doussal and A. Rosso, J. Stat. Mech. P10005 (2009).

\bibitem{FyodorovReview}
Y. V. Fyodorov, Physica A 389, 4229 (2010).

\bibitem{FyodorovKeating}
Y. V. Fyodorov and J. P. Keating, Phil. Trans. R. Soc. A 372, 20120503 (2014).


\bibitem{Kneser}
A. Kneser, Math. Ann. 42, 409 (1893).

\bibitem{Hille}
E. Hille, Trans. Amer. Math. Soc. 64, 234 (1948).

\bibitem{SimonSturm}
B. Simon, Sturm oscillation and comparison theorems,
in "Sturm-Liouville Theory: Past and Present", W. O. Amrein, A. M. Hinz and D. B. Pearson (eds), Birkh\"auser, Basel (2005), p. 29.

\bibitem{LyonsPemantle}
R. Lyons and R. Pemantle, Ann. Probab. 20, 125 (1992).

\bibitem{HuShiSlow}
Y. Hu and Z. Shi, Ann. Probab. 35, 1978 (2007).

\bibitem{HuShiSubdiffusive}
Y. Hu and Z. Shi, Probab. Theory Relat. Fields 138, 521 (2007).

\bibitem{HuShiSlowRegime}
Y. Hu and Z. Shi, Ann. Probab. 44, 3893 (2016).


\end{thebibliography}
\end{document}